\documentclass[
aps,
reprint,
superscriptaddress,
nobibnotes,
]{revtex4-2}

\usepackage{graphicx}
\usepackage{amsmath,amssymb}
\usepackage{xcolor}
\usepackage{bm}
\usepackage{multirow}
\usepackage{textcomp}
\usepackage{threeparttable}

\usepackage[colorlinks=true, citecolor=blue, linkcolor=blue, urlcolor=blue]{hyperref}
\usepackage{orcidlink}

\newcommand{\pccm}{\mathrm{pc\,cm^{-3}}}
\newcommand{\kmsMpc}{\mathrm{km\,s^{-1}\,Mpc^{-1}}}

\newcommand{\apjl}{Astrophys. J. Lett.}
\newcommand{\apjs}{Astrophys. J. Suppl. Ser.}

\newcommand{\aap}{Astron. \& Astrophys.}
\newcommand{\aj}{Astron. J.}
\newcommand{\araa}{Ann. Rev. Astron. Astrophys.} 
\newcommand{\mnras}{Mon. Not. R. Astron. Soc.}
\newcommand{\jcap}{JCAP}
\newcommand{\pasj}{PASJ}
\newcommand{\pasa}{Pub. Astro. Soc. Aust.}

\newcommand{\aapr}{Astron. Astrophys. Rev.}

\begin{document}

\title{Breaking the $H_0$--$\omega_{\rm b}f_d$ Degeneracy of Fast Radio Bursts with a Calibrated Energy Distribution}

\author{Yang Liu~\orcidlink{0000-0003-2721-2559}}
\affiliation{Purple Mountain Observatory, Chinese Academy of Sciences, No. 10 Yuanhua Road, Nanjing 210023, China}

\author{Bao Wang}
\affiliation{Purple Mountain Observatory, Chinese Academy of Sciences, No. 10 Yuanhua Road, Nanjing 210023, China}
\affiliation{School of Astronomy and Space Sciences, University of Science and Technology of China, No. 96 JinZhai Road, Hefei 230026, China}

\author{Wen-Long Zhang}
\affiliation{Purple Mountain Observatory, Chinese Academy of Sciences, No. 10 Yuanhua Road, Nanjing 210023, China}
\affiliation{School of Astronomy and Space Sciences, University of Science and Technology of China, No. 96 JinZhai Road, Hefei 230026, China}

\author{Jun-Jie Wei}
\email{jjwei@pmo.ac.cn}
\affiliation{Purple Mountain Observatory, Chinese Academy of Sciences, No. 10 Yuanhua Road, Nanjing 210023, China}
\affiliation{School of Astronomy and Space Sciences, University of Science and Technology of China, No. 96 JinZhai Road, Hefei 230026, China}

\author{Mart\'{i}n L\'{o}pez-Corredoira}
\affiliation{Instituto de Astrof\'{i}sica de Canarias, E-38205 La Laguna, Tenerife, Spain}
\affiliation{Departamento de Astrof\'{i}sica, Universidad de La Laguna, E-38206 La Laguna, Tenerife, Spain}

\author{Pu-Xun Wu}
\email{pxwu@hunnu.edu.cn}
\affiliation{Department of Physics, Key Laboratory of Low Dimensional Quantum Structures and Quantum Control of Ministry of Education, and Hunan Research Center of the Basic Discipline for Quantum Effects and Quantum Technologies, Hunan Normal University, Changsha, Hunan 410081, China}

\author{Xue-Feng Wu}
\email{xfwu@pmo.ac.cn}
\affiliation{Purple Mountain Observatory, Chinese Academy of Sciences, No. 10 Yuanhua Road, Nanjing 210023, China}
\affiliation{School of Astronomy and Space Sciences, University of Science and Technology of China, No. 96 JinZhai Road, Hefei 230026, China}
\affiliation{State Key Laboratory of Radio Astronomy and Technology, Purple Mountain Observatory, CAS}


\begin{abstract}
	
	Fast radio bursts (FRBs) are a promising probe of the Hubble constant ($H_0$) and the diffuse baryon density ($\omega_{\rm b}f_d$), but the two are fully degenerate in the dispersion measure (DM)--redshift relation. In this work, we show that this degeneracy can be broken by using the characteristic energy $E_*$ of the FRB energy distribution. 
	Jointly modeling the DM and isotropic-equivalent energy distributions of unlocalized FRBs, together with the DM measurements of localized FRBs, allows us to determine the combinations $\mathcal{D}\equiv\omega_{\rm b}f_d/h$ and $\mathcal{E}_*\equiv\lg E_*+2\lg h$. Once $E_*$ is calibrated independently of $H_0$, these combinations can be inverted to yield $H_0$ and $\omega_{\rm b}f_d$ simultaneously.
	Applying this framework to 1893 non-repeating FRBs from CHIME/FRB Catalog~II and 125 localized FRBs, we measure $\mathcal{D}=0.038\pm0.004$ and $\mathcal{E}_*=40.7\pm0.1$.
	As an illustration, adopting $\lg E_*=41.0$ then yields $H_0=68^{+9}_{-8}~\kmsMpc$ and $\omega_{\rm b}f_d=0.026\pm0.004$ (statistical uncertainties only). 
	Our results demonstrate that, if large numbers of FRBs in the nearby universe become localized, independent distance measurements to their host galaxies may allow $E_*$ to be calibrated in a manner analogous to the absolute magnitude calibration of Type Ia supernovae, and FRBs would then measure $H_0$ and the diffuse baryon density simultaneously.

\end{abstract}
\maketitle


\section{Introduction}
Fast radio bursts (FRBs) are millisecond-duration radio transients with extremely high isotropic-equivalent energies ($E$)~\citep{2007Sci...318..777L}. Their dispersion measures (DMs) encode the electron column density along the line of sight and therefore depend on both the source distance and the ionized baryon content along the propagation path. These properties make extragalactic FRBs promising cosmological probes and have motivated their application to a wide range of cosmological studies~\citep{2014ApJ...783L..35D,2014ApJ...788..189G,2014PhRvD..89j7303Z,2018ApJ...856...65W, 2019A&ARv..27....4P,2022A&ARv..30....2P,2024ChPhL..41k9801W,2026RAA....26h4010W,2026arXiv260627714C, 2026arXiv261125312W}. 

Among these applications, two are frequently highlighted. 
First, the distance dependence of DM provides a potential avenue for measuring the Hubble constant ($H_0$)~\citep{2018NatCo...9.3833L, 2022MNRAS.511..662H, 2022MNRAS.516.4862J, 2022MNRAS.515L...1W, 2022arXiv221213433Z, 2023ApJ...946L..49L, 2023ApJ...955..101W, 2025A&A...693A..85Y, 2025JCAP...01..018F, 2025PDU....4801926K, 2025A&A...698A.215G, 2025PhRvD.112j3541J, 2025ApJ...981....9W, 2025ApJ...988..177X, 2025FrASS..1273311P, 2025arXiv250706975S, 2025ApJ...984L..40Z, 2025ApJ...994..239G, 2025SCPMA..6880406Z, 2026arXiv261015536Z, 2026PhRvD.114j3521W, 2026arXiv260629583R, 2026ApJ...996...66Z, Jia:2025kvp, 2025JCAP...10..073A, 2026ApJ..1011..118L, 2026ApJ...998..109S, 2026arXiv260704106W, 2026ApJ..1007...17Z}, thereby offering an independent perspective on the discrepancy between early- and late-Universe determinations of $H_0$, commonly referred to as the Hubble tension~\citep{2026A&A...708A.166H, 2026PhRvD.113h3504C, 2020A&A...641A...6P, 2022ApJ...934L...7R, 2025PDU....4901965D, 2023Univ....9...94H,2023Univ....9..393V}.
Second, the DM--redshift relation encodes the diffuse baryon density $\omega_{\rm b}f_d$, making FRBs a promising tool for the baryon census, and hence for addressing the ``missing baryon'' problem~\citep{1992MNRAS.258P..14P, 1998ApJ...503..518F, 2004ApJ...616..643F,2012ApJ...759...23S, 2014ApJ...780L..33M, 2016ARA&A..54..313M, 2014ApJ...783L..35D, 2019ApJ...872...88R, 2018PhRvD..98j3518M, 2019ApJ...876..146L, 2020MNRAS.496L..28L, 2020JCAP...04..023Q, 2019PhRvD.100j3519W, 2019JCAP...09..039W, 2020Natur.581..391M, 2022ApJ...940L..29Y, 2022ApJ...931...88C, 2023ApJ...944...50W, 2023MNRAS.520.6237L, 2023SCPMA..6620412Z, 2025arXiv250706841Z, 2025ApJ...993..162Z, 2025JCAP...11..060L, 2025NatAs...9.1226C, 2026arXiv260501990S, 2026PhRvD.114d3537L, 2026aask.bookE.123C, 2026arXiv260809014Z, 2025ApJ...995..183M, Wang:2026yuf, 2026arXiv261124542S}.
Here $\omega_{\rm b}\equiv\Omega_{\rm b}h^2$ is the physical baryon density, $\Omega_{\rm b}$ is the present-day baryon density parameter, $h\equiv H_0/(100~\kmsMpc)$, and $f_d$ denotes the fraction of cosmic baryons in the diffuse state.

However, in the DM--redshift relation, $H_0$ and $\omega_{\rm b}f_d$ are fully degenerate: the relation alone constrains only a combination of the two, rather than either parameter individually.
A common strategy for constraining one parameter is therefore to fix the other using external information.
For instance, to constrain $H_0$, one may fix $\omega_{\rm b}f_d$ by imposing a prior on $\omega_{\rm b}$ from Big Bang nucleosynthesis or cosmic microwave background (CMB) measurements~\citep{2024JCAP...06..006S, 2026PhRvD.113h3504C, 2020A&A...641A...6P, 2020ApJ...903...83Z} and assuming a value for $f_d$; conversely, to probe $\omega_{\rm b}f_d$, one may adopt an external prior on $H_0$.
Alternatively, the degeneracy can be broken by combining FRBs with other cosmological probes that provide independent cosmological distance information, such as gravitational wave (GW) standard sirens, strong gravitational lensing time delays, and Type Ia supernova or baryon acoustic oscillation data~\citep{2026PhRvD.114j3521W,2025arXiv250706841Z,2025SCPMA..6880406Z,2026arXiv261015536Z, 2026arXiv260629583R}.
Another approach relies on FRB--GW associations, in which the GW signal provides a luminosity distance ($D_L$) while the FRB supplies a DM measurement, jointly breaking the $H_0$--$\omega_{\rm b}f_d$ degeneracy~\citep{2025PhRvD.112j3541J}.
Calibrating FRBs through the empirical correlation between the rotation measure and the luminosity of the associated persistent radio source can likewise circumvent the degeneracy inherent to the DM--redshift relation~\citep{2025ApJ...994..239G,2025ApJ...984L..40Z}.
More recently, the DM power spectrum offers a new way to break this degeneracy~\citep{2022MNRAS.512.1730S, 2026PASJ...78.1829T, 2026ApJ...998..109S, 2026arXiv260704106W}, since $H_0$ and $\omega_{\rm b}$ affect the shape of the matter power spectrum differently.

Here we explore a different route, in which the additional information comes from the FRB data themselves. Such information should be sensitive to the cosmological distance but not controlled by the diffuse baryon density. A natural candidate is the observed fluence ($F$), which is related to $E$ through the luminosity distance.
Unlike Type Ia supernovae, FRBs are not standard candles and span wide ranges in both luminosity and energy, so their fluences cannot be directly used to infer distances. 
However, if the intrinsic energy distribution of the FRB population contains some characteristic energy scale $E_X$, such as a minimum or maximum energy, or a peak in the distribution, these features can provide information about the distance and are thus degenerate with $H_0$ through the combination $\lg E_X+2\lg h$ in base-10 logarithmic space. 
Since the energy distribution is not controlled by $\omega_{\rm b}f_d$, whereas the DM distribution is, once $E_X$ is determined, $H_0$ follows directly from $\lg E_X+2\lg h$, and the $H_0$--$\omega_{\rm b}f_d$ degeneracy is broken.
This principle is analogous to the GW spectral siren method~\citep{2022PhRvL.129f1102E}, in which features in the source-frame mass distribution of compact binary coalescences provide redshift information and thereby enable constraints on $H_0$~\citep{2026arXiv260527227T}.

Previous studies have modeled the FRB energy distribution using several forms, including power-law, broken power-law, lognormal, and exponentially cutoff power-law distributions (i.e., the Schechter function)~\citep{2018MNRAS.480.4211M, 2018MNRAS.481.2320L, 2019ApJ...883...40L, 2020MNRAS.498.1973L, 2020MNRAS.494..665L, 2021MNRAS.501..157Z, 2022MNRAS.510L..18J, 2022MNRAS.509.4775J, 2022MNRAS.511.1961H, 2023MNRAS.522.3349B, 2023ApJ...944..105S, 2025PASA...42...17H, 2025ApJ...990..175L, 2025PASA...42....3A, 2025ApJ...989..130B, 2025arXiv250413705M, 2025ApJ...986..100G, 2026ApJ..1003..179J, 2026MNRAS.545f2148N, 2026arXiv260925810S, 2026arXiv260902037D, 2026arXiv261128334J, 2026arXiv260927282H}.
Recent studies suggest that a Schechter function may provide a better description of the data~\citep{2025ApJ...990..175L, 2025ApJ...986..100G}. 
Some work has also attempted to constrain the minimum and maximum FRB energies, ruling out a minimum energy above $10^{39}~{\rm erg}$ at $90\%$ confidence level (CL)~\citep{2022MNRAS.509.4775J} and finding a lower limit on the maximum energy in the range  $1.2\times10^{41}$ to $1.9\times 10^{42}~{\rm erg}$~\citep{2026ApJ..1009..155S}.

In this work, we apply a joint DM--energy population inference to 1893 non-repeating FRBs from CHIME/FRB Catalog~II~\citep{2026ApJS..283...34C}, combined with the analysis of 125 localized FRBs, and demonstrate that the characteristic energy of the FRB energy distribution indeed breaks the $H_0$--$\omega_{\rm b}f_d$ degeneracy. Once this characteristic energy is calibrated, $H_0$ and $\omega_{\rm b}f_d$ can be determined simultaneously without any external prior on $\omega_{\rm b}$ or $H_0$. We also illustrate the statistical precision required for this approach to distinguish between the early- and late-Universe determinations of $H_0$.

\section{Methodology}
The basic idea of our method is to jointly model two observables with different parameter dependences: the DM distribution and the fluence (equivalently, energy) distribution. 
For an FRB at redshift $z$, the total dispersion measure $\mathrm{DM_{tot}}$ can be decomposed as
\begin{equation}\label{eq:dm_decompose}
	{\rm DM_{tot}}(z) = {\rm DM}_{\rm ext}(z)
	+ {\rm DM}_{\rm MW},
\end{equation}
where ${\rm DM}_{\rm ext}={\rm DM}_{\rm cos}(z)+{\rm DM}_{\rm host}/(1+z)$
is the extragalactic contribution, comprising diffuse ionized gas in the
intergalactic medium (IGM) and intervening halos (${\rm DM}_{\rm cos}$) and the host-galaxy contribution (${\rm DM}_{\rm host}$). 
${\rm DM}_{\rm MW}$ is the Milky Way contribution, including the Galactic interstellar medium
($\mathrm{DM_{ISM}}$) and the Galactic halo ($\mathrm{DM_{halo}}$).
Among these components, only ${\rm DM}_{\rm cos}$ carries cosmological information.
The average value of $\mathrm{DM}_{\mathrm{cos}}$ as a function of redshift is~\citep{2014ApJ...783L..35D,2020Natur.581..391M}
\begin{equation}\label{eq:dmcos_mean}
	\begin{split}
	\langle\mathrm{DM}_{\mathrm{cos}}\rangle(z)= \frac{3c\,\mathcal{D}\, (100~\kmsMpc)}{8\pi G m_p} \\
\times\int_{0}^{z}\frac{(1 + z')\ \chi_{e}(z')}{\sqrt{\Omega_\mathrm{m}(1 + z')^{3}+ \left(1 - \Omega_\mathrm{m}\right) }} {d}z',
	\end{split}
\end{equation}
where we have defined
\begin{equation}\label{eq:qdef}
	\mathcal{D}\equiv\frac{\omega_{\rm b}f_d}{h}.
\end{equation}
Here $c$, $G$, $m_p$, and $\Omega_\mathrm{m}$ are the speed of light, the gravitational constant, the proton mass, and the present matter density parameter, respectively. 
We assume a spatially flat $\Lambda$CDM model and fix $\Omega_{\rm m}=0.315$ following the Planck 2018 results~\citep{2020A&A...641A...6P}.
The parameter $\chi_e(z)$ describes the ionization state as the effective number of free electrons per baryon:
$\chi_e(z)=Y_\mathrm{H} \chi_{e,\mathrm{H}}(z)+\frac{1}{2}Y_\mathrm{He}\chi_{e,\mathrm{He}}(z)$, with $Y_\mathrm{H}\simeq 3/4$ and $Y_\mathrm{He}\simeq 1/4$ being the hydrogen and helium mass fractions and $\chi_{e,\mathrm{H}}$, $\chi_{e,\mathrm{He}}$ their ionization fractions. 
Since both hydrogen and helium are fully ionized at $z\lesssim3$~\citep{2009RvMP...81.1405M,2011MNRAS.410.1096B}, we take $\chi_{e,\mathrm{H}}=\chi_{e,\mathrm{He}}=1$, yielding $\chi_e=7/8$.
Equation~(\ref{eq:dmcos_mean}) shows that the DM--redshift relation depends on $H_0$ and $\omega_{\rm b}f_d$ only through the single combination $\mathcal{D}$. This is the well-known $H_0$--$\omega_{\rm b}f_d$ degeneracy.

The observed fluence $F$ of FRB at redshift $z$ is converted to the isotropic-equivalent energy $E$ through the luminosity distance $D_L(z)$:
\begin{equation}
	E = F \, \Delta \nu \frac{4\pi D_L^2(z)}{(1 + z)^{2+\alpha}},
	\label{eq:eiso_fluence}
\end{equation}
where $\Delta \nu$ is the frequency bandwidth (taken as $1\,\mathrm{GHz}$) and $\alpha$ is the FRB spectral index, which we fix to $-1.39$~\citep{2023ApJ...944..105S}.
With $D_L(z)=(c/H_0)(1+z)\tilde\chi(z)$, $\tilde\chi(z)\equiv\int_0^z[\Omega_{\rm m}(1+z')^3+(1-\Omega_{\rm m})]^{-1/2}dz'$, and $\lg\equiv\log_{10}$ throughout, we obtain
\begin{equation}
	\begin{split}
		&\lg E+2\lg h=\lg F+\lg\Big[4\pi\Delta\nu \\
		&\qquad\times\Big(\frac{c}{100~\kmsMpc}\Big)^{2}
		(1+z)^{-\alpha}\tilde\chi^2(z)\Big],
	\end{split}
	\label{eq:escale}
\end{equation}
so that a fluence measurement of a burst at redshift $z$ determines the combination $\lg E+2\lg h$, i.e., the burst energy in units of $h^{-2}$~erg.

Equation~(\ref{eq:escale}) shows that FRB fluences carry information on $H_0$ that is independent of $\omega_{\rm b}f_d$. If the energy $E$ of a burst at redshift $z$ is known, its fluence would determine $h$ through Equation~(\ref{eq:escale}). Combined with the value of $\mathcal{D}$ constrained by the DM--redshift relation, this would give $\omega_{\rm b}f_d=\mathcal{D}\,h$ and break the $H_0$--$\omega_{\rm b}f_d$ degeneracy.
However, FRBs are not standard candles. In contrast to Type Ia supernovae, whose luminosities can be standardized to a common value, FRB energies span several orders of magnitude, so the energy of an individual burst is not known a priori, even when its redshift is.

Nevertheless, a characteristic scale of the population energy distribution can play the same role. If the energy distribution of the FRB population contains a characteristic energy scale $E_X$, this scale follows the same degeneracy as the individual burst energies and enters the observations through the combination
\begin{equation}\label{eq:qC}
	\mathcal{E}_X\equiv\lg\!\left(\frac{E_X}{\rm erg}\right)+2\lg h ,
\end{equation}
i.e., the combination $\lg E+2\lg h$ of Equation~(\ref{eq:escale}) evaluated at $E_X$. Therefore, if $E_X$ is known, the value of $\mathcal{E}_X$ measured from the population yields $h$ directly, even though the energies of the individual bursts are not known.
For example, the energy distribution can be described by a Schechter function~\citep{1976ApJ...203..297S}
\begin{equation}\label{eq:schechter}
	p_E(E)\; dE\propto \frac{1}{E_*}\left(\frac{E}{E_*}\right)^\gamma\exp\left(-\frac{E}{E_*}\right) dE,
\end{equation}
where $E_*$ is the characteristic cutoff energy and $\gamma$ is the power-law index. Thus, $E_*$ is such a scale, with $\mathcal{E}_* \equiv\lg\!\left({E_*}/{\rm erg}\right)+2\lg h$ the corresponding $\mathcal{E}_X$. When $\mathcal{E}_*$ is determined from a population analysis and $\lg E_*$ is known, the energy distribution is calibrated, and $H_0$ follows independently of $\omega_{\rm b}f_d$.

To estimate combinations $\mathcal{D}$ and $\mathcal{E}_*$, we need to construct a population model that includes the intrinsic redshift distribution, energy distribution, and $\mathrm{DM_{tot}}$ distribution:
\begin{equation}
	p_{\rm pop}(z,\lg E,\mathrm{DM}_{\mathrm{tot}}) = p_z(z) p_{\lg E}(\lg E) p_{\rm DM}(\mathrm{DM_{tot}}|z).
\end{equation}
Here we work in logarithmic energy $\lg E$, which is better suited to the subsequent numerical integrations because the FRB energy distribution extends over several orders of magnitude.
The corresponding probability density is related to the density in linear energy space by
\begin{equation}
	p_{\lg E}(\lg E) = p_{E}(E)\, \ln (10) E.
\end{equation} 
For $p_{E}(E)$, we adopt the normalized Schechter function in Equation~(\ref{eq:schechter}):
\begin{equation}\label{eq:Edist}
	p_E(E) = 
	\frac{
		\frac{1}{E_*}\left(\frac{E}{E_*}\right)^\gamma
		\exp(-E/E_*)
	}{
		\int_{E_{\min}}^{E_{\max}}
		\frac{1}{E_*}\left(\frac{E'}{E_*}\right)^\gamma
		\exp(-E'/E_*)\,dE'
	},
\end{equation}
where $E_{\min}$ and $E_{\max}$ are the lower and upper truncation energies. Since $p_{\lg E}(\lg E)$ depends on energies only through the ratios $E/E_*$, $E_{\min}/E_*$, and $E_{\max}/E_*$, it is unchanged if every energy is multiplied by $h^2$. The logarithmic energy distribution is therefore fully specified by $\gamma$, $\mathcal{E}_*$, and $\mathcal{E}_{\min,\max}\equiv\lg(E_{\min,\max}/{\rm erg})+2\lg h$. We treat $\gamma$ and $\mathcal{E}_*$ as free parameters and fix $\mathcal{E}_{\min}=38$ and $\mathcal{E}_{\max}=44$. For reference, at $h=0.7$ these truncations correspond to $E_{\min}\simeq2\times10^{38}$~erg and $E_{\max}\simeq2\times10^{44}$~erg, respectively below the upper limit on $E_{\min}$ reported by James et al.~\citep{2022MNRAS.509.4775J} and above the lower limit on $E_{\max}$ found by Shah et al.~\citep{2026ApJ..1009..155S}. 
Note that the truncations must be fixed in units of $h^{-2}$~erg rather than in erg, because fixing $E_{\min}$ and $E_{\max}$ in erg would introduce an explicit characteristic energy scale into the model and thereby an artificial constraint on $H_0$.

For the redshift distribution of the FRB population, we write
\begin{equation}\label{eq:zdist}
	p_{z}(z) \propto \frac{\mathcal{R}(z)}{1+z} \frac{d V_c}{dz},
\end{equation}
where $dV_c/dz$ is the differential comoving volume and $\mathcal{R}(z)$ is the comoving FRB rate density. We model $\mathcal{R}(z)$ as a delayed form of the cosmic star-formation rate (SFR):
{
\begin{equation}\label{eq:sfr_delay}
	\begin{aligned}
	\mathcal{R}(z)&\propto\int_{t_{\min}}^{t(z)}
	\psi(z_f)\; p(t_d)\,dt_d,\\
	z_f&=z\!\left[t(z)-t_d\right],
	\end{aligned}
\end{equation}
}
where $t(z)$ is the cosmic age at redshift $z$ and $z_f$ is the formation redshift at the formation time $t(z)-t_d$. We adopt the \citet{2014ARA&A..52..415M} SFR shape, $\psi(z)\propto(1+z)^{2.7}/[1+((1+z)/2.9)^{5.6}]$, and a log-normal delay-time distribution truncated below $t_{\min}$,
{
\begin{equation}\label{eq:delay_time}
	p(t_d)\propto\frac{1}{\sigma_{\rm td}t_d}
	\exp\!\left[-\frac{(\ln t_d-\ln\mu_{\rm td})^2}{2\sigma_{\rm td}^2}\right],
	\qquad t_d\geq t_{\min},
\end{equation}
}
with $t_{\min}=0.01\,h^{-1}\,{\rm Gyr}$. Here $\mu_{\rm td}$ is the median of the log-normal distribution and $\sigma_{\rm td}$ is the width in natural logarithmic time. It remains uncertain whether the FRB population experiences significant time delays relative to star formation~\citep{2026arXiv260704792Z, 2026arXiv260709109W, 2026arXiv261128334J, Jia:2026mbq}. Thus, we treat $\mu_{\rm td}$ and $\sigma_{\rm td}$ as free parameters so that $\mathcal{R}(z)$ can accommodate evolutionary histories with and without significant time delays. Although the FRB rate may also depend on host-galaxy properties in a more complex manner, such as a preference toward massive star-forming galaxies~\citep{2024Natur.635...61S}, a combination of star formation and stellar mass or multiple formation channels~\citep{2026ApJ...996...78H, 2025ApJ...991...85L}, modeling such detailed host dependencies is beyond the scope of this work.

\begin{figure*}[tbp]
	\centering
	\includegraphics[width=0.49\textwidth]{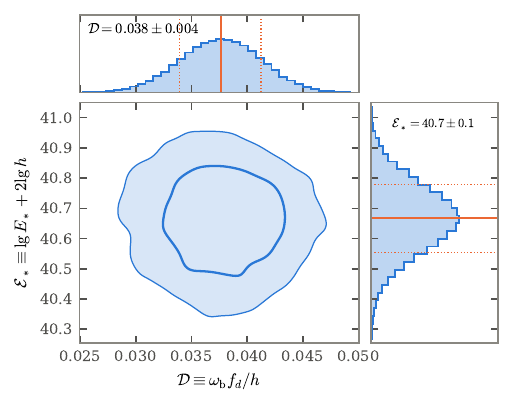}\hfill
	\includegraphics[width=0.49\textwidth]{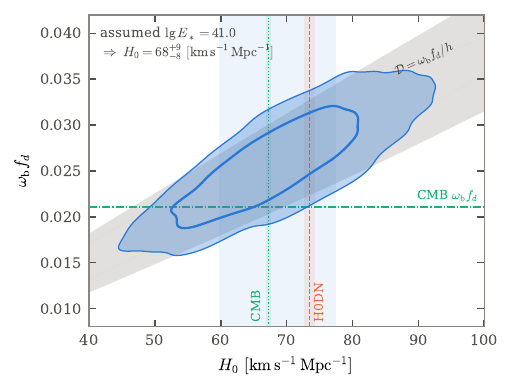}
	\caption{
		Joint posterior constraints from the analysis of 1893 CHIME/FRB Catalog~II events and 125 localized FRBs. Left panel: posterior of combinations $(\mathcal{D},\,\mathcal{E}_*)$, with $\mathcal{D}\equiv\omega_{\rm b}f_d/h$ and $\mathcal{E}_*\equiv\lg E_*+2\lg h$; the contours enclose $68\%$ and $95\%$ of the posterior, and the side panels show the one-dimensional marginalized posteriors, with the solid line marking the median and the dotted lines the $16$th--$84$th percentiles.
		Right panel: the posterior of $\mathcal{D}$ mapped onto the $(H_0,\omega_{\rm b}f_d)$ plane, which forms a ridge along $\omega_{\rm b}f_d=\mathcal{D}\,h$ (gray); $H_0$ and $\omega_{\rm b}f_d$ are degenerate along this direction, so neither can be constrained individually. 
		If the characteristic energy is fixed at $\lg E_*=41.0$, the posterior of $\mathcal{E}_*$ provides a constraint on $H_0$ (blue band with 68\% CL), which breaks the degeneracy and closes the joint constraint on $H_0$ and $\omega_{\rm b}f_d$ (blue contours), giving $H_0=68^{+9}_{-8}~\kmsMpc$ and $\omega_{\rm b}f_d=0.026\pm0.004$. The horizontal dash-dotted line marks the CMB-inspired reference value $\omega_{\rm b}f_d=0.022398\times0.94$~\citep{2026PhRvD.113h3504C,2025NatAs...9.1226C}.
		The latest CMB-inferred (green dotted line; $H_0=67.19\pm0.38~\kmsMpc$) and local distance-network (red dashed line; $H_0=73.50\pm0.81~\kmsMpc$) values of $H_0$~\citep{2026PhRvD.113h3504C,2026A&A...708A.166H} are marked for reference.
		\label{fig:qC}}
\end{figure*}

The distribution of $\mathrm{DM_{tot}}$ at a given redshift, $p_{\rm DM}(\mathrm{DM_{tot}}|z)$, is constructed by convolving the distributions of the individual DM components in Equation~(\ref{eq:dm_decompose}).
We model the Galactic ISM contribution $p_{\rm ISM}$ as a normal distribution centered on the NE2025 prediction~\citep{2026ApJ..1002....3O}, treat $\mathrm{DM_{halo}}$ as a free parameter, adopt a log-normal distribution with parameters $\mu_{\rm host}$ and $\sigma_{\rm host}$ for the host galaxy contribution $p_{\rm host}$, and describe the $\mathrm{DM_{cos}}$ contribution $p_{\rm cos}$ with a log-normal distribution whose width $\sigma_{\rm cos}$ is treated as a free parameter.
The full expressions are provided in Appendix~\ref{sec:app_dm}.

The Catalog~II population model is constrained with the detected sample through a hierarchical likelihood that accounts for measurement uncertainties and survey selection effects~\citep{2004AIPC..735..195L, 2019MNRAS.486.1086M,2024ApJ...962..169E}. This approach is commonly used in GW population analyses and has recently been applied to FRB redshift distributions~\citep{2025ApJ...989..124Z, 2026arXiv260709109W}. Under a scale-free prior (i.e., neglecting the information about the event rate), the hierarchical likelihood of the $N_{\rm obs}$ detected events is~\citep{2004AIPC..735..195L, 2019MNRAS.486.1086M,2024ApJ...962..169E}
\begin{equation}\label{eq:hierarchical-likelihood}
	\mathcal{L}_{\rm unloc}(\vec{d} |\Phi) \propto \prod_{i=1}^{N_{\mathrm{obs}}} \frac{\int p(d_i,{\rm det}|\theta)\, p_{\rm pop}(\theta|\Phi)\, {d}\theta}{\int P_{\rm det}(\theta)\, p_{\rm pop}(\theta|\Phi)\, {d}\theta}.
\end{equation}
Here $\theta=(z,\lg E,{\rm DM_{tot}})$ denotes the intrinsic parameters of each FRB, $\Phi$ is the set of hyperparameters describing the
population model, and $P_{\rm det}(\theta)$ is the detection probability of a burst with parameters $\theta$. For $P_{\rm det}$ we adopt the official two-dimensional selection function $S(\lg F,{\rm DM_{tot}})$ of CHIME/FRB Catalog~II~\citep{2026arXiv260626334M}, marginalized over pulse width and scattering time. 
The term $p(d_i,{\rm det}|\theta)$ in the numerator is the single-event likelihood of the $i$-th FRB, evaluated on its data $d_i=(\lg\widehat F_i,\widehat{\rm DM}_i)$ together with the fact that it was ``detected'', where $\lg\widehat F_i$ and $\widehat{\rm DM}_i$ are the reported fluence and dispersion measure in the catalog. 

It is worth noting that these catalog fluences cannot be used directly as measurements of the true burst fluences. Because the burst localization is too uncertain to correct for the attenuation of the CHIME primary and formed beams, CHIME/FRB fluences are computed assuming that each burst was detected along the meridian of the primary beam at the peak of a formed beam. The catalog fluences are therefore biased low and should be interpreted as lower limits on the true fluences~\citep{2026ApJS..283...34C}. 
We model the catalog fluence as 
\begin{equation}
	\lg\widehat F=\lg F-\delta+\epsilon,
\end{equation}
where $\delta\geq0$ is the attenuation of the true fluence $\lg F$ and $\epsilon$ denotes the measurement noise. 
We then construct the likelihood of the catalog fluence as a function of the true fluence $\lg F$, by marginalizing over the attenuation $\delta$, whose distribution we model from the CHIME/FRB Catalog~I injection campaign~\citep{2023AJ....165..152M,2021ApJS..257...59C}.
The resulting form of $p(d_i,{\rm det}|\theta)$ and its derivation are given in Appendix~\ref{sec:app_fluence}.

When analyzing the unlocalized sample alone under the delayed-SFR redshift model, we found strong degeneracies between the delay-time parameters and both $\mathcal{D}$ and $\mathcal{E}_*$, making the inferred constraints sensitive to the redshift distribution. To break these degeneracies, we combine the Catalog~II likelihood with a redshift-conditional DM likelihood for the localized FRBs,
{
\begin{equation}\label{eq:joint-likelihood}
	\mathcal{L}_{\rm joint}=\mathcal{L}_{\rm unloc}\times
	\prod_{j=1}^{N_{\rm loc}}p_{\rm DM}({\rm DM}_{{\rm tot},j}|z_j,\Phi_{\rm DM}).
\end{equation}
}
For each localized event, the redshift is fixed to its host-galaxy measurement, and $p_{\rm DM}$ includes the same $p_{\rm cos}$, host-galaxy, Galactic ISM, and Galactic halo model as for the unlocalized sample. This term contains no fluence, energy-distribution, redshift-distribution, or survey-selection factor. The two likelihoods share $\Phi_{\rm DM}=(\mathcal{D},\mu_{\rm host},\sigma_{\rm host},\mathrm{DM}_{\rm halo}, \sigma_{\rm cos})$.

The hyperparameters $\Phi$ of the model are $\mathcal{D}$ and $\mathcal{E}_*$ (defined in Equations~(\ref{eq:qdef}) and~(\ref{eq:qC})), the energy function slope $\gamma$, the host DM distribution parameters $\mu_{\rm host}$ and $\sigma_{\rm host}$, the Galactic halo contribution ${\rm DM_{halo}}$, the $p_{\rm cos}$ width $\sigma_{\rm cos}$, and the delay-time parameters $\lg[\mu_{\rm td}/(h^{-1}\,\mathrm{Gyr})]$ and $\sigma_{\rm td}$.
Given a prior $p(\Phi)$ on the hyperparameters (Table~\ref{tab:prio_cons} in Appendix~\ref{sec:app_contour}), the posterior is obtained via Bayes' theorem, $p(\Phi|\vec{d}) \propto \mathcal{L}_{\rm joint}(\vec{d}|\Phi)\,p(\Phi)$.
The integrals in Equation~(\ref{eq:hierarchical-likelihood}) are evaluated by Monte Carlo integration, and the joint posterior is sampled with \textsc{emcee} through the \textsc{bilby} interface~\citep{2019ApJS..241...27A}, as detailed in Appendix~\ref{sec:app_callike}.

\section{Results}

\begin{figure}[tbp]
	\centering
	\includegraphics[width=0.48\textwidth]{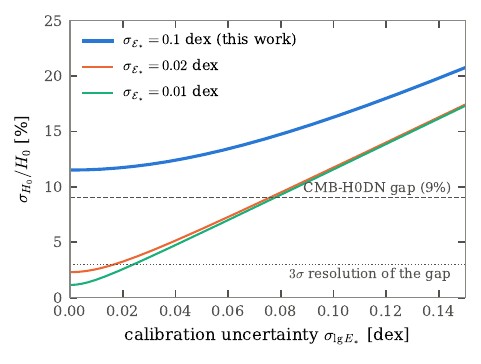}
	\caption{
		Relative statistical uncertainty on $H_0$ achievable through the energy-calibration route as a function of the calibration precision $\sigma_{\lg E_*}$. The blue curve uses the precision measured in this work, $\sigma_{\mathcal{E}_*}=0.1$~dex; the orange and green curves show improved precisions of $\sigma_{\mathcal{E}_*}=0.02$ and $0.01$~dex for comparison. The dashed line marks the $\simeq9\%$ difference between the latest CMB-inferred and local distance-network determinations of $H_0$~\citep{2026PhRvD.113h3504C,2026A&A...708A.166H} (relative to $H_0\simeq70~\kmsMpc$), and the dotted line marks the statistical precision needed for a $3\sigma$ resolution of that difference.
		\label{fig:forecast}}
\end{figure}

The unlocalized FRB sample we use here is taken from the latest CHIME/FRB Catalog II release, which comprises 3641 unique sources detected between 25 July 2018 and 15 September 2023~\citep{2026ApJS..283...34C}.
We adopt the observed $\widehat{\rm DM}$ values derived using the \texttt{fitburst} routine, and recompute the Galactic $\mathrm{DM_{ISM}}$ along each sight line with the NE2025 model~\citep{2026ApJ..1002....3O}.
We select a subsample by retaining only events that satisfy all the following criteria: 
(1) non-repeating FRBs; 
(2) events with \texttt{excluded\_flag=0}, \texttt{citizen\_science\_flag=0}, and \texttt{sidelobe\_flag=0}; 
(3) events with a \texttt{bonsai} signal-to-noise ratio greater than 12; 
(4) events with observed $\widehat{\mathrm{DM}}\geq100~\pccm$ and positive $\mathrm{DM_{exISM}}=\widehat{\mathrm{DM}}-\mathrm{DM_{ISM}}$, ensuring an extragalactic origin; 
and (5) events with a finite reported scattering time and a measured fluence greater than $0.1$~Jy~ms. 
Applying these criteria yields a final sample of 1893 FRBs.
We additionally use a localized FRB sample compiled from the 124-event catalog of Ref.~\citep{2026PhRvD.114d3537L}, augmented by 7 additional localized FRBs: FRB20231230A~\citep{2025ApJS..280....6C}, FRB20240304B~\citep{2025arXiv250801648C}, FRB20250316A~\citep{2025ApJ...989L..48C}, and four DSA-110 events (FRB20230913G, FRB20240104A, FRB20240203D, and FRB20240224A) from Ref.~\citep{2026arXiv260930616V}. 
Starting from these 131 entries, we require $z>0.01$ and $\mathrm{DM}-\mathrm{DM}_{\rm ISM}>0$, and exclude FRB20221027A due to its ambiguous host-galaxy association. This leaves 125 localized FRBs spanning $0.0111\leq z\leq2.148$. Their measurements enter through the redshift-conditional DM likelihood in Equation~(\ref{eq:joint-likelihood}).

The marginalized posterior distributions of $\mathcal{D}$ and $\mathcal{E}_*$ are shown in the left panel of Figure~\ref{fig:qC}, while those of the remaining parameters are summarized in Table~\ref{tab:prio_cons} and presented in Figure~\ref{fig:A_contour} in Appendix~\ref{sec:app_contour}.
We obtain
\begin{equation*}
	\mathcal{D}=0.038\pm0.004,\qquad \mathcal{E}_*=40.7\pm0.1,
\end{equation*}
quoted as the median and the $68\%$ CL.
In the right panel of Figure~\ref{fig:qC}, the gray ridge shows the posterior of $\mathcal{D}$ mapped onto the $(H_0,\omega_{\rm b}f_d)$ plane along the relation $\omega_{\rm b}f_d=\mathcal{D}\,h$.
The measured $\mathcal{D}$ can be compared with the expectation from independent probes. Adopting $100\omega_{\rm b}=2.2398\pm0.0095$ and $h=0.6719$ from the latest CMB measurements~\citep{2026PhRvD.113h3504C}, together with $f_d=0.94\pm0.05$~\citep{2025NatAs...9.1226C}, implies $\mathcal{D}=\omega_{\rm b}f_d/h\simeq0.031\pm0.002$, which is consistent with our measurement $\mathcal{D}=0.038\pm0.004$ within the $2\sigma$ CL.

More importantly, if the characteristic energy $E_*$ of the FRB energy distribution becomes known---for example, from the physics of the emission mechanism or from a distance-calibrated subpopulation---then $h$ is determined by $\mathcal{E}_*$ alone, $h=10^{(\mathcal{E}_*-\lg E_*)/2}$, and $\omega_{\rm b}f_d$ then follows.
As an illustration, the right panel of Figure~\ref{fig:qC} shows this for an assumed $\lg E_*=41.0$. The posterior of $\mathcal{E}_*$ translates into a constraint on $H_0$ (blue band), which intersects the degeneracy direction from $\mathcal{D}$ (gray band) and closes the joint constraint on $H_0$ and $\omega_{\rm b}f_d$ (blue contours), giving
\begin{equation*}
	H_0=68^{+9}_{-8}~\kmsMpc ~{\rm and ~} \omega_{\rm b}f_d=0.026\pm0.004.
\end{equation*}

We note that the quoted error bars reflect statistical uncertainties under the adopted population and DM models. While our hierarchical framework already marginalizes over key nuisance parameters, including the delay-time parameters, the host DM parameters, $\mathrm{DM}_{\rm halo}$, $\sigma_{\rm cos}$, and a $30\%$ uncertainty on $\mathrm{DM}_{\rm ISM}$, residual systematic uncertainties associated with the choice of functional forms remain. In particular, alternative parameterizations of the intrinsic redshift distribution $p_z(z)$ or energy distribution $p_E(E)$ may shift the inferred $\mathcal{E}_*$, whereas different prescriptions for $p_{\rm cos}$, $p_{\rm host}$, or the Galactic electron-density model may bias $\mathcal{D}$ and, indirectly, $\mathcal{E}_*$. Such model-dependent uncertainties remain common challenges in FRB cosmology, and quantifying them in detail will require a better understanding of FRB progenitors, emission mechanisms, and host environments in future work.

We now assess the statistical precision required for this route to distinguish between the early- and late-Universe determinations of $H_0$. The latest CMB-inferred and local distance-network (H0DN) values are $H_0=67.19\pm0.38~\kmsMpc$ and $73.50\pm0.81~\kmsMpc$, respectively~\citep{2026PhRvD.113h3504C,2026A&A...708A.166H}, differing by $\simeq9\%$. Since $\mathcal{E}_*=\lg E_*+2\lg h$, error propagation gives the relative uncertainty on $H_0$:
$\frac{\sigma_{H_0}}{H_0}=\frac{\ln10}{2}\sqrt{\sigma_{\mathcal{E}_*}^2+\sigma_{\lg E_*}^2}$,
which is shown in Figure~\ref{fig:forecast}. With the $\sigma_{\mathcal{E}_*}=0.1$~dex measured in this work, an exact calibration of $E_*$ ($\sigma_{\lg E_*}=0$) yields $\sigma_{H_0}/H_0\simeq 12 \%$ (blue curve); improving the population constraint to $\sigma_{\mathcal{E}_*}=0.02$ or $0.01$~dex lowers this floor accordingly (orange and green curves). From statistical error propagation alone (assuming fixed population and DM models without accounting for systematic uncertainties), reaching $\sigma_{H_0}/H_0\simeq3\%$ (dotted line), which corresponds to a $3\sigma$ statistical separation of the $\simeq9\%$ difference, requires $\sigma_{\mathcal{E}_*}$ and $\sigma_{\lg E_*}$ to both be at the $\simeq0.02$~dex level.


\section{Conclusion}
In summary, we propose a method to break the $H_0$--$\omega_{\rm b}f_d$ degeneracy of FRBs using information contained in the FRB data themselves. 
Although the DM--redshift relation alone constrains only the combination $\mathcal{D}=\omega_{\rm b}f_d/h$, the fluences constrain the energy distribution through a different combination, $\mathcal{E}_*=\lg E_*+2\lg h$, independently of $\omega_{\rm b}f_d$. Consequently, any characteristic scale of the energy distribution, such as the cutoff energy $E_*$, can provide information on the Hubble constant.
Once $E_*$ is calibrated, $H_0$ can be inferred directly from $\mathcal{E}_*$; the measured $\mathcal{D}$ then further fixes $\omega_{\rm b}f_d=\mathcal{D}\,h$, thereby breaking the degeneracy so that $H_0$ and $\omega_{\rm b}f_d$ are determined simultaneously without any external prior on $\omega_{\rm b}$ or $H_0$. 
We implement this idea through a joint hierarchical Bayesian analysis of 1893 non-repeating FRBs from CHIME/FRB Catalog~II and 125 localized FRBs. We obtain $\mathcal{D}=0.038\pm0.004$ and $\mathcal{E}_*=40.7\pm0.1$. For an assumed $\lg E_*=41.0$, these yield $H_0=68^{+9}_{-8}~\kmsMpc$ and $\omega_{\rm b}f_d=0.026\pm0.004$.
We emphasize that, beyond the statistical errors reported here, quantifying the systematic uncertainties associated with alternative redshift-evolution models, energy-function forms, and DM component parameterizations will be an important direction for future work.
Our results indicate that, if $E_*$ can be calibrated with localized nearby FRBs whose host galaxies have independent distance measurements, FRBs can measure $H_0$ and the diffuse baryon density simultaneously.

\begin{acknowledgements}
	This work is supported by the National Natural Science Foundation of China (grant Nos. 12603008, 12321003, 12422307, 12373053, and 12275080), 
	the Strategic Priority Research Program of the Chinese Academy of Sciences (grant No. XDB0550400), the National Key R\&D 
	Program of China (grant Nos. 2024YFA1611704 and 2024YFA1611700), China Postdoctoral Science Foundation (grant No. 2025M783235), Postdoctoral Fellowship Program of CPSF (grant No. GZC20261721), and the Specialized Research Fund for State Key Laboratory of Radio Astronomy and Technology.
\end{acknowledgements}

\onecolumngrid
\appendix
\setcounter{secnumdepth}{4}

\section{Construction of DM distribution}\label{sec:app_dm}

For an FRB with a known redshift, the distribution of $\mathrm{DM_{tot}}$ can be expressed as
\begin{equation}
	p_{\rm DM}(\mathrm{DM_{tot}}|z) = \int_{0}^{\mathrm{DM_{tot}}} p_{\rm ext}(\mathrm{DM_{tot}}-\mathrm{DM_{ISM}}-\mathrm{DM_{halo}}|z) \times p_{\rm ISM}(\mathrm{DM_{ISM}}|\mu_{\rm ISM}) \,{d}\mathrm{DM_{ISM}}.
\end{equation}
Here $p_{\rm ISM}$ is the distribution of $\mathrm{DM}_{\rm ISM}$, assumed to be a normal distribution with mean $\mu_{\mathrm{ISM}}$ calculated from the latest Galactic electron density model (NE2025)~\citep{2026ApJ..1002....3O}, and the standard deviation is conservatively assumed to be $\sigma_{\mathrm{ISM}} = 0.3\,\mu_{\mathrm{ISM}}$, motivated by the approximately 30\% rms fractional distance-estimation uncertainty of the NE2025 model.
The value of $\mathrm{DM_{halo}}$ is treated as a free parameter and constrained in the analysis.
$p_{\rm ext}(\mathrm{DM_{ext}}|z)$ is the distribution of $\mathrm{DM}_{\rm ext}$, which can be constructed by modeling the distributions of $\mathrm{DM_{host}}$ and $\mathrm{DM_{cos}}$:
\begin{equation}\label{eq:Pext|z}
	p_\mathrm{ext}(\mathrm{DM_{ext}}|z) =  \int_{0}^{ \mathrm{DM}_{\mathrm{ext}}(1+z) } 
	p_{\mathrm{host}}(\mathrm{DM}_{\mathrm{host}}) 
	\times p_{\mathrm{cos}}( \mathrm{DM}_{\mathrm{ext}} -\mathrm{DM}_{\mathrm{host}}/(1+z)\,|\,z)
	\ d\mathrm{DM}_{\mathrm{host}}, 
\end{equation}
where the $p_{\mathrm{host}}$ is the distribution of $\mathrm{DM_{host}}$ in the FRB rest frame. It is commonly modeled using a log-normal distribution~\citep{2020Natur.581..391M}, characterized by the parameters $\mu_\mathrm{host}$ and $\sigma_{\mathrm{host}}$:
\begin{equation}\label{eq:P_host}
	p_\mathrm{host}(\mathrm{DM}_\mathrm{host}) = 
	\frac{1}{\sqrt{2\pi} \, \mathrm{DM}_\mathrm{host} \, \sigma_{\mathrm{host}}} 
	\times\exp\left[
	-\frac{\left(\ln \mathrm{DM}_\mathrm{host} - \mu_{\mathrm{host}}\right)^2}{2\sigma_{\mathrm{host}}^2}
	\right],
\end{equation}
which we treat as free parameters to be constrained jointly with the others. 
We adopt a log-normal distribution for $\mathrm{DM_{cos}}$:
{
\begin{equation}\label{eq:P_cos}
	p_{\mathrm{cos}}(\mathrm{DM_{cos}}\,|\,z)=
	\frac{1}{\sqrt{2\pi}\,\sigma_{\rm cos}\,\mathrm{DM_{cos}}}
	\exp\!\left\{-\frac{\left[\ln\!\left(\mathrm{DM_{cos}}/\langle\mathrm{DM_{cos}}\rangle(z)\right)\right]^2}{2\sigma_{\rm cos}^2}\right\},
	\qquad \mathrm{DM_{cos}}>0.
\end{equation}
}
The parameter $\sigma_{\rm cos}$ is treated as a free parameter with a uniform prior (Table~\ref{tab:prio_cons}).

\section{Construction of the single-event likelihood}\label{sec:app_fluence}

\begin{figure}[tbp]
	\centering
	\parbox[c]{0.5\textwidth}{\centering\includegraphics[width=\linewidth]{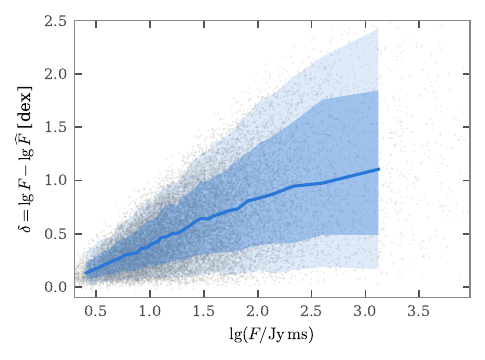}}\hfill
	\caption{
		Attenuation $\delta$ of the 21990 injections, plotted against the injected fluence $F^{\rm inj}$. The solid line and the shaded bands show the running median and the 68\% and 95\% ranges, which summarize the empirical $p(\delta|\lg F,{\rm det})$ entering Equation~(\ref{eq:fluence_exact}). The distribution broadens strongly with $\lg F$ because brighter bursts remain detectable farther from the beam center. 
		\label{fig:pdelta}}
\end{figure}

In the hierarchical likelihood, $p(d_i,{\rm det}|\theta)$ is the single-event likelihood of burst $i$ given the intrinsic parameters $\theta$ and can be rewritten as~\citep{2019MNRAS.486.1086M,2024ApJ...962..169E}
\begin{equation}\label{eq:det_factor}
	p(d_i,{\rm det}|\theta)=P_{\rm det}(\theta)\,p(d_i|\theta,{\rm det})
	=S(\lg F,{\rm DM_{tot}})\,p(d_i|\theta,{\rm det}),
\end{equation}
where the observations are $d_i=(\lg\widehat F_i,\widehat{\rm DM}_i)$, and $p(d_i|\theta,{\rm det})$ is the distribution of the data of a burst with parameters $\theta$ given that it is detected.
We first derive the fluence part of $p(d_i|\theta,{\rm det})$, i.e., $p(\lg\widehat F_i|\theta,{\rm det})$, and the DM part is included later.
CHIME/FRB catalog fluences are computed assuming that each burst was detected along the meridian of the primary beam at the peak of a formed beam~\citep{2026ApJS..283...34C}. 
The catalog value $\widehat F$ is therefore a lower limit on the true fluence $F$, and treating $\lg\widehat F$ as an unbiased measurement of $\lg F$ would systematically underestimate the burst energies.
Thus, we model the relation between the catalog and true fluences in logarithmic space as
\begin{equation}\label{eq:fluence_model}
	\lg\widehat F=\lg F-\delta+\epsilon,
\end{equation}
where $\delta\geq0$ is the attenuation and $\epsilon$ is the statistical error of the catalog fluence measurement.
For events with $\sigma_\epsilon\leq1$~dex, we assume $\epsilon$ to follow a Gaussian distribution, $\epsilon\sim\mathcal N(0,\sigma_\epsilon^2)$, with $\sigma_\epsilon=\sigma_F/(\ln10\,\widehat F)$ propagated into logarithmic space from the reported fluence uncertainty $\sigma_F$.
For events with $\sigma_\epsilon>1$~dex, corresponding to a fluence uncertainty $\sigma_F>\ln10\,\widehat F\simeq2.3\,\widehat F$, this Gaussian distribution is no longer a valid approximation in the logarithmic space, and we instead model the catalog fluence as the attenuated true fluence plus Gaussian noise added in linear space, $\widehat F=F\,10^{-\delta}+\epsilon_F$ with $\epsilon_F\sim\mathcal N(0,\sigma_F^2)$, corresponding to $\epsilon=\lg\!\left(1+\epsilon_F/(F\,10^{-\delta})\right)$ in Equation~(\ref{eq:fluence_model}).
We denote by $p(\lg\widehat F|\lg F,\delta)$ the conditional distribution of $\lg\widehat F$ at fixed $\lg F$ and $\delta$ implied by these error models.

For the fluence likelihood, the attenuation $\delta$ of an observed burst is not measured, so the single-event likelihood entering the hierarchical likelihood is obtained by marginalizing $p(\lg\widehat F|\lg F,\delta)$ over $\delta$:
\begin{equation}
	p(\lg\widehat F_i|\theta,{\rm det}) = p(\lg\widehat F_i|\lg F,{\rm det})=\int p(\lg\widehat F_i|\lg F,\delta,{\rm det})\,p(\delta|\lg F,{\rm det})\,d\delta .
\end{equation}
Here the likelihood is written as a function of $\lg F$ rather than of $\theta$, because the intrinsic parameters $\theta$ enter it only through $\lg F$ via the energy--fluence relation (Equation~(\ref{eq:escale})).
We then assume that, once the attenuation $\delta$ and $\lg F$ are accounted for, the detection probability no longer depends on $\lg\widehat F$. This gives $p(\lg\widehat F_i|\lg F,\delta,{\rm det})=P({\rm det}|\lg\widehat F_i,\lg F,\delta)\,p(\lg\widehat F_i|\lg F,\delta)/P({\rm det}|\lg F,\delta)\simeq p(\lg\widehat F_i|\lg F,\delta)$, and thus 
\begin{equation}\label{eq:fluence_exact}
	p(\lg\widehat F_i|\theta,{\rm det}) \simeq \int p(\lg\widehat F_i|\lg F,\delta) \,p(\delta|\lg F,{\rm det})\,d\delta.
\end{equation}
Here $p(\delta|\lg F,{\rm det})$ is the attenuation distribution of detected bursts with fluence $\lg F$.
This means that once $p(\delta|\lg F,{\rm det})$ is known, the fluence likelihood can be estimated.


To estimate this distribution, we use the CHIME/FRB Catalog~I injection campaign~\citep{2023AJ....165..152M,2021ApJS..257...59C}. In that campaign, synthetic bursts with known injected properties were inserted into the live CHIME/FRB intensity data stream and processed by the same detection pipeline as real bursts. The released injection data comprise $5\times10^6$ synthetic bursts, of which $\simeq8.5\times10^4$ were actually injected~\footnote{\url{https://chime-frb-open-data.github.io/injections/}}. For each injected burst, both its injected properties and its detection outcome are recorded.
We therefore use only the injections that were actually detected by the pipeline with signal-to-noise ratio $\texttt{bonsai\_snr}\geq12$ and $|\texttt{beam\_x}|\leq5$, leaving 21990 injections.

For each selected injection, two recorded quantities enter the estimate of $\delta$: the injected fluence $F^{\rm inj}$ (\texttt{fluence}), i.e., the true band mean fluence of the synthetic burst, and the injected fluence spectrum $F^{\rm inj}_\nu$ (\texttt{fluence\_spectrum}), which describes how the burst fluence is distributed over the 1024 channels spanning 400--800~MHz after modulation by the beam and is normalized such that its channel sum $\sum_\nu F^{\rm inj}_\nu$ gives the beam-modulated fluence of the burst.
We assume that the attenuation of each injection is given by the difference of these two quantities, $\delta\simeq\lg F^{\rm inj}-\lg\left(\sum_\nu F_\nu^{\rm inj}\right)$.
The attenuations $\delta$ of these injections are shown in Figure~\ref{fig:pdelta} as a function of the injected fluence, with the running median and percentile ranges representing the empirical $p(\delta|\lg F^{\rm inj},{\rm det})$.
The fluence likelihood of event $i$ is then obtained using Equation~(\ref{eq:fluence_exact}).
Including the measurement of $\widehat{\rm DM}_i$ in the likelihood function, and assuming that for detected bursts of a given fluence, the attenuation is independent of the DM, we finally obtain:
\begin{equation}
	p(d_i|\theta,{\rm det}) = p(\widehat{\rm DM}_i|{\rm DM_{tot}}) p(\lg\widehat F_i|\lg F,{\rm det}),
\end{equation}
and
\begin{equation}\label{eq:jointlike}
	p(d_i,{\rm det}|\theta)\simeq S(\lg F,{\rm DM_{tot}})\,p(\widehat{\rm DM}_i|{\rm DM_{tot}})\int p(\lg\widehat F_i|\lg F,\delta)\,p(\delta|\lg F,{\rm det})\,d\delta,
\end{equation}
where we use a Gaussian likelihood for $\widehat{\rm DM}_i$ with the measurement error $\sigma_{{\rm DM},i}$.

\section{Calculation of Hierarchical Likelihood}\label{sec:app_callike}

For the unlocalized contribution, we evaluate the numerator and denominator of Equation~(\ref{eq:hierarchical-likelihood}) by Monte Carlo integration.
For an integral $\int g(u)\,du$, if samples $u_k$ are drawn from a normalized reference distribution $\pi(u)$ whose support covers that of $g(u)$, the integral can be estimated as
\begin{equation}\label{eq:monte_carlo}
	\int g(u)\,du
	=
	\int \pi(u)\frac{g(u)}{\pi(u)}\,du
	\approx
	\frac{1}{N}\sum_{k=1}^{N}\frac{g(u_k)}{\pi(u_k)} .
\end{equation}
The choice of $\pi(u)$ does not change the expectation value of the estimator.

For the numerator of event $i$, we need to calculate 
\begin{equation}
	\int\int\int S(\lg F,{\rm DM_{tot}})\, p(\widehat{\rm DM}_i|{\rm DM_{tot}}) p(\lg\widehat F_i|\lg F,{\rm det})\, p_{\rm pop}(z, \lg E(z, \lg F), {\rm DM_{tot}} |\Phi)\, dz \, {d}\lg F \, d\mathrm{DM_{tot}}.
\end{equation}
Here we integrate over $\lg F$ instead of $\lg E$, since at fixed $z$, Equation~(\ref{eq:escale}) gives $\partial\lg E/\partial\lg F=1$, so that $d\theta=dz\,d\lg F\,d\mathrm{DM_{tot}}$.
If we convert the fluence likelihood $p(\lg\widehat F_i|\lg F,{\rm det})$ to a distribution of $\lg F$, 
and the DM likelihood $p(\widehat{\rm DM}_i|\mathrm{DM_{tot}})$ to that of $\mathrm{DM_{tot}}$,
we can define two reference distributions as
\begin{eqnarray}\label{eq:piF_i}
	\pi_{F,i}(\lg F)&=&\frac{p(\lg\widehat F_i|\lg F,{\rm det})}{Z_i}, \\
	\pi_{{\rm DM},i}(\mathrm{DM_{tot}})&=&p(\widehat{\rm DM}_i|\mathrm{DM_{tot}}),
\end{eqnarray}
where $Z_i\equiv\int p(\lg\widehat F_i|\lg F,{\rm det})\,d\lg F$ is a normalization constant that depends only on the data of event $i$ and not on $\Phi$, while $\pi_{{\rm DM},i}$ is already normalized to unity, since the Gaussian $p(\widehat{\rm DM}_i|\mathrm{DM_{tot}})$ is symmetric in $\widehat{\rm DM}_i$ and $\mathrm{DM_{tot}}$.
Then, we rewrite the numerator as 
\begin{equation}
	\int\int\int S(\lg F,{\rm DM_{tot}})\, \pi_{{\rm DM},i}(\mathrm{DM_{tot}}) Z_i \,\pi_{F,i}(\lg F)\, p_{\rm pop}(z, \lg E(z, \lg F), {\rm DM_{tot}} |\Phi)\, dz \, {d}\lg F \, d\mathrm{DM_{tot}}.
\end{equation}
This form means that we can use the reference distributions $\pi_{F,i}$ and $\pi_{{\rm DM},i}$ to draw samples of $\lg F$ and $\mathrm{DM_{tot}}$ respectively, to integrate over $\lg F$ and $\mathrm{DM_{tot}}$.
Since the distribution of $\mathrm{DM_{tot}}$ is expressed as the convolution of $p_{\rm ext}$ and $p_{\rm ISM}$, we can similarly draw $\mathrm{DM_{ISM}}$ from the reference distribution $\pi_{{\rm ISM},i}(\mathrm{DM_{ISM}})=p_{\rm ISM}(\mathrm{DM_{ISM}}|\mu_{{\rm ISM},i})$, where $\mu_{{\rm ISM},i}$ is the NE2025 prediction along the sight line of event $i$.
For the redshift, we draw samples from a piecewise-uniform reference distribution $\pi_z(z)$, with segments $(0.01,0.5)$, $(0.5,1)$, $(1,2)$, and $(2,2.5)$ carrying probabilities $0.3$, $0.4$, $0.2$, and $0.1$, respectively.
We draw $N_{\rm s}=1.5\times10^4$ Monte Carlo samples from the reference distributions $\pi_z$, $\pi_{F,i}$, $\pi_{{\rm DM},i}$, and $\pi_{{\rm ISM},i}$, and calculate the numerator term of likelihood (Equation~(\ref{eq:hierarchical-likelihood})) as
\begin{eqnarray}\label{eq:num-est}
	&&\int  p(d_i,{\rm det}|\theta)\, p_{\rm pop}(\theta|\Phi)\,d\theta
	\propto \nonumber \\
	&&\frac{1}{N_{\rm s}}\sum_{k=1}^{N_{\rm s}}
	\frac{
		S(\lg F_k,\mathrm{DM}_{{\rm tot},k})\,
		p_z(z_k)\,
		p_{\lg E}\!\left( \lg E(z_k,\lg F_k) \right)
		p_{\rm ext}\!\left(
		\mathrm{DM}_{{\rm tot},k}
		- \mathrm{DM}_{{\rm ISM},k}
		- \mathrm{DM}_{\rm halo}
		\middle| z_k
		\right)
	}{
		\pi_z(z_k)
	} ,
\end{eqnarray}
where the constant $Z_i$, as well as the normalization of $p_{\rm ISM}$, does not depend on $\Phi$ and is dropped in the inference.

For the denominator, which is not tied to any individual event, we draw $N_{\rm s}=4\times10^7$ random samples from the reference distribution
\begin{equation}
	\pi(z,\lg F,\mathrm{DM}_{\rm tot})
	=
	\pi_z(z)\,\pi_F(\lg F)\,\pi_{\rm DM}(\mathrm{DM}_{\rm tot}),
\end{equation}
with $\pi_z(z)$ the same piecewise-uniform distribution as in the numerator, $\pi_F$ piecewise-uniform over $-1<\lg F<6.5$ with probabilities $0.05$, $0.10$, $0.20$, $0.20$, $0.15$, $0.10$, $0.10$, $0.05$, and $0.05$ assigned to the intervals $(-1,0)$, $(0,0.5)$, $(0.5,1)$, $(1,1.5)$, $(1.5,2)$, $(2,2.5)$, $(2.5,3)$, $(3,3.5)$, and $(3.5,6.5)$ respectively, chosen to concentrate samples near the detected sample while retaining coverage of the bright tail, and a log-normal $\pi_{\rm DM}$ with median $650~\pccm$ and logarithmic width $\sigma=1$, truncated to $1<\mathrm{DM}_{\rm tot}<5000~\pccm$. The integration domain is restricted to $0.01\leq z\leq2.5$ and $\mathrm{DM_{tot}}\leq5000~\pccm$ in both the numerator and the denominator. The redshift limit extends beyond the largest redshift among currently localized FRBs, $z\simeq2.148$~\citep{2025arXiv250801648C}.

A special treatment is required for $\mathrm{DM_{ISM}}$ in the denominator. In the numerator, the distribution $p_{\rm ISM}$ is specified for each FRB using the NE2025 model prediction along its sky direction. However, since the denominator reflects the detectable number over the sky directions of the survey, the mean value $\mu_{\rm ISM}$ in $p_{\rm ISM}$ should in principle be averaged over the sky distribution of the survey. 
We therefore introduce a discrete empirical distribution $p_{\mu_{\rm ISM}}(\mu_{\rm ISM})$ for the mean Galactic ISM contribution in the denominator. This distribution is constructed from the NE2025-predicted
$\mu_{\rm ISM}$ values along the 1893 selected FRB sight lines used in the analysis. 
For each Monte Carlo sample, we draw $\mu_{{\rm ISM},k}$ from this empirical distribution, and then draw $\mathrm{DM_{ISM}}_{,k}$ from the corresponding $p_{\rm ISM}$ with the mean $\mu_{{\rm ISM},k}$. Equivalently, this replaces the sight line dependent $p_{\rm ISM}$ in the denominator by
\begin{equation}
	\langle p_{\rm ISM}\rangle(\mathrm{DM}_{\rm ISM})
	=
	\int
	p_{\mu_{\rm ISM}}(\mu_{\rm ISM})
	p_{\rm ISM}(\mathrm{DM}_{\rm ISM}|
	\mu_{\rm ISM})
	d\mu_{\rm ISM}.
\end{equation}
The denominator is then calculated as
\begin{eqnarray}\label{eq:den-est}
	&& \int P_{\rm det}(\theta)\, p_{\rm pop}(\theta|\Phi)\, {d}\theta 
	\approx \nonumber \\
	&&\frac{1}{N_{\rm s}}\sum_{k=1}^{N_{\rm s}}
	\frac{
		S(\lg F_k,\mathrm{DM}_{{\rm tot},k})\,
		p_z(z_k)\,
		p_{\lg E}\!\left( \lg E(z_k,\lg F_k) \right)
		p_{\rm ext}\!\left(
		\mathrm{DM}_{{\rm tot},k}
		- \mathrm{DM}_{{\rm ISM},k}
		- \mathrm{DM}_{\rm halo}
		\middle| z_k
		\right)
	}{
		\pi_z(z_k)\,\pi_F(\lg F_k)\,\pi_{\rm DM}(\mathrm{DM}_{{\rm tot},k})
	} .
\end{eqnarray}

\section{Priors and posterior constraints}\label{sec:app_contour}

\begin{figure*}[tbp]
	\centering
	\includegraphics[width=0.75\textwidth]{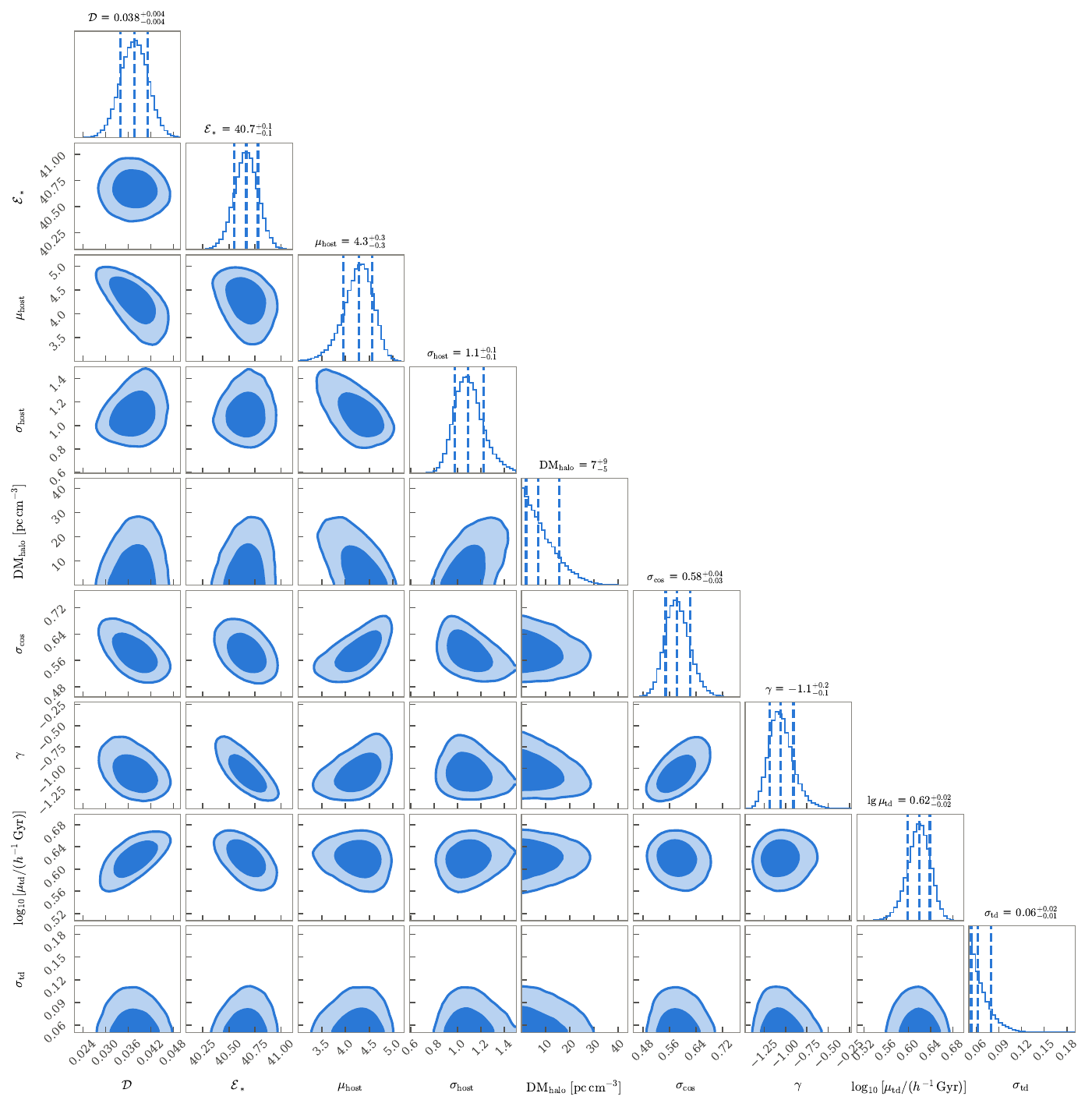}
	\caption{The one-dimensional posterior distributions and two-dimensional confidence regions (with contours enclosing $68\%$ and $95\%$ of the posterior) for the free hyperparameters, derived from the joint analysis of 1893 CHIME/FRB Catalog~II events and 125 localized FRBs. The dashed lines in the 1D panels mark the median and the $16$th--$84$th percentiles quoted above each panel.
		\label{fig:A_contour}}
\end{figure*}

A summary of the priors on the free hyperparameters is given in Table~\ref{tab:prio_cons}. 
The one-dimensional posterior distributions and two-dimensional confidence regions (with contours enclosing $68\%$ and $95\%$ of the posterior) for the free hyperparameters, derived from the joint analysis of 1893 CHIME/FRB Catalog~II events and 125 localized FRBs, are shown in Figure~\ref{fig:A_contour}.
The corresponding median values and $68\%$ CLs are listed in Table~\ref{tab:prio_cons}.

\begin{table}[htbp]
	\centering
	\caption{\label{tab:prio_cons} Priors and constraints on the free hyperparameters. All priors are uniform over the listed ranges.
		Listed are the medians and the $68\%$ CLs of the marginalized posteriors.
	}
	
	\begin{tabular}{l r r}
		\hline
		\hline
		Parameter \quad\quad &\quad\quad Uniform prior  &\quad\quad Constraint \\
		\hline
		$\mathcal{D}\equiv\omega_{\rm b}f_d/h$ & $(0.01,0.05)$ & $0.038\pm0.004$ \\
		$\mathcal{E}_*\equiv\lg E_*+2\lg h$ & $(40,43.5)$ & $40.7\pm0.1$  \\
		$\gamma$ & $(-3,0)$ & $-1.1^{+0.2}_{-0.1}$  \\
		\hline
		$\mu_{\mathrm{host}}$ & $(3,6)$ & $4.3\pm0.3$  \\
		$\sigma_{\mathrm{host}}$ & $(0.1,1.5)$ & $1.1\pm0.1$  \\
		$\mathrm{DM}_{\mathrm{halo}}~[\pccm]$ & $(0,50)$ & $7^{+9}_{-5}$  \\
		$\sigma_{\mathrm{cos}}$ & $(0.05,2)$ & $0.58^{+0.04}_{-0.03}$  \\
		$\lg[\mu_{\mathrm{td}}/(h^{-1}\,\mathrm{Gyr})]$ & $(-2,1)$ & $0.62\pm0.02$  \\
		$\sigma_{\mathrm{td}}$ & $(0.05,2)$ & $0.06^{+0.02}_{-0.01}$  \\
		\hline
	\end{tabular}
\end{table}

\twocolumngrid

\bibliographystyle{apsrev4-1}
\bibliography{ref_ADS}

\begin{thebibliography}{132}%
\makeatletter
\providecommand \@ifxundefined [1]{%
 \@ifx{#1\undefined}
}%
\providecommand \@ifnum [1]{%
 \ifnum #1\expandafter \@firstoftwo
 \else \expandafter \@secondoftwo
 \fi
}%
\providecommand \@ifx [1]{%
 \ifx #1\expandafter \@firstoftwo
 \else \expandafter \@secondoftwo
 \fi
}%
\providecommand \natexlab [1]{#1}%
\providecommand \enquote  [1]{``#1''}%
\providecommand \bibnamefont  [1]{#1}%
\providecommand \bibfnamefont [1]{#1}%
\providecommand \citenamefont [1]{#1}%
\providecommand \href@noop [0]{\@secondoftwo}%
\providecommand \href [0]{\begingroup \@sanitize@url \@href}%
\providecommand \@href[1]{\@@startlink{#1}\@@href}%
\providecommand \@@href[1]{\endgroup#1\@@endlink}%
\providecommand \@sanitize@url [0]{\catcode `\\12\catcode `\$12\catcode
  `\&12\catcode `\#12\catcode `\^12\catcode `\_12\catcode `\%12\relax}%
\providecommand \@@startlink[1]{}%
\providecommand \@@endlink[0]{}%
\providecommand \url  [0]{\begingroup\@sanitize@url \@url }%
\providecommand \@url [1]{\endgroup\@href {#1}{\urlprefix }}%
\providecommand \urlprefix  [0]{URL }%
\providecommand \Eprint [0]{\href }%
\providecommand \doibase [0]{http://dx.doi.org/}%
\providecommand \selectlanguage [0]{\@gobble}%
\providecommand \bibinfo  [0]{\@secondoftwo}%
\providecommand \bibfield  [0]{\@secondoftwo}%
\providecommand \translation [1]{[#1]}%
\providecommand \BibitemOpen [0]{}%
\providecommand \bibitemStop [0]{}%
\providecommand \bibitemNoStop [0]{.\EOS\space}%
\providecommand \EOS [0]{\spacefactor3000\relax}%
\providecommand \BibitemShut  [1]{\csname bibitem#1\endcsname}%
\let\auto@bib@innerbib\@empty
\bibitem [{\citenamefont {{Lorimer}}\ \emph {et~al.}(2007)\citenamefont
  {{Lorimer}}, \citenamefont {{Bailes}}, \citenamefont {{McLaughlin}},
  \citenamefont {{Narkevic}},\ and\ \citenamefont
  {{Crawford}}}]{2007Sci...318..777L}%
  \BibitemOpen
  \bibfield  {author} {\bibinfo {author} {\bibfnamefont {D.~R.}\ \bibnamefont
  {{Lorimer}}}, \bibinfo {author} {\bibfnamefont {M.}~\bibnamefont {{Bailes}}},
  \bibinfo {author} {\bibfnamefont {M.~A.}\ \bibnamefont {{McLaughlin}}},
  \bibinfo {author} {\bibfnamefont {D.~J.}\ \bibnamefont {{Narkevic}}}, \ and\
  \bibinfo {author} {\bibfnamefont {F.}~\bibnamefont {{Crawford}}},\ }\href
  {\doibase 10.1126/science.1147532} {\bibfield  {journal} {\bibinfo  {journal}
  {Science}\ }\textbf {\bibinfo {volume} {318}},\ \bibinfo {pages} {777}
  (\bibinfo {year} {2007})},\ \Eprint {http://arxiv.org/abs/0709.4301}
  {arXiv:0709.4301 [astro-ph]} \BibitemShut {NoStop}%
\bibitem [{\citenamefont {{Deng}}\ and\ \citenamefont
  {{Zhang}}(2014)}]{2014ApJ...783L..35D}%
  \BibitemOpen
  \bibfield  {author} {\bibinfo {author} {\bibfnamefont {W.}~\bibnamefont
  {{Deng}}}\ and\ \bibinfo {author} {\bibfnamefont {B.}~\bibnamefont
  {{Zhang}}},\ }\href {\doibase 10.1088/2041-8205/783/2/L35} {\bibfield
  {journal} {\bibinfo  {journal} {\apjl}\ }\textbf {\bibinfo {volume} {783}},\
  \bibinfo {eid} {L35} (\bibinfo {year} {2014})},\ \Eprint
  {http://arxiv.org/abs/1401.0059} {arXiv:1401.0059 [astro-ph.HE]} \BibitemShut
  {NoStop}%
\bibitem [{\citenamefont {{Gao}}\ \emph {et~al.}(2014)\citenamefont {{Gao}},
  \citenamefont {{Li}},\ and\ \citenamefont {{Zhang}}}]{2014ApJ...788..189G}%
  \BibitemOpen
  \bibfield  {author} {\bibinfo {author} {\bibfnamefont {H.}~\bibnamefont
  {{Gao}}}, \bibinfo {author} {\bibfnamefont {Z.}~\bibnamefont {{Li}}}, \ and\
  \bibinfo {author} {\bibfnamefont {B.}~\bibnamefont {{Zhang}}},\ }\href
  {\doibase 10.1088/0004-637X/788/2/189} {\bibfield  {journal} {\bibinfo
  {journal} {\apj}\ }\textbf {\bibinfo {volume} {788}},\ \bibinfo {eid} {189}
  (\bibinfo {year} {2014})},\ \Eprint {http://arxiv.org/abs/1402.2498}
  {arXiv:1402.2498 [astro-ph.CO]} \BibitemShut {NoStop}%
\bibitem [{\citenamefont {{Zhou}}\ \emph {et~al.}(2014)\citenamefont {{Zhou}},
  \citenamefont {{Li}}, \citenamefont {{Wang}}, \citenamefont {{Fan}},\ and\
  \citenamefont {{Wei}}}]{2014PhRvD..89j7303Z}%
  \BibitemOpen
  \bibfield  {author} {\bibinfo {author} {\bibfnamefont {B.}~\bibnamefont
  {{Zhou}}}, \bibinfo {author} {\bibfnamefont {X.}~\bibnamefont {{Li}}},
  \bibinfo {author} {\bibfnamefont {T.}~\bibnamefont {{Wang}}}, \bibinfo
  {author} {\bibfnamefont {Y.-Z.}\ \bibnamefont {{Fan}}}, \ and\ \bibinfo
  {author} {\bibfnamefont {D.-M.}\ \bibnamefont {{Wei}}},\ }\href {\doibase
  10.1103/PhysRevD.89.107303} {\bibfield  {journal} {\bibinfo  {journal}
  {\prd}\ }\textbf {\bibinfo {volume} {89}},\ \bibinfo {eid} {107303} (\bibinfo
  {year} {2014})},\ \Eprint {http://arxiv.org/abs/1401.2927} {arXiv:1401.2927
  [astro-ph.CO]} \BibitemShut {NoStop}%
\bibitem [{\citenamefont {{Walters}}\ \emph {et~al.}(2018)\citenamefont
  {{Walters}}, \citenamefont {{Weltman}}, \citenamefont {{Gaensler}},
  \citenamefont {{Ma}},\ and\ \citenamefont
  {{Witzemann}}}]{2018ApJ...856...65W}%
  \BibitemOpen
  \bibfield  {author} {\bibinfo {author} {\bibfnamefont {A.}~\bibnamefont
  {{Walters}}}, \bibinfo {author} {\bibfnamefont {A.}~\bibnamefont
  {{Weltman}}}, \bibinfo {author} {\bibfnamefont {B.~M.}\ \bibnamefont
  {{Gaensler}}}, \bibinfo {author} {\bibfnamefont {Y.-Z.}\ \bibnamefont
  {{Ma}}}, \ and\ \bibinfo {author} {\bibfnamefont {A.}~\bibnamefont
  {{Witzemann}}},\ }\href {\doibase 10.3847/1538-4357/aaaf6b} {\bibfield
  {journal} {\bibinfo  {journal} {\apj}\ }\textbf {\bibinfo {volume} {856}},\
  \bibinfo {eid} {65} (\bibinfo {year} {2018})},\ \Eprint
  {http://arxiv.org/abs/1711.11277} {arXiv:1711.11277 [astro-ph.CO]}
  \BibitemShut {NoStop}%
\bibitem [{\citenamefont {{Petroff}}\ \emph {et~al.}(2019)\citenamefont
  {{Petroff}}, \citenamefont {{Hessels}},\ and\ \citenamefont
  {{Lorimer}}}]{2019A&ARv..27....4P}%
  \BibitemOpen
  \bibfield  {author} {\bibinfo {author} {\bibfnamefont {E.}~\bibnamefont
  {{Petroff}}}, \bibinfo {author} {\bibfnamefont {J.~W.~T.}\ \bibnamefont
  {{Hessels}}}, \ and\ \bibinfo {author} {\bibfnamefont {D.~R.}\ \bibnamefont
  {{Lorimer}}},\ }\href {\doibase 10.1007/s00159-019-0116-6} {\bibfield
  {journal} {\bibinfo  {journal} {\aapr}\ }\textbf {\bibinfo {volume} {27}},\
  \bibinfo {eid} {4} (\bibinfo {year} {2019})},\ \Eprint
  {http://arxiv.org/abs/1904.07947} {arXiv:1904.07947 [astro-ph.HE]}
  \BibitemShut {NoStop}%
\bibitem [{\citenamefont {{Petroff}}\ \emph {et~al.}(2022)\citenamefont
  {{Petroff}}, \citenamefont {{Hessels}},\ and\ \citenamefont
  {{Lorimer}}}]{2022A&ARv..30....2P}%
  \BibitemOpen
  \bibfield  {author} {\bibinfo {author} {\bibfnamefont {E.}~\bibnamefont
  {{Petroff}}}, \bibinfo {author} {\bibfnamefont {J.~W.~T.}\ \bibnamefont
  {{Hessels}}}, \ and\ \bibinfo {author} {\bibfnamefont {D.~R.}\ \bibnamefont
  {{Lorimer}}},\ }\href {\doibase 10.1007/s00159-022-00139-w} {\bibfield
  {journal} {\bibinfo  {journal} {\aapr}\ }\textbf {\bibinfo {volume} {30}},\
  \bibinfo {eid} {2} (\bibinfo {year} {2022})},\ \Eprint
  {http://arxiv.org/abs/2107.10113} {arXiv:2107.10113 [astro-ph.HE]}
  \BibitemShut {NoStop}%
\bibitem [{\citenamefont {{Wu}}\ and\ \citenamefont
  {{Wang}}(2024)}]{2024ChPhL..41k9801W}%
  \BibitemOpen
  \bibfield  {author} {\bibinfo {author} {\bibfnamefont {Q.}~\bibnamefont
  {{Wu}}}\ and\ \bibinfo {author} {\bibfnamefont {F.-Y.}\ \bibnamefont
  {{Wang}}},\ }\href {\doibase 10.1088/0256-307X/41/11/119801} {\bibfield
  {journal} {\bibinfo  {journal} {Chinese Physics Letters}\ }\textbf {\bibinfo
  {volume} {41}},\ \bibinfo {eid} {119801} (\bibinfo {year} {2024})},\ \Eprint
  {http://arxiv.org/abs/2409.13247} {arXiv:2409.13247 [astro-ph.HE]}
  \BibitemShut {NoStop}%
\bibitem [{\citenamefont {{Wang}}\ \emph
  {et~al.}(2026{\natexlab{a}})\citenamefont {{Wang}}, \citenamefont {{Jia}},
  \citenamefont {{Gao}},\ and\ \citenamefont {{Dai}}}]{2026RAA....26h4010W}%
  \BibitemOpen
  \bibfield  {author} {\bibinfo {author} {\bibfnamefont {F.}~\bibnamefont
  {{Wang}}}, \bibinfo {author} {\bibfnamefont {X.}~\bibnamefont {{Jia}}},
  \bibinfo {author} {\bibfnamefont {D.}~\bibnamefont {{Gao}}}, \ and\ \bibinfo
  {author} {\bibfnamefont {Z.}~\bibnamefont {{Dai}}},\ }\href {\doibase
  10.1088/1674-4527/ae8428} {\bibfield  {journal} {\bibinfo  {journal}
  {Research in Astronomy and Astrophysics}\ }\textbf {\bibinfo {volume} {26}},\
  \bibinfo {eid} {084010} (\bibinfo {year} {2026}{\natexlab{a}})},\ \Eprint
  {http://arxiv.org/abs/2606.22390} {arXiv:2606.22390 [astro-ph.CO]}
  \BibitemShut {NoStop}%
\bibitem [{\citenamefont {{Caleb}}\ \emph
  {et~al.}(2026{\natexlab{a}})\citenamefont {{Caleb}}, \citenamefont
  {{Fortunato}}, \citenamefont {{Hagstotz}}, \citenamefont {{James}},
  \citenamefont {{Jahns-Schindler}}, \citenamefont {{Jow}}, \citenamefont
  {{Keane}}, \citenamefont {{Konar}}, \citenamefont {{Ma}}, \citenamefont
  {{Michilli}}, \citenamefont {{Reischke}}, \citenamefont {{Seta}},
  \citenamefont {{Singh}}, \citenamefont {{Spitler}}, \citenamefont {{Wang}},
  \citenamefont {{Weltman}},\ and\ \citenamefont {{SKA Transients
  SWG}}}]{2026arXiv260627714C}%
  \BibitemOpen
  \bibfield  {author} {\bibinfo {author} {\bibfnamefont {M.}~\bibnamefont
  {{Caleb}}},  \emph {et~al.},\ }\href {\doibase 10.48550/arXiv.2606.27714}
  {\bibfield  {journal} {\bibinfo  {journal} {arXiv e-prints}\ } (\bibinfo
  {year} {2026}{\natexlab{a}})},\ \Eprint {http://arxiv.org/abs/2606.27714}
  {arXiv:2606.27714 [astro-ph.CO]} \BibitemShut {NoStop}%
\bibitem [{\citenamefont {{Wang}}\ \emph
  {et~al.}(2026{\natexlab{b}})\citenamefont {{Wang}}, \citenamefont {{Gao}},
  \citenamefont {{Zhang}},\ and\ \citenamefont {{Fan}}}]{2026arXiv261125312W}%
  \BibitemOpen
  \bibfield  {author} {\bibinfo {author} {\bibfnamefont {Y.-Y.}\ \bibnamefont
  {{Wang}}}, \bibinfo {author} {\bibfnamefont {S.-J.}\ \bibnamefont {{Gao}}},
  \bibinfo {author} {\bibfnamefont {C.}~\bibnamefont {{Zhang}}}, \ and\
  \bibinfo {author} {\bibfnamefont {Y.-Z.}\ \bibnamefont {{Fan}}},\ }\href
  {\doibase 10.48550/arXiv.2611.25312} {\bibfield  {journal} {\bibinfo
  {journal} {arXiv e-prints}\ } (\bibinfo {year} {2026}{\natexlab{b}})},\
  \Eprint {http://arxiv.org/abs/2611.25312} {arXiv:2611.25312 [astro-ph.CO]}
  \BibitemShut {NoStop}%
\bibitem [{\citenamefont {{Li}}\ \emph {et~al.}(2018)\citenamefont {{Li}},
  \citenamefont {{Gao}}, \citenamefont {{Ding}}, \citenamefont {{Wang}},\ and\
  \citenamefont {{Zhang}}}]{2018NatCo...9.3833L}%
  \BibitemOpen
  \bibfield  {author} {\bibinfo {author} {\bibfnamefont {Z.-X.}\ \bibnamefont
  {{Li}}}, \bibinfo {author} {\bibfnamefont {H.}~\bibnamefont {{Gao}}},
  \bibinfo {author} {\bibfnamefont {X.-H.}\ \bibnamefont {{Ding}}}, \bibinfo
  {author} {\bibfnamefont {G.-J.}\ \bibnamefont {{Wang}}}, \ and\ \bibinfo
  {author} {\bibfnamefont {B.}~\bibnamefont {{Zhang}}},\ }\href {\doibase
  10.1038/s41467-018-06303-0} {\bibfield  {journal} {\bibinfo  {journal}
  {Nature Communications}\ }\textbf {\bibinfo {volume} {9}},\ \bibinfo {eid}
  {3833} (\bibinfo {year} {2018})},\ \Eprint {http://arxiv.org/abs/1708.06357}
  {arXiv:1708.06357 [astro-ph.CO]} \BibitemShut {NoStop}%
\bibitem [{\citenamefont {{Hagstotz}}\ \emph {et~al.}(2022)\citenamefont
  {{Hagstotz}}, \citenamefont {{Reischke}},\ and\ \citenamefont
  {{Lilow}}}]{2022MNRAS.511..662H}%
  \BibitemOpen
  \bibfield  {author} {\bibinfo {author} {\bibfnamefont {S.}~\bibnamefont
  {{Hagstotz}}}, \bibinfo {author} {\bibfnamefont {R.}~\bibnamefont
  {{Reischke}}}, \ and\ \bibinfo {author} {\bibfnamefont {R.}~\bibnamefont
  {{Lilow}}},\ }\href {\doibase 10.1093/mnras/stac077} {\bibfield  {journal}
  {\bibinfo  {journal} {\mnras}\ }\textbf {\bibinfo {volume} {511}},\ \bibinfo
  {pages} {662} (\bibinfo {year} {2022})},\ \Eprint
  {http://arxiv.org/abs/2104.04538} {arXiv:2104.04538 [astro-ph.CO]}
  \BibitemShut {NoStop}%
\bibitem [{\citenamefont {{James}}\ \emph
  {et~al.}(2022{\natexlab{a}})\citenamefont {{James}}, \citenamefont {{Ghosh}},
  \citenamefont {{Prochaska}}, \citenamefont {{Bannister}}, \citenamefont
  {{Bhandari}}, \citenamefont {{Day}}, \citenamefont {{Deller}}, \citenamefont
  {{Glowacki}}, \citenamefont {{Gordon}}, \citenamefont {{Heintz}},
  \citenamefont {{Marnoch}}, \citenamefont {{Ryder}}, \citenamefont {{Scott}},
  \citenamefont {{Shannon}},\ and\ \citenamefont
  {{Tejos}}}]{2022MNRAS.516.4862J}%
  \BibitemOpen
  \bibfield  {author} {\bibinfo {author} {\bibfnamefont {C.~W.}\ \bibnamefont
  {{James}}},  \emph {et~al.},\ }\href {\doibase 10.1093/mnras/stac2524}
  {\bibfield  {journal} {\bibinfo  {journal} {\mnras}\ }\textbf {\bibinfo
  {volume} {516}},\ \bibinfo {pages} {4862} (\bibinfo {year}
  {2022}{\natexlab{a}})},\ \Eprint {http://arxiv.org/abs/2208.00819}
  {arXiv:2208.00819 [astro-ph.CO]} \BibitemShut {NoStop}%
\bibitem [{\citenamefont {{Wu}}\ \emph {et~al.}(2022)\citenamefont {{Wu}},
  \citenamefont {{Zhang}},\ and\ \citenamefont {{Wang}}}]{2022MNRAS.515L...1W}%
  \BibitemOpen
  \bibfield  {author} {\bibinfo {author} {\bibfnamefont {Q.}~\bibnamefont
  {{Wu}}}, \bibinfo {author} {\bibfnamefont {G.-Q.}\ \bibnamefont {{Zhang}}}, \
  and\ \bibinfo {author} {\bibfnamefont {F.-Y.}\ \bibnamefont {{Wang}}},\
  }\href {\doibase 10.1093/mnrasl/slac022} {\bibfield  {journal} {\bibinfo
  {journal} {\mnras}\ }\textbf {\bibinfo {volume} {515}},\ \bibinfo {pages}
  {L1} (\bibinfo {year} {2022})},\ \Eprint {http://arxiv.org/abs/2108.00581}
  {arXiv:2108.00581 [astro-ph.CO]} \BibitemShut {NoStop}%
\bibitem [{\citenamefont {{Zhao}}\ \emph {et~al.}(2022)\citenamefont {{Zhao}},
  \citenamefont {{Zhang}}, \citenamefont {{Li}}, \citenamefont {{Zhang}},\ and\
  \citenamefont {{Zhang}}}]{2022arXiv221213433Z}%
  \BibitemOpen
  \bibfield  {author} {\bibinfo {author} {\bibfnamefont {Z.-W.}\ \bibnamefont
  {{Zhao}}}, \bibinfo {author} {\bibfnamefont {J.-G.}\ \bibnamefont {{Zhang}}},
  \bibinfo {author} {\bibfnamefont {Y.}~\bibnamefont {{Li}}}, \bibinfo {author}
  {\bibfnamefont {J.-F.}\ \bibnamefont {{Zhang}}}, \ and\ \bibinfo {author}
  {\bibfnamefont {X.}~\bibnamefont {{Zhang}}},\ }\href {\doibase
  10.48550/arXiv.2212.13433} {\bibfield  {journal} {\bibinfo  {journal} {arXiv
  e-prints}\ } (\bibinfo {year} {2022})},\ \Eprint
  {http://arxiv.org/abs/2212.13433} {arXiv:2212.13433 [astro-ph.CO]}
  \BibitemShut {NoStop}%
\bibitem [{\citenamefont {{Liu}}\ \emph {et~al.}(2023)\citenamefont {{Liu}},
  \citenamefont {{Yu}},\ and\ \citenamefont {{Wu}}}]{2023ApJ...946L..49L}%
  \BibitemOpen
  \bibfield  {author} {\bibinfo {author} {\bibfnamefont {Y.}~\bibnamefont
  {{Liu}}}, \bibinfo {author} {\bibfnamefont {H.}~\bibnamefont {{Yu}}}, \ and\
  \bibinfo {author} {\bibfnamefont {P.}~\bibnamefont {{Wu}}},\ }\href {\doibase
  10.3847/2041-8213/acc650} {\bibfield  {journal} {\bibinfo  {journal} {\apjl}\
  }\textbf {\bibinfo {volume} {946}},\ \bibinfo {eid} {L49} (\bibinfo {year}
  {2023})},\ \Eprint {http://arxiv.org/abs/2210.05202} {arXiv:2210.05202
  [astro-ph.CO]} \BibitemShut {NoStop}%
\bibitem [{\citenamefont {{Wei}}\ and\ \citenamefont
  {{Melia}}(2023)}]{2023ApJ...955..101W}%
  \BibitemOpen
  \bibfield  {author} {\bibinfo {author} {\bibfnamefont {J.-J.}\ \bibnamefont
  {{Wei}}}\ and\ \bibinfo {author} {\bibfnamefont {F.}~\bibnamefont
  {{Melia}}},\ }\href {\doibase 10.3847/1538-4357/acefb8} {\bibfield  {journal}
  {\bibinfo  {journal} {\apj}\ }\textbf {\bibinfo {volume} {955}},\ \bibinfo
  {eid} {101} (\bibinfo {year} {2023})},\ \Eprint
  {http://arxiv.org/abs/2308.05918} {arXiv:2308.05918 [astro-ph.CO]}
  \BibitemShut {NoStop}%
\bibitem [{\citenamefont {{Yang}}\ \emph {et~al.}(2025)\citenamefont {{Yang}},
  \citenamefont {{Hashimoto}}, \citenamefont {{Hsu}}, \citenamefont {{Goto}},
  \citenamefont {{Ling}}, \citenamefont {{Ho}}, \citenamefont {{Chen}},\ and\
  \citenamefont {{Kilerci}}}]{2025A&A...693A..85Y}%
  \BibitemOpen
  \bibfield  {author} {\bibinfo {author} {\bibfnamefont {T.-C.}\ \bibnamefont
  {{Yang}}},  \emph {et~al.},\ }\href {\doibase 10.1051/0004-6361/202450823}
  {\bibfield  {journal} {\bibinfo  {journal} {\aap}\ }\textbf {\bibinfo
  {volume} {693}},\ \bibinfo {eid} {A85} (\bibinfo {year} {2025})},\ \Eprint
  {http://arxiv.org/abs/2411.02249} {arXiv:2411.02249 [astro-ph.CO]}
  \BibitemShut {NoStop}%
\bibitem [{\citenamefont {{Fortunato}}\ \emph {et~al.}(2025)\citenamefont
  {{Fortunato}}, \citenamefont {{Bacon}}, \citenamefont
  {{Hip{\'o}lito-Ricaldi}},\ and\ \citenamefont
  {{Wands}}}]{2025JCAP...01..018F}%
  \BibitemOpen
  \bibfield  {author} {\bibinfo {author} {\bibfnamefont {J.~A.~S.}\
  \bibnamefont {{Fortunato}}}, \bibinfo {author} {\bibfnamefont {D.~J.}\
  \bibnamefont {{Bacon}}}, \bibinfo {author} {\bibfnamefont {W.~S.}\
  \bibnamefont {{Hip{\'o}lito-Ricaldi}}}, \ and\ \bibinfo {author}
  {\bibfnamefont {D.}~\bibnamefont {{Wands}}},\ }\href {\doibase
  10.1088/1475-7516/2025/01/018} {\bibfield  {journal} {\bibinfo  {journal}
  {\jcap}\ }\textbf {\bibinfo {volume} {2025}},\ \bibinfo {eid} {018} (\bibinfo
  {year} {2025})},\ \Eprint {http://arxiv.org/abs/2407.03532} {arXiv:2407.03532
  [astro-ph.CO]} \BibitemShut {NoStop}%
\bibitem [{\citenamefont {{Kalita}}\ \emph {et~al.}(2025)\citenamefont
  {{Kalita}}, \citenamefont {{Bhatporia}},\ and\ \citenamefont
  {{Weltman}}}]{2025PDU....4801926K}%
  \BibitemOpen
  \bibfield  {author} {\bibinfo {author} {\bibfnamefont {S.}~\bibnamefont
  {{Kalita}}}, \bibinfo {author} {\bibfnamefont {S.}~\bibnamefont
  {{Bhatporia}}}, \ and\ \bibinfo {author} {\bibfnamefont {A.}~\bibnamefont
  {{Weltman}}},\ }\href {\doibase 10.1016/j.dark.2025.101926} {\bibfield
  {journal} {\bibinfo  {journal} {Physics of the Dark Universe}\ }\textbf
  {\bibinfo {volume} {48}},\ \bibinfo {eid} {101926} (\bibinfo {year}
  {2025})},\ \Eprint {http://arxiv.org/abs/2410.01974} {arXiv:2410.01974
  [astro-ph.CO]} \BibitemShut {NoStop}%
\bibitem [{\citenamefont {{Gao}}\ \emph
  {et~al.}(2025{\natexlab{a}})\citenamefont {{Gao}}, \citenamefont {{Wu}},
  \citenamefont {{Hu}}, \citenamefont {{Yi}}, \citenamefont {{Zhou}},
  \citenamefont {{Wang}},\ and\ \citenamefont {{Dai}}}]{2025A&A...698A.215G}%
  \BibitemOpen
  \bibfield  {author} {\bibinfo {author} {\bibfnamefont {D.~H.}\ \bibnamefont
  {{Gao}}},  \emph {et~al.},\ }\href {\doibase 10.1051/0004-6361/202453006}
  {\bibfield  {journal} {\bibinfo  {journal} {\aap}\ }\textbf {\bibinfo
  {volume} {698}},\ \bibinfo {eid} {A215} (\bibinfo {year}
  {2025}{\natexlab{a}})},\ \Eprint {http://arxiv.org/abs/2410.03994}
  {arXiv:2410.03994 [astro-ph.CO]} \BibitemShut {NoStop}%
\bibitem [{\citenamefont {{Jahns-Schindler}}\ and\ \citenamefont
  {{Spitler}}(2025)}]{2025PhRvD.112j3541J}%
  \BibitemOpen
  \bibfield  {author} {\bibinfo {author} {\bibfnamefont {J.~N.}\ \bibnamefont
  {{Jahns-Schindler}}}\ and\ \bibinfo {author} {\bibfnamefont {L.~G.}\
  \bibnamefont {{Spitler}}},\ }\href {\doibase 10.1103/wtv1-dmrw} {\bibfield
  {journal} {\bibinfo  {journal} {\prd}\ }\textbf {\bibinfo {volume} {112}},\
  \bibinfo {eid} {103541} (\bibinfo {year} {2025})},\ \Eprint
  {http://arxiv.org/abs/2508.14434} {arXiv:2508.14434 [astro-ph.CO]}
  \BibitemShut {NoStop}%
\bibitem [{\citenamefont {{Wang}}\ \emph {et~al.}(2025)\citenamefont {{Wang}},
  \citenamefont {{Gao}},\ and\ \citenamefont {{Fan}}}]{2025ApJ...981....9W}%
  \BibitemOpen
  \bibfield  {author} {\bibinfo {author} {\bibfnamefont {Y.-Y.}\ \bibnamefont
  {{Wang}}}, \bibinfo {author} {\bibfnamefont {S.-J.}\ \bibnamefont {{Gao}}}, \
  and\ \bibinfo {author} {\bibfnamefont {Y.-Z.}\ \bibnamefont {{Fan}}},\ }\href
  {\doibase 10.3847/1538-4357/adade8} {\bibfield  {journal} {\bibinfo
  {journal} {\apj}\ }\textbf {\bibinfo {volume} {981}},\ \bibinfo {eid} {9}
  (\bibinfo {year} {2025})},\ \Eprint {http://arxiv.org/abs/2501.09260}
  {arXiv:2501.09260 [astro-ph.CO]} \BibitemShut {NoStop}%
\bibitem [{\citenamefont {{Xu}}\ \emph {et~al.}(2025)\citenamefont {{Xu}},
  \citenamefont {{Feng}},\ and\ \citenamefont {{Xu}}}]{2025ApJ...988..177X}%
  \BibitemOpen
  \bibfield  {author} {\bibinfo {author} {\bibfnamefont {C.}~\bibnamefont
  {{Xu}}}, \bibinfo {author} {\bibfnamefont {Y.}~\bibnamefont {{Feng}}}, \ and\
  \bibinfo {author} {\bibfnamefont {J.}~\bibnamefont {{Xu}}},\ }\href {\doibase
  10.3847/1538-4357/ade5b5} {\bibfield  {journal} {\bibinfo  {journal} {\apj}\
  }\textbf {\bibinfo {volume} {988}},\ \bibinfo {eid} {177} (\bibinfo {year}
  {2025})},\ \Eprint {http://arxiv.org/abs/2507.18946} {arXiv:2507.18946
  [astro-ph.CO]} \BibitemShut {NoStop}%
\bibitem [{\citenamefont {{Piratova-Moreno}}\ \emph {et~al.}(2025)\citenamefont
  {{Piratova-Moreno}}, \citenamefont {{Garc{\'\i}a}}, \citenamefont
  {{Benavides-Gallego}},\ and\ \citenamefont {{Cabrera
  Bland{\'o}n}}}]{2025FrASS..1273311P}%
  \BibitemOpen
  \bibfield  {author} {\bibinfo {author} {\bibfnamefont {E.~F.}\ \bibnamefont
  {{Piratova-Moreno}}}, \bibinfo {author} {\bibfnamefont {L.~{\'A}.}\
  \bibnamefont {{Garc{\'\i}a}}}, \bibinfo {author} {\bibfnamefont {C.~A.}\
  \bibnamefont {{Benavides-Gallego}}}, \ and\ \bibinfo {author} {\bibfnamefont
  {A.~C.}\ \bibnamefont {{Cabrera Bland{\'o}n}}},\ }\href {\doibase
  10.3389/fspas.2025.1573311} {\bibfield  {journal} {\bibinfo  {journal}
  {Frontiers in Astronomy and Space Sciences}\ }\textbf {\bibinfo {volume}
  {12}},\ \bibinfo {eid} {1573311} (\bibinfo {year} {2025})},\ \Eprint
  {http://arxiv.org/abs/2502.08509} {arXiv:2502.08509 [astro-ph.CO]}
  \BibitemShut {NoStop}%
\bibitem [{\citenamefont {{Sales}}\ \emph {et~al.}(2025)\citenamefont
  {{Sales}}, \citenamefont {{de Farias}}, \citenamefont {{Queiroz}},
  \citenamefont {{Santos}}, \citenamefont {{Batista}}, \citenamefont
  {{Oliveira}}, \citenamefont {{Santana}}, \citenamefont {{Wuensche}},
  \citenamefont {{Villela}},\ and\ \citenamefont
  {{Vieira}}}]{2025arXiv250706975S}%
  \BibitemOpen
  \bibfield  {author} {\bibinfo {author} {\bibfnamefont {L.~L.}\ \bibnamefont
  {{Sales}}},  \emph {et~al.},\ }\href {\doibase 10.48550/arXiv.2507.06975}
  {\bibfield  {journal} {\bibinfo  {journal} {arXiv e-prints}\ } (\bibinfo
  {year} {2025})},\ \Eprint {http://arxiv.org/abs/2507.06975} {arXiv:2507.06975
  [astro-ph.CO]} \BibitemShut {NoStop}%
\bibitem [{\citenamefont {{Zhang}}\ and\ \citenamefont
  {{Zhang}}(2025)}]{2025ApJ...984L..40Z}%
  \BibitemOpen
  \bibfield  {author} {\bibinfo {author} {\bibfnamefont {Z.-L.}\ \bibnamefont
  {{Zhang}}}\ and\ \bibinfo {author} {\bibfnamefont {B.}~\bibnamefont
  {{Zhang}}},\ }\href {\doibase 10.3847/2041-8213/adcc30} {\bibfield  {journal}
  {\bibinfo  {journal} {\apjl}\ }\textbf {\bibinfo {volume} {984}},\ \bibinfo
  {eid} {L40} (\bibinfo {year} {2025})},\ \Eprint
  {http://arxiv.org/abs/2504.13132} {arXiv:2504.13132 [astro-ph.CO]}
  \BibitemShut {NoStop}%
\bibitem [{\citenamefont {{Gao}}\ \emph
  {et~al.}(2025{\natexlab{b}})\citenamefont {{Gao}}, \citenamefont {{Gao}},
  \citenamefont {{Li}},\ and\ \citenamefont {{Yang}}}]{2025ApJ...994..239G}%
  \BibitemOpen
  \bibfield  {author} {\bibinfo {author} {\bibfnamefont {R.}~\bibnamefont
  {{Gao}}}, \bibinfo {author} {\bibfnamefont {H.}~\bibnamefont {{Gao}}},
  \bibinfo {author} {\bibfnamefont {Z.}~\bibnamefont {{Li}}}, \ and\ \bibinfo
  {author} {\bibfnamefont {Y.-P.}\ \bibnamefont {{Yang}}},\ }\href {\doibase
  10.3847/1538-4357/ae1a7d} {\bibfield  {journal} {\bibinfo  {journal} {\apj}\
  }\textbf {\bibinfo {volume} {994}},\ \bibinfo {eid} {239} (\bibinfo {year}
  {2025}{\natexlab{b}})},\ \Eprint {http://arxiv.org/abs/2504.15119}
  {arXiv:2504.15119 [astro-ph.CO]} \BibitemShut {NoStop}%
\bibitem [{\citenamefont {{Zhang}}\ \emph
  {et~al.}(2025{\natexlab{a}})\citenamefont {{Zhang}}, \citenamefont {{Jiang}},
  \citenamefont {{Zhao}}, \citenamefont {{Qi}}, \citenamefont {{Zhang}},\ and\
  \citenamefont {{Zhang}}}]{2025SCPMA..6880406Z}%
  \BibitemOpen
  \bibfield  {author} {\bibinfo {author} {\bibfnamefont {J.-G.}\ \bibnamefont
  {{Zhang}}},  \emph {et~al.},\ }\href {\doibase 10.1007/s11433-024-2647-2}
  {\bibfield  {journal} {\bibinfo  {journal} {Sci. China Phys. Mech. Astron.}\
  }\textbf {\bibinfo {volume} {68}},\ \bibinfo {eid} {280406} (\bibinfo {year}
  {2025}{\natexlab{a}})},\ \Eprint {http://arxiv.org/abs/2411.03126}
  {arXiv:2411.03126 [astro-ph.CO]} \BibitemShut {NoStop}%
\bibitem [{\citenamefont {{Zhang}}\ \emph {et~al.}(2026)\citenamefont
  {{Zhang}}, \citenamefont {{Li}}, \citenamefont {{Du}}, \citenamefont {{Sun}},
  \citenamefont {{Zhang}},\ and\ \citenamefont
  {{Zhang}}}]{2026arXiv261015536Z}%
  \BibitemOpen
  \bibfield  {author} {\bibinfo {author} {\bibfnamefont {J.-G.}\ \bibnamefont
  {{Zhang}}},  \emph {et~al.},\ }\href {\doibase 10.48550/arXiv.2610.15536}
  {\bibfield  {journal} {\bibinfo  {journal} {arXiv e-prints}\ } (\bibinfo
  {year} {2026})},\ \Eprint {http://arxiv.org/abs/2610.15536} {arXiv:2610.15536
  [astro-ph.CO]} \BibitemShut {NoStop}%
\bibitem [{\citenamefont {{Wu}}\ \emph {et~al.}(2026)\citenamefont {{Wu}},
  \citenamefont {{Zhang}}, \citenamefont {{Zhang}}, \citenamefont {{Du}},
  \citenamefont {{Jin}},\ and\ \citenamefont {{Zhang}}}]{2026PhRvD.114j3521W}%
  \BibitemOpen
  \bibfield  {author} {\bibinfo {author} {\bibfnamefont {P.-J.}\ \bibnamefont
  {{Wu}}},  \emph {et~al.},\ }\href {\doibase 10.1103/7d3k-3d4p} {\bibfield
  {journal} {\bibinfo  {journal} {\prd}\ }\textbf {\bibinfo {volume} {114}},\
  \bibinfo {eid} {103521} (\bibinfo {year} {2026})},\ \Eprint
  {http://arxiv.org/abs/2601.09521} {arXiv:2601.09521 [astro-ph.CO]}
  \BibitemShut {NoStop}%
\bibitem [{\citenamefont {{Ribeiro}}\ \emph {et~al.}(2026)\citenamefont
  {{Ribeiro}}, \citenamefont {{Sales}}, \citenamefont {{de Farias}},
  \citenamefont {{Santos}}, \citenamefont {{Batista}},\ and\ \citenamefont
  {{Queiroz}}}]{2026arXiv260629583R}%
  \BibitemOpen
  \bibfield  {author} {\bibinfo {author} {\bibfnamefont {B.~W.~N.}\
  \bibnamefont {{Ribeiro}}},  \emph {et~al.},\ }\href {\doibase
  10.48550/arXiv.2606.29583} {\bibfield  {journal} {\bibinfo  {journal} {arXiv
  e-prints}\ } (\bibinfo {year} {2026})},\ \Eprint
  {http://arxiv.org/abs/2606.29583} {arXiv:2606.29583 [astro-ph.CO]}
  \BibitemShut {NoStop}%
\bibitem [{\citenamefont {{Zhuge}}\ \emph
  {et~al.}(2026{\natexlab{a}})\citenamefont {{Zhuge}}, \citenamefont
  {{Kalomenopoulos}},\ and\ \citenamefont {{Zhang}}}]{2026ApJ...996...66Z}%
  \BibitemOpen
  \bibfield  {author} {\bibinfo {author} {\bibfnamefont {J.}~\bibnamefont
  {{Zhuge}}}, \bibinfo {author} {\bibfnamefont {M.}~\bibnamefont
  {{Kalomenopoulos}}}, \ and\ \bibinfo {author} {\bibfnamefont
  {B.}~\bibnamefont {{Zhang}}},\ }\href {\doibase 10.3847/1538-4357/ae1a6d}
  {\bibfield  {journal} {\bibinfo  {journal} {\apj}\ }\textbf {\bibinfo
  {volume} {996}},\ \bibinfo {eid} {66} (\bibinfo {year}
  {2026}{\natexlab{a}})},\ \Eprint {http://arxiv.org/abs/2508.05161}
  {arXiv:2508.05161 [astro-ph.CO]} \BibitemShut {NoStop}%
\bibitem [{\citenamefont {Jia}\ \emph {et~al.}(2026)\citenamefont {Jia},
  \citenamefont {Qiang}, \citenamefont {Li},\ and\ \citenamefont
  {Wei}}]{Jia:2025kvp}%
  \BibitemOpen
  \bibfield  {author} {\bibinfo {author} {\bibfnamefont {J.-Y.}\ \bibnamefont
  {Jia}}, \bibinfo {author} {\bibfnamefont {D.-C.}\ \bibnamefont {Qiang}},
  \bibinfo {author} {\bibfnamefont {L.-Y.}\ \bibnamefont {Li}}, \ and\ \bibinfo
  {author} {\bibfnamefont {H.}~\bibnamefont {Wei}},\ }\href {\doibase
  10.1016/j.physletb.2026.140473} {\bibfield  {journal} {\bibinfo  {journal}
  {Phys. Lett. B}\ }\textbf {\bibinfo {volume} {877}},\ \bibinfo {pages}
  {140473} (\bibinfo {year} {2026})},\ \Eprint
  {http://arxiv.org/abs/2510.09463} {arXiv:2510.09463 [astro-ph.CO]}
  \BibitemShut {NoStop}%
\bibitem [{\citenamefont {{Acharya}}\ and\ \citenamefont
  {{Beniamini}}(2025)}]{2025JCAP...10..073A}%
  \BibitemOpen
  \bibfield  {author} {\bibinfo {author} {\bibfnamefont {S.~K.}\ \bibnamefont
  {{Acharya}}}\ and\ \bibinfo {author} {\bibfnamefont {P.}~\bibnamefont
  {{Beniamini}}},\ }\href {\doibase 10.1088/1475-7516/2025/10/073} {\bibfield
  {journal} {\bibinfo  {journal} {\jcap}\ }\textbf {\bibinfo {volume} {2025}},\
  \bibinfo {eid} {073} (\bibinfo {year} {2025})},\ \Eprint
  {http://arxiv.org/abs/2503.08441} {arXiv:2503.08441 [astro-ph.CO]}
  \BibitemShut {NoStop}%
\bibitem [{\citenamefont {{Liu}}\ \emph
  {et~al.}(2026{\natexlab{a}})\citenamefont {{Liu}}, \citenamefont {{Wei}},
  \citenamefont {{Wu}},\ and\ \citenamefont {{Wu}}}]{2026ApJ..1011..118L}%
  \BibitemOpen
  \bibfield  {author} {\bibinfo {author} {\bibfnamefont {Y.}~\bibnamefont
  {{Liu}}}, \bibinfo {author} {\bibfnamefont {J.-J.}\ \bibnamefont {{Wei}}},
  \bibinfo {author} {\bibfnamefont {P.}~\bibnamefont {{Wu}}}, \ and\ \bibinfo
  {author} {\bibfnamefont {X.-F.}\ \bibnamefont {{Wu}}},\ }\href {\doibase
  10.3847/1538-4357/aeac12} {\bibfield  {journal} {\bibinfo  {journal} {\apj}\
  }\textbf {\bibinfo {volume} {1011}},\ \bibinfo {eid} {118} (\bibinfo {year}
  {2026}{\natexlab{a}})},\ \Eprint {http://arxiv.org/abs/2604.03769}
  {arXiv:2604.03769 [astro-ph.CO]} \BibitemShut {NoStop}%
\bibitem [{\citenamefont {{Sharma}}\ \emph {et~al.}(2026)\citenamefont
  {{Sharma}}, \citenamefont {{Krause}}, \citenamefont {{Ravi}}, \citenamefont
  {{Reischke}}, \citenamefont {{Connor}}, \citenamefont {{R.~S.}},\ and\
  \citenamefont {{Anbajagane}}}]{2026ApJ...998..109S}%
  \BibitemOpen
  \bibfield  {author} {\bibinfo {author} {\bibfnamefont {K.}~\bibnamefont
  {{Sharma}}},  \emph {et~al.},\ }\href {\doibase 10.3847/1538-4357/ae2ff9}
  {\bibfield  {journal} {\bibinfo  {journal} {\apj}\ }\textbf {\bibinfo
  {volume} {998}},\ \bibinfo {eid} {109} (\bibinfo {year} {2026})},\ \Eprint
  {http://arxiv.org/abs/2509.05866} {arXiv:2509.05866 [astro-ph.CO]}
  \BibitemShut {NoStop}%
\bibitem [{\citenamefont {{Wang}}\ \emph
  {et~al.}(2026{\natexlab{c}})\citenamefont {{Wang}}, \citenamefont {{Lu}},
  \citenamefont {{Liu}}, \citenamefont {{Wei}},\ and\ \citenamefont
  {{Wu}}}]{2026arXiv260704106W}%
  \BibitemOpen
  \bibfield  {author} {\bibinfo {author} {\bibfnamefont {B.}~\bibnamefont
  {{Wang}}}, \bibinfo {author} {\bibfnamefont {Z.}~\bibnamefont {{Lu}}},
  \bibinfo {author} {\bibfnamefont {Y.}~\bibnamefont {{Liu}}}, \bibinfo
  {author} {\bibfnamefont {J.-J.}\ \bibnamefont {{Wei}}}, \ and\ \bibinfo
  {author} {\bibfnamefont {X.-F.}\ \bibnamefont {{Wu}}},\ }\href {\doibase
  10.48550/arXiv.2607.04106} {\bibfield  {journal} {\bibinfo  {journal} {arXiv
  e-prints}\ } (\bibinfo {year} {2026}{\natexlab{c}})},\ \Eprint
  {http://arxiv.org/abs/2607.04106} {arXiv:2607.04106 [astro-ph.HE]}
  \BibitemShut {NoStop}%
\bibitem [{\citenamefont {{Zhuge}}\ \emph
  {et~al.}(2026{\natexlab{b}})\citenamefont {{Zhuge}}, \citenamefont
  {{Kalomenopoulos}}, \citenamefont {{Haster}},\ and\ \citenamefont
  {{Zhang}}}]{2026ApJ..1007...17Z}%
  \BibitemOpen
  \bibfield  {author} {\bibinfo {author} {\bibfnamefont {J.}~\bibnamefont
  {{Zhuge}}}, \bibinfo {author} {\bibfnamefont {M.}~\bibnamefont
  {{Kalomenopoulos}}}, \bibinfo {author} {\bibfnamefont {C.-J.}\ \bibnamefont
  {{Haster}}}, \ and\ \bibinfo {author} {\bibfnamefont {B.}~\bibnamefont
  {{Zhang}}},\ }\href {\doibase 10.3847/1538-4357/ae84c4} {\bibfield  {journal}
  {\bibinfo  {journal} {\apj}\ }\textbf {\bibinfo {volume} {1007}},\ \bibinfo
  {eid} {17} (\bibinfo {year} {2026}{\natexlab{b}})},\ \Eprint
  {http://arxiv.org/abs/2604.03163} {arXiv:2604.03163 [astro-ph.CO]}
  \BibitemShut {NoStop}%
\bibitem [{\citenamefont {{H0DN Collaboration}}\ \emph
  {et~al.}(2026)\citenamefont {{H0DN Collaboration}}, \citenamefont
  {{Casertano}}, \citenamefont {{Anand}}, \citenamefont {{Anderson}},
  \citenamefont {{Beaton}}, \citenamefont {{Bhardwaj}}, \citenamefont
  {{Blakeslee}}, \citenamefont {{Boubel}}, \citenamefont {{Breuval}},
  \citenamefont {{Brout}}, \citenamefont {{Cantiello}}, \citenamefont {{Cruz
  Reyes}}, \citenamefont {{Cs{\"o}rnyei}}, \citenamefont {{de Jaeger}},
  \citenamefont {{Dhawan}}, \citenamefont {{Di Valentino}}, \citenamefont
  {{Galbany}}, \citenamefont {{Gil-Mar{\'\i}n}}, \citenamefont {{Graczyk}},
  \citenamefont {{Huang}}, \citenamefont {{Jensen}}, \citenamefont
  {{Kervella}}, \citenamefont {{Leibundgut}}, \citenamefont {{Lengen}},
  \citenamefont {{Li}}, \citenamefont {{Macri}}, \citenamefont
  {{{\"O}z{\"u}lker}}, \citenamefont {{Pesce}}, \citenamefont {{Riess}},
  \citenamefont {{Romaniello}}, \citenamefont {{Said}}, \citenamefont
  {{Sch{\"o}neberg}}, \citenamefont {{Scolnic}}, \citenamefont {{Sicignano}},
  \citenamefont {{Skowron}}, \citenamefont {{Uddin}}, \citenamefont {{Verde}},\
  and\ \citenamefont {{Nota}}}]{2026A&A...708A.166H}%
  \BibitemOpen
  \bibfield  {author} {\bibinfo {author} {\bibnamefont {{H0DN Collaboration}}},
   \emph {et~al.},\ }\href {\doibase 10.1051/0004-6361/202557993} {\bibfield
  {journal} {\bibinfo  {journal} {\aap}\ }\textbf {\bibinfo {volume} {708}},\
  \bibinfo {eid} {A166} (\bibinfo {year} {2026})},\ \Eprint
  {http://arxiv.org/abs/2510.23823} {arXiv:2510.23823 [astro-ph.CO]}
  \BibitemShut {NoStop}%
\bibitem [{\citenamefont {{Camphuis}}\ \emph {et~al.}(2026)\citenamefont
  {{Camphuis}}, \citenamefont {{Quan}}, \citenamefont {{Balkenhol}},
  \citenamefont {{Khalife}}, \citenamefont {{Ge}}, \citenamefont {{Guidi}},
  \citenamefont {{Huang}}, \citenamefont {{Lynch}}, \citenamefont {{Omori}},
  \citenamefont {{Trendafilova}}, \citenamefont {{Anderson}}, \citenamefont
  {{Ansarinejad}}, \citenamefont {{Archipley}}, \citenamefont {{Barry}},
  \citenamefont {{Benabed}}, \citenamefont {{Bender}}, \citenamefont
  {{Benson}}, \citenamefont {{Bianchini}}, \citenamefont {{Bleem}},
  \citenamefont {{Bouchet}}, \citenamefont {{Bryant}}, \citenamefont
  {{Campitiello}}, \citenamefont {{Carlstrom}}, \citenamefont {{Chang}},
  \citenamefont {{Chaubal}}, \citenamefont {{Chichura}}, \citenamefont
  {{Chokshi}}, \citenamefont {{Chou}}, \citenamefont {{Coerver}}, \citenamefont
  {{Crawford}}, \citenamefont {{Daley}}, \citenamefont {{de Haan}},
  \citenamefont {{Dibert}}, \citenamefont {{Dobbs}}, \citenamefont {{Doohan}},
  \citenamefont {{Doussot}}, \citenamefont {{Dutcher}}, \citenamefont
  {{Everett}}, \citenamefont {{Feng}}, \citenamefont {{Ferguson}},
  \citenamefont {{Fichman}}, \citenamefont {{Foster}}, \citenamefont {{Galli}},
  \citenamefont {{Gambrel}}, \citenamefont {{Gardner}}, \citenamefont
  {{Goeckner-Wald}}, \citenamefont {{Gualtieri}}, \citenamefont {{Guns}},
  \citenamefont {{Halverson}}, \citenamefont {{Hivon}}, \citenamefont
  {{Holder}}, \citenamefont {{Holzapfel}}, \citenamefont {{Hood}},
  \citenamefont {{Hryciuk}}, \citenamefont {{K{\'e}ruzor{\'e}}}, \citenamefont
  {{Knox}}, \citenamefont {{Korman}}, \citenamefont {{Kornoelje}},
  \citenamefont {{Kuo}}, \citenamefont {{Levy}}, \citenamefont {{Lowitz}},
  \citenamefont {{Lu}}, \citenamefont {{Maniyar}}, \citenamefont {{Martsen}},
  \citenamefont {{Menanteau}}, \citenamefont {{Millea}}, \citenamefont
  {{Montgomery}}, \citenamefont {{Nakato}}, \citenamefont {{Natoli}},
  \citenamefont {{Noble}}, \citenamefont {{Ouellette}}, \citenamefont {{Pan}},
  \citenamefont {{Paschos}}, \citenamefont {{Phadke}}, \citenamefont
  {{Pollak}}, \citenamefont {{Prabhu}}, \citenamefont {{Raghunathan}},
  \citenamefont {{Rahimi}}, \citenamefont {{Rahlin}}, \citenamefont
  {{Reichardt}}, \citenamefont {{Rouble}}, \citenamefont {{Ruhl}},
  \citenamefont {{Schiappucci}}, \citenamefont {{Simpson}}, \citenamefont
  {{Sobrin}}, \citenamefont {{Stark}}, \citenamefont {{Stephen}}, \citenamefont
  {{Tandoi}}, \citenamefont {{Thorne}}, \citenamefont {{Umilta}}, \citenamefont
  {{Vieira}}, \citenamefont {{Vitrier}}, \citenamefont {{Wan}}, \citenamefont
  {{Whitehorn}}, \citenamefont {{Wu}}, \citenamefont {{Young}}, \citenamefont
  {{Zebrowski}},\ and\ \citenamefont {{SPT-3G
  Collaboration}}}]{2026PhRvD.113h3504C}%
  \BibitemOpen
  \bibfield  {author} {\bibinfo {author} {\bibfnamefont {E.}~\bibnamefont
  {{Camphuis}}},  \emph {et~al.},\ }\href {\doibase 10.1103/7wt3-9v2y}
  {\bibfield  {journal} {\bibinfo  {journal} {\prd}\ }\textbf {\bibinfo
  {volume} {113}},\ \bibinfo {eid} {083504} (\bibinfo {year} {2026})},\ \Eprint
  {http://arxiv.org/abs/2506.20707} {arXiv:2506.20707 [astro-ph.CO]}
  \BibitemShut {NoStop}%
\bibitem [{\citenamefont {{Planck Collaboration}}\ \emph
  {et~al.}(2020)\citenamefont {{Planck Collaboration}}, \citenamefont
  {{Aghanim}}, \citenamefont {{Akrami}}, \citenamefont {{Ashdown}},
  \citenamefont {{Aumont}}, \citenamefont {{Baccigalupi}}, \citenamefont
  {{Ballardini}}, \citenamefont {{Banday}}, \citenamefont {{Barreiro}},
  \citenamefont {{Bartolo}}, \citenamefont {{Basak}}, \citenamefont {{Battye}},
  \citenamefont {{Benabed}}, \citenamefont {{Bernard}}, \citenamefont
  {{Bersanelli}}, \citenamefont {{Bielewicz}}, \citenamefont {{Bock}},
  \citenamefont {{Bond}}, \citenamefont {{Borrill}}, \citenamefont {{Bouchet}},
  \citenamefont {{Boulanger}}, \citenamefont {{Bucher}}, \citenamefont
  {{Burigana}}, \citenamefont {{Butler}}, \citenamefont {{Calabrese}},
  \citenamefont {{Cardoso}}, \citenamefont {{Carron}}, \citenamefont
  {{Challinor}}, \citenamefont {{Chiang}}, \citenamefont {{Chluba}},
  \citenamefont {{Colombo}}, \citenamefont {{Combet}}, \citenamefont
  {{Contreras}}, \citenamefont {{Crill}}, \citenamefont {{Cuttaia}},
  \citenamefont {{de Bernardis}}, \citenamefont {{de Zotti}}, \citenamefont
  {{Delabrouille}}, \citenamefont {{Delouis}}, \citenamefont {{Di Valentino}},
  \citenamefont {{Diego}}, \citenamefont {{Dor{\'e}}}, \citenamefont
  {{Douspis}}, \citenamefont {{Ducout}}, \citenamefont {{Dupac}}, \citenamefont
  {{Dusini}}, \citenamefont {{Efstathiou}}, \citenamefont {{Elsner}},
  \citenamefont {{En{\ss}lin}}, \citenamefont {{Eriksen}}, \citenamefont
  {{Fantaye}}, \citenamefont {{Farhang}}, \citenamefont {{Fergusson}},
  \citenamefont {{Fernandez-Cobos}}, \citenamefont {{Finelli}}, \citenamefont
  {{Forastieri}}, \citenamefont {{Frailis}}, \citenamefont {{Fraisse}},
  \citenamefont {{Franceschi}}, \citenamefont {{Frolov}}, \citenamefont
  {{Galeotta}}, \citenamefont {{Galli}}, \citenamefont {{Ganga}}, \citenamefont
  {{G{\'e}nova-Santos}}, \citenamefont {{Gerbino}}, \citenamefont {{Ghosh}},
  \citenamefont {{Gonz{\'a}lez-Nuevo}}, \citenamefont {{G{\'o}rski}},
  \citenamefont {{Gratton}}, \citenamefont {{Gruppuso}}, \citenamefont
  {{Gudmundsson}}, \citenamefont {{Hamann}}, \citenamefont {{Handley}},
  \citenamefont {{Hansen}}, \citenamefont {{Herranz}}, \citenamefont
  {{Hildebrandt}}, \citenamefont {{Hivon}}, \citenamefont {{Huang}},
  \citenamefont {{Jaffe}}, \citenamefont {{Jones}}, \citenamefont {{Karakci}},
  \citenamefont {{Keih{\"a}nen}}, \citenamefont {{Keskitalo}}, \citenamefont
  {{Kiiveri}}, \citenamefont {{Kim}}, \citenamefont {{Kisner}}, \citenamefont
  {{Knox}}, \citenamefont {{Krachmalnicoff}}, \citenamefont {{Kunz}},
  \citenamefont {{Kurki-Suonio}}, \citenamefont {{Lagache}}, \citenamefont
  {{Lamarre}}, \citenamefont {{Lasenby}}, \citenamefont {{Lattanzi}},
  \citenamefont {{Lawrence}}, \citenamefont {{Le Jeune}}, \citenamefont
  {{Lemos}}, \citenamefont {{Lesgourgues}}, \citenamefont {{Levrier}},
  \citenamefont {{Lewis}}, \citenamefont {{Liguori}}, \citenamefont {{Lilje}},
  \citenamefont {{Lilley}}, \citenamefont {{Lindholm}}, \citenamefont
  {{L{\'o}pez-Caniego}}, \citenamefont {{Lubin}}, \citenamefont {{Ma}},
  \citenamefont {{Mac{\'\i}as-P{\'e}rez}}, \citenamefont {{Maggio}},
  \citenamefont {{Maino}}, \citenamefont {{Mandolesi}}, \citenamefont
  {{Mangilli}}, \citenamefont {{Marcos-Caballero}}, \citenamefont {{Maris}},
  \citenamefont {{Martin}}, \citenamefont {{Martinelli}}, \citenamefont
  {{Mart{\'\i}nez-Gonz{\'a}lez}}, \citenamefont {{Matarrese}}, \citenamefont
  {{Mauri}}, \citenamefont {{McEwen}}, \citenamefont {{Meinhold}},
  \citenamefont {{Melchiorri}}, \citenamefont {{Mennella}}, \citenamefont
  {{Migliaccio}}, \citenamefont {{Millea}}, \citenamefont {{Mitra}},
  \citenamefont {{Miville-Desch{\^e}nes}}, \citenamefont {{Molinari}},
  \citenamefont {{Montier}}, \citenamefont {{Morgante}}, \citenamefont
  {{Moss}}, \citenamefont {{Natoli}}, \citenamefont {{N{\o}rgaard-Nielsen}},
  \citenamefont {{Pagano}}, \citenamefont {{Paoletti}}, \citenamefont
  {{Partridge}}, \citenamefont {{Patanchon}}, \citenamefont {{Peiris}},
  \citenamefont {{Perrotta}}, \citenamefont {{Pettorino}}, \citenamefont
  {{Piacentini}}, \citenamefont {{Polastri}}, \citenamefont {{Polenta}},
  \citenamefont {{Puget}}, \citenamefont {{Rachen}}, \citenamefont
  {{Reinecke}}, \citenamefont {{Remazeilles}}, \citenamefont {{Renzi}},
  \citenamefont {{Rocha}}, \citenamefont {{Rosset}}, \citenamefont {{Roudier}},
  \citenamefont {{Rubi{\~n}o-Mart{\'\i}n}}, \citenamefont {{Ruiz-Granados}},
  \citenamefont {{Salvati}}, \citenamefont {{Sandri}}, \citenamefont
  {{Savelainen}}, \citenamefont {{Scott}}, \citenamefont {{Shellard}},
  \citenamefont {{Sirignano}}, \citenamefont {{Sirri}}, \citenamefont
  {{Spencer}}, \citenamefont {{Sunyaev}}, \citenamefont {{Suur-Uski}},
  \citenamefont {{Tauber}}, \citenamefont {{Tavagnacco}}, \citenamefont
  {{Tenti}}, \citenamefont {{Toffolatti}}, \citenamefont {{Tomasi}},
  \citenamefont {{Trombetti}}, \citenamefont {{Valenziano}}, \citenamefont
  {{Valiviita}}, \citenamefont {{Van Tent}}, \citenamefont {{Vibert}},
  \citenamefont {{Vielva}}, \citenamefont {{Villa}}, \citenamefont
  {{Vittorio}}, \citenamefont {{Wandelt}}, \citenamefont {{Wehus}},
  \citenamefont {{White}}, \citenamefont {{White}}, \citenamefont {{Zacchei}},\
  and\ \citenamefont {{Zonca}}}]{2020A&A...641A...6P}%
  \BibitemOpen
  \bibfield  {author} {\bibinfo {author} {\bibnamefont {{Planck
  Collaboration}}},  \emph {et~al.},\ }\href {\doibase
  10.1051/0004-6361/201833910} {\bibfield  {journal} {\bibinfo  {journal}
  {\aap}\ }\textbf {\bibinfo {volume} {641}},\ \bibinfo {eid} {A6} (\bibinfo
  {year} {2020})},\ \Eprint {http://arxiv.org/abs/1807.06209} {arXiv:1807.06209
  [astro-ph.CO]} \BibitemShut {NoStop}%
\bibitem [{\citenamefont {{Riess}}\ \emph {et~al.}(2022)\citenamefont
  {{Riess}}, \citenamefont {{Yuan}}, \citenamefont {{Macri}}, \citenamefont
  {{Scolnic}}, \citenamefont {{Brout}}, \citenamefont {{Casertano}},
  \citenamefont {{Jones}}, \citenamefont {{Murakami}}, \citenamefont {{Anand}},
  \citenamefont {{Breuval}}, \citenamefont {{Brink}}, \citenamefont
  {{Filippenko}}, \citenamefont {{Hoffmann}}, \citenamefont {{Jha}},
  \citenamefont {{D'arcy Kenworthy}}, \citenamefont {{Mackenty}}, \citenamefont
  {{Stahl}},\ and\ \citenamefont {{Zheng}}}]{2022ApJ...934L...7R}%
  \BibitemOpen
  \bibfield  {author} {\bibinfo {author} {\bibfnamefont {A.~G.}\ \bibnamefont
  {{Riess}}},  \emph {et~al.},\ }\href {\doibase 10.3847/2041-8213/ac5c5b}
  {\bibfield  {journal} {\bibinfo  {journal} {\apjl}\ }\textbf {\bibinfo
  {volume} {934}},\ \bibinfo {eid} {L7} (\bibinfo {year} {2022})},\ \Eprint
  {http://arxiv.org/abs/2112.04510} {arXiv:2112.04510 [astro-ph.CO]}
  \BibitemShut {NoStop}%
\bibitem [{\citenamefont {{Di Valentino}}\ \emph {et~al.}(2025)\citenamefont
  {{Di Valentino}}, \citenamefont {{Said}}, \citenamefont {{Riess}},
  \citenamefont {{Pollo}}, \citenamefont {{Poulin}}, \citenamefont
  {{G{\'o}mez-Valent}}, \citenamefont {{Weltman}}, \citenamefont {{Palmese}},
  \citenamefont {{Huang}}, \citenamefont {{van de Bruck}},\ and\ \citenamefont
  {et~al.}}]{2025PDU....4901965D}%
  \BibitemOpen
  \bibfield  {author} {\bibinfo {author} {\bibfnamefont {E.}~\bibnamefont {{Di
  Valentino}}},  \emph {et~al.},\ }\href {\doibase 10.1016/j.dark.2025.101965}
  {\bibfield  {journal} {\bibinfo  {journal} {Physics of the Dark Universe}\
  }\textbf {\bibinfo {volume} {49}},\ \bibinfo {eid} {101965} (\bibinfo {year}
  {2025})},\ \Eprint {http://arxiv.org/abs/2504.01669} {arXiv:2504.01669
  [astro-ph.CO]} \BibitemShut {NoStop}%
\bibitem [{\citenamefont {{Hu}}\ and\ \citenamefont
  {{Wang}}(2023)}]{2023Univ....9...94H}%
  \BibitemOpen
  \bibfield  {author} {\bibinfo {author} {\bibfnamefont {J.-P.}\ \bibnamefont
  {{Hu}}}\ and\ \bibinfo {author} {\bibfnamefont {F.-Y.}\ \bibnamefont
  {{Wang}}},\ }\href {\doibase 10.3390/universe9020094} {\bibfield  {journal}
  {\bibinfo  {journal} {Universe}\ }\textbf {\bibinfo {volume} {9}},\ \bibinfo
  {eid} {94} (\bibinfo {year} {2023})},\ \Eprint
  {http://arxiv.org/abs/2302.05709} {arXiv:2302.05709 [astro-ph.CO]}
  \BibitemShut {NoStop}%
\bibitem [{\citenamefont {{Vagnozzi}}(2023)}]{2023Univ....9..393V}%
  \BibitemOpen
  \bibfield  {author} {\bibinfo {author} {\bibfnamefont {S.}~\bibnamefont
  {{Vagnozzi}}},\ }\href {\doibase 10.3390/universe9090393} {\bibfield
  {journal} {\bibinfo  {journal} {Universe}\ }\textbf {\bibinfo {volume} {9}},\
  \bibinfo {eid} {393} (\bibinfo {year} {2023})},\ \Eprint
  {http://arxiv.org/abs/2308.16628} {arXiv:2308.16628 [astro-ph.CO]}
  \BibitemShut {NoStop}%
\bibitem [{\citenamefont {{Persic}}\ and\ \citenamefont
  {{Salucci}}(1992)}]{1992MNRAS.258P..14P}%
  \BibitemOpen
  \bibfield  {author} {\bibinfo {author} {\bibfnamefont {M.}~\bibnamefont
  {{Persic}}}\ and\ \bibinfo {author} {\bibfnamefont {P.}~\bibnamefont
  {{Salucci}}},\ }\href {\doibase 10.1093/mnras/258.1.14P} {\bibfield
  {journal} {\bibinfo  {journal} {\mnras}\ }\textbf {\bibinfo {volume} {258}},\
  \bibinfo {pages} {14P} (\bibinfo {year} {1992})},\ \Eprint
  {http://arxiv.org/abs/astro-ph/0502178} {arXiv:astro-ph/0502178 [astro-ph]}
  \BibitemShut {NoStop}%
\bibitem [{\citenamefont {{Fukugita}}\ \emph {et~al.}(1998)\citenamefont
  {{Fukugita}}, \citenamefont {{Hogan}},\ and\ \citenamefont
  {{Peebles}}}]{1998ApJ...503..518F}%
  \BibitemOpen
  \bibfield  {author} {\bibinfo {author} {\bibfnamefont {M.}~\bibnamefont
  {{Fukugita}}}, \bibinfo {author} {\bibfnamefont {C.~J.}\ \bibnamefont
  {{Hogan}}}, \ and\ \bibinfo {author} {\bibfnamefont {P.~J.~E.}\ \bibnamefont
  {{Peebles}}},\ }\href {\doibase 10.1086/306025} {\bibfield  {journal}
  {\bibinfo  {journal} {\apj}\ }\textbf {\bibinfo {volume} {503}},\ \bibinfo
  {pages} {518} (\bibinfo {year} {1998})},\ \Eprint
  {http://arxiv.org/abs/astro-ph/9712020} {arXiv:astro-ph/9712020 [astro-ph]}
  \BibitemShut {NoStop}%
\bibitem [{\citenamefont {{Fukugita}}\ and\ \citenamefont
  {{Peebles}}(2004)}]{2004ApJ...616..643F}%
  \BibitemOpen
  \bibfield  {author} {\bibinfo {author} {\bibfnamefont {M.}~\bibnamefont
  {{Fukugita}}}\ and\ \bibinfo {author} {\bibfnamefont {P.~J.~E.}\ \bibnamefont
  {{Peebles}}},\ }\href {\doibase 10.1086/425155} {\bibfield  {journal}
  {\bibinfo  {journal} {\apj}\ }\textbf {\bibinfo {volume} {616}},\ \bibinfo
  {pages} {643} (\bibinfo {year} {2004})},\ \Eprint
  {http://arxiv.org/abs/astro-ph/0406095} {arXiv:astro-ph/0406095 [astro-ph]}
  \BibitemShut {NoStop}%
\bibitem [{\citenamefont {{Shull}}\ \emph {et~al.}(2012)\citenamefont
  {{Shull}}, \citenamefont {{Smith}},\ and\ \citenamefont
  {{Danforth}}}]{2012ApJ...759...23S}%
  \BibitemOpen
  \bibfield  {author} {\bibinfo {author} {\bibfnamefont {J.~M.}\ \bibnamefont
  {{Shull}}}, \bibinfo {author} {\bibfnamefont {B.~D.}\ \bibnamefont
  {{Smith}}}, \ and\ \bibinfo {author} {\bibfnamefont {C.~W.}\ \bibnamefont
  {{Danforth}}},\ }\href {\doibase 10.1088/0004-637X/759/1/23} {\bibfield
  {journal} {\bibinfo  {journal} {\apj}\ }\textbf {\bibinfo {volume} {759}},\
  \bibinfo {eid} {23} (\bibinfo {year} {2012})},\ \Eprint
  {http://arxiv.org/abs/1112.2706} {arXiv:1112.2706 [astro-ph.CO]} \BibitemShut
  {NoStop}%
\bibitem [{\citenamefont {{McQuinn}}(2014)}]{2014ApJ...780L..33M}%
  \BibitemOpen
  \bibfield  {author} {\bibinfo {author} {\bibfnamefont {M.}~\bibnamefont
  {{McQuinn}}},\ }\href {\doibase 10.1088/2041-8205/780/2/L33} {\bibfield
  {journal} {\bibinfo  {journal} {\apjl}\ }\textbf {\bibinfo {volume} {780}},\
  \bibinfo {eid} {L33} (\bibinfo {year} {2014})},\ \Eprint
  {http://arxiv.org/abs/1309.4451} {arXiv:1309.4451 [astro-ph.CO]} \BibitemShut
  {NoStop}%
\bibitem [{\citenamefont {{McQuinn}}(2016)}]{2016ARA&A..54..313M}%
  \BibitemOpen
  \bibfield  {author} {\bibinfo {author} {\bibfnamefont {M.}~\bibnamefont
  {{McQuinn}}},\ }\href {\doibase 10.1146/annurev-astro-082214-122355}
  {\bibfield  {journal} {\bibinfo  {journal} {\araa}\ }\textbf {\bibinfo
  {volume} {54}},\ \bibinfo {pages} {313} (\bibinfo {year} {2016})},\ \Eprint
  {http://arxiv.org/abs/1512.00086} {arXiv:1512.00086 [astro-ph.CO]}
  \BibitemShut {NoStop}%
\bibitem [{\citenamefont {{Ravi}}(2019)}]{2019ApJ...872...88R}%
  \BibitemOpen
  \bibfield  {author} {\bibinfo {author} {\bibfnamefont {V.}~\bibnamefont
  {{Ravi}}},\ }\href {\doibase 10.3847/1538-4357/aafb30} {\bibfield  {journal}
  {\bibinfo  {journal} {\apj}\ }\textbf {\bibinfo {volume} {872}},\ \bibinfo
  {eid} {88} (\bibinfo {year} {2019})},\ \Eprint
  {http://arxiv.org/abs/1804.07291} {arXiv:1804.07291 [astro-ph.HE]}
  \BibitemShut {NoStop}%
\bibitem [{\citenamefont {{Mu{\~n}oz}}\ and\ \citenamefont
  {{Loeb}}(2018)}]{2018PhRvD..98j3518M}%
  \BibitemOpen
  \bibfield  {author} {\bibinfo {author} {\bibfnamefont {J.~B.}\ \bibnamefont
  {{Mu{\~n}oz}}}\ and\ \bibinfo {author} {\bibfnamefont {A.}~\bibnamefont
  {{Loeb}}},\ }\href {\doibase 10.1103/PhysRevD.98.103518} {\bibfield
  {journal} {\bibinfo  {journal} {\prd}\ }\textbf {\bibinfo {volume} {98}},\
  \bibinfo {eid} {103518} (\bibinfo {year} {2018})},\ \Eprint
  {http://arxiv.org/abs/1809.04074} {arXiv:1809.04074 [astro-ph.CO]}
  \BibitemShut {NoStop}%
\bibitem [{\citenamefont {{Li}}\ \emph {et~al.}(2019)\citenamefont {{Li}},
  \citenamefont {{Gao}}, \citenamefont {{Wei}}, \citenamefont {{Yang}},
  \citenamefont {{Zhang}},\ and\ \citenamefont {{Zhu}}}]{2019ApJ...876..146L}%
  \BibitemOpen
  \bibfield  {author} {\bibinfo {author} {\bibfnamefont {Z.}~\bibnamefont
  {{Li}}},  \emph {et~al.},\ }\href {\doibase 10.3847/1538-4357/ab18fe}
  {\bibfield  {journal} {\bibinfo  {journal} {\apj}\ }\textbf {\bibinfo
  {volume} {876}},\ \bibinfo {eid} {146} (\bibinfo {year} {2019})},\ \Eprint
  {http://arxiv.org/abs/1904.08927} {arXiv:1904.08927 [astro-ph.CO]}
  \BibitemShut {NoStop}%
\bibitem [{\citenamefont {{Li}}\ \emph {et~al.}(2020)\citenamefont {{Li}},
  \citenamefont {{Gao}}, \citenamefont {{Wei}}, \citenamefont {{Yang}},
  \citenamefont {{Zhang}},\ and\ \citenamefont {{Zhu}}}]{2020MNRAS.496L..28L}%
  \BibitemOpen
  \bibfield  {author} {\bibinfo {author} {\bibfnamefont {Z.}~\bibnamefont
  {{Li}}},  \emph {et~al.},\ }\href {\doibase 10.1093/mnrasl/slaa070}
  {\bibfield  {journal} {\bibinfo  {journal} {\mnras}\ }\textbf {\bibinfo
  {volume} {496}},\ \bibinfo {pages} {L28} (\bibinfo {year} {2020})},\ \Eprint
  {http://arxiv.org/abs/2004.08393} {arXiv:2004.08393 [astro-ph.HE]}
  \BibitemShut {NoStop}%
\bibitem [{\citenamefont {{Qiang}}\ and\ \citenamefont
  {{Wei}}(2020)}]{2020JCAP...04..023Q}%
  \BibitemOpen
  \bibfield  {author} {\bibinfo {author} {\bibfnamefont {D.-C.}\ \bibnamefont
  {{Qiang}}}\ and\ \bibinfo {author} {\bibfnamefont {H.}~\bibnamefont
  {{Wei}}},\ }\href {\doibase 10.1088/1475-7516/2020/04/023} {\bibfield
  {journal} {\bibinfo  {journal} {\jcap}\ }\textbf {\bibinfo {volume} {2020}},\
  \bibinfo {eid} {023} (\bibinfo {year} {2020})},\ \Eprint
  {http://arxiv.org/abs/2002.10189} {arXiv:2002.10189 [astro-ph.CO]}
  \BibitemShut {NoStop}%
\bibitem [{\citenamefont {{Walters}}\ \emph {et~al.}(2019)\citenamefont
  {{Walters}}, \citenamefont {{Ma}}, \citenamefont {{Sievers}},\ and\
  \citenamefont {{Weltman}}}]{2019PhRvD.100j3519W}%
  \BibitemOpen
  \bibfield  {author} {\bibinfo {author} {\bibfnamefont {A.}~\bibnamefont
  {{Walters}}}, \bibinfo {author} {\bibfnamefont {Y.-Z.}\ \bibnamefont {{Ma}}},
  \bibinfo {author} {\bibfnamefont {J.}~\bibnamefont {{Sievers}}}, \ and\
  \bibinfo {author} {\bibfnamefont {A.}~\bibnamefont {{Weltman}}},\ }\href
  {\doibase 10.1103/PhysRevD.100.103519} {\bibfield  {journal} {\bibinfo
  {journal} {\prd}\ }\textbf {\bibinfo {volume} {100}},\ \bibinfo {eid}
  {103519} (\bibinfo {year} {2019})},\ \Eprint
  {http://arxiv.org/abs/1909.02821} {arXiv:1909.02821 [astro-ph.CO]}
  \BibitemShut {NoStop}%
\bibitem [{\citenamefont {{Wei}}\ \emph {et~al.}(2019)\citenamefont {{Wei}},
  \citenamefont {{Li}}, \citenamefont {{Gao}},\ and\ \citenamefont
  {{Wu}}}]{2019JCAP...09..039W}%
  \BibitemOpen
  \bibfield  {author} {\bibinfo {author} {\bibfnamefont {J.-J.}\ \bibnamefont
  {{Wei}}}, \bibinfo {author} {\bibfnamefont {Z.}~\bibnamefont {{Li}}},
  \bibinfo {author} {\bibfnamefont {H.}~\bibnamefont {{Gao}}}, \ and\ \bibinfo
  {author} {\bibfnamefont {X.-F.}\ \bibnamefont {{Wu}}},\ }\href {\doibase
  10.1088/1475-7516/2019/09/039} {\bibfield  {journal} {\bibinfo  {journal}
  {\jcap}\ }\textbf {\bibinfo {volume} {2019}},\ \bibinfo {eid} {039} (\bibinfo
  {year} {2019})},\ \Eprint {http://arxiv.org/abs/1907.09772} {arXiv:1907.09772
  [astro-ph.CO]} \BibitemShut {NoStop}%
\bibitem [{\citenamefont {{Macquart}}\ \emph {et~al.}(2020)\citenamefont
  {{Macquart}}, \citenamefont {{Prochaska}}, \citenamefont {{McQuinn}},
  \citenamefont {{Bannister}}, \citenamefont {{Bhandari}}, \citenamefont
  {{Day}}, \citenamefont {{Deller}}, \citenamefont {{Ekers}}, \citenamefont
  {{James}}, \citenamefont {{Marnoch}}, \citenamefont {{Os{\l}owski}},
  \citenamefont {{Phillips}}, \citenamefont {{Ryder}}, \citenamefont {{Scott}},
  \citenamefont {{Shannon}},\ and\ \citenamefont
  {{Tejos}}}]{2020Natur.581..391M}%
  \BibitemOpen
  \bibfield  {author} {\bibinfo {author} {\bibfnamefont {J.-P.}\ \bibnamefont
  {{Macquart}}},  \emph {et~al.},\ }\href {\doibase 10.1038/s41586-020-2300-2}
  {\bibfield  {journal} {\bibinfo  {journal} {\nat}\ }\textbf {\bibinfo
  {volume} {581}},\ \bibinfo {pages} {391} (\bibinfo {year} {2020})},\ \Eprint
  {http://arxiv.org/abs/2005.13161} {arXiv:2005.13161 [astro-ph.CO]}
  \BibitemShut {NoStop}%
\bibitem [{\citenamefont {{Yang}}\ \emph {et~al.}(2022)\citenamefont {{Yang}},
  \citenamefont {{Wu}},\ and\ \citenamefont {{Wang}}}]{2022ApJ...940L..29Y}%
  \BibitemOpen
  \bibfield  {author} {\bibinfo {author} {\bibfnamefont {K.~B.}\ \bibnamefont
  {{Yang}}}, \bibinfo {author} {\bibfnamefont {Q.}~\bibnamefont {{Wu}}}, \ and\
  \bibinfo {author} {\bibfnamefont {F.~Y.}\ \bibnamefont {{Wang}}},\ }\href
  {\doibase 10.3847/2041-8213/aca145} {\bibfield  {journal} {\bibinfo
  {journal} {\apjl}\ }\textbf {\bibinfo {volume} {940}},\ \bibinfo {eid} {L29}
  (\bibinfo {year} {2022})},\ \Eprint {http://arxiv.org/abs/2211.04058}
  {arXiv:2211.04058 [astro-ph.HE]} \BibitemShut {NoStop}%
\bibitem [{\citenamefont {{Cordes}}\ \emph {et~al.}(2022)\citenamefont
  {{Cordes}}, \citenamefont {{Ocker}},\ and\ \citenamefont
  {{Chatterjee}}}]{2022ApJ...931...88C}%
  \BibitemOpen
  \bibfield  {author} {\bibinfo {author} {\bibfnamefont {J.~M.}\ \bibnamefont
  {{Cordes}}}, \bibinfo {author} {\bibfnamefont {S.~K.}\ \bibnamefont
  {{Ocker}}}, \ and\ \bibinfo {author} {\bibfnamefont {S.}~\bibnamefont
  {{Chatterjee}}},\ }\href {\doibase 10.3847/1538-4357/ac6873} {\bibfield
  {journal} {\bibinfo  {journal} {\apj}\ }\textbf {\bibinfo {volume} {931}},\
  \bibinfo {eid} {88} (\bibinfo {year} {2022})},\ \Eprint
  {http://arxiv.org/abs/2108.01172} {arXiv:2108.01172 [astro-ph.HE]}
  \BibitemShut {NoStop}%
\bibitem [{\citenamefont {{Wang}}\ and\ \citenamefont
  {{Wei}}(2023)}]{2023ApJ...944...50W}%
  \BibitemOpen
  \bibfield  {author} {\bibinfo {author} {\bibfnamefont {B.}~\bibnamefont
  {{Wang}}}\ and\ \bibinfo {author} {\bibfnamefont {J.-J.}\ \bibnamefont
  {{Wei}}},\ }\href {\doibase 10.3847/1538-4357/acb2c8} {\bibfield  {journal}
  {\bibinfo  {journal} {\apj}\ }\textbf {\bibinfo {volume} {944}},\ \bibinfo
  {eid} {50} (\bibinfo {year} {2023})},\ \Eprint
  {http://arxiv.org/abs/2211.02209} {arXiv:2211.02209 [astro-ph.CO]}
  \BibitemShut {NoStop}%
\bibitem [{\citenamefont {{Lin}}\ and\ \citenamefont
  {{Zou}}(2023)}]{2023MNRAS.520.6237L}%
  \BibitemOpen
  \bibfield  {author} {\bibinfo {author} {\bibfnamefont {H.-N.}\ \bibnamefont
  {{Lin}}}\ and\ \bibinfo {author} {\bibfnamefont {R.}~\bibnamefont {{Zou}}},\
  }\href {\doibase 10.1093/mnras/stad509} {\bibfield  {journal} {\bibinfo
  {journal} {\mnras}\ }\textbf {\bibinfo {volume} {520}},\ \bibinfo {pages}
  {6237} (\bibinfo {year} {2023})},\ \Eprint {http://arxiv.org/abs/2302.10585}
  {arXiv:2302.10585 [astro-ph.CO]} \BibitemShut {NoStop}%
\bibitem [{\citenamefont {{Zhang}}\ \emph {et~al.}(2023)\citenamefont
  {{Zhang}}, \citenamefont {{Zhao}}, \citenamefont {{Li}}, \citenamefont
  {{Zhang}}, \citenamefont {{Li}},\ and\ \citenamefont
  {{Zhang}}}]{2023SCPMA..6620412Z}%
  \BibitemOpen
  \bibfield  {author} {\bibinfo {author} {\bibfnamefont {J.-G.}\ \bibnamefont
  {{Zhang}}},  \emph {et~al.},\ }\href {\doibase 10.1007/s11433-023-2212-9}
  {\bibfield  {journal} {\bibinfo  {journal} {Sci. China Phys. Mech. Astron.}\
  }\textbf {\bibinfo {volume} {66}},\ \bibinfo {eid} {120412} (\bibinfo {year}
  {2023})},\ \Eprint {http://arxiv.org/abs/2307.01605} {arXiv:2307.01605
  [astro-ph.CO]} \BibitemShut {NoStop}%
\bibitem [{\citenamefont {{Zhang}}\ \emph
  {et~al.}(2025{\natexlab{b}})\citenamefont {{Zhang}}, \citenamefont {{Song}},
  \citenamefont {{Sun}}, \citenamefont {{Zhao}}, \citenamefont {{Zhang}},\ and\
  \citenamefont {{Zhang}}}]{2025arXiv250706841Z}%
  \BibitemOpen
  \bibfield  {author} {\bibinfo {author} {\bibfnamefont {J.-G.}\ \bibnamefont
  {{Zhang}}},  \emph {et~al.},\ }\href {\doibase 10.48550/arXiv.2507.06841}
  {\bibfield  {journal} {\bibinfo  {journal} {arXiv e-prints}\ } (\bibinfo
  {year} {2025}{\natexlab{b}})},\ \Eprint {http://arxiv.org/abs/2507.06841}
  {arXiv:2507.06841 [astro-ph.CO]} \BibitemShut {NoStop}%
\bibitem [{\citenamefont {{Zhang}}\ \emph
  {et~al.}(2025{\natexlab{c}})\citenamefont {{Zhang}}, \citenamefont
  {{Nagamine}}, \citenamefont {{Oku}}, \citenamefont {{Lee}}, \citenamefont
  {{Fukushima}}, \citenamefont {{Tomaru}}, \citenamefont {{Zhang}},
  \citenamefont {{Medlock}},\ and\ \citenamefont
  {{Nagai}}}]{2025ApJ...993..162Z}%
  \BibitemOpen
  \bibfield  {author} {\bibinfo {author} {\bibfnamefont {Z.~J.}\ \bibnamefont
  {{Zhang}}},  \emph {et~al.},\ }\href {\doibase 10.3847/1538-4357/ae00c2}
  {\bibfield  {journal} {\bibinfo  {journal} {\apj}\ }\textbf {\bibinfo
  {volume} {993}},\ \bibinfo {eid} {162} (\bibinfo {year}
  {2025}{\natexlab{c}})},\ \Eprint {http://arxiv.org/abs/2503.12741}
  {arXiv:2503.12741 [astro-ph.CO]} \BibitemShut {NoStop}%
\bibitem [{\citenamefont {{Lemos}}(2025)}]{2025JCAP...11..060L}%
  \BibitemOpen
  \bibfield  {author} {\bibinfo {author} {\bibfnamefont {T.}~\bibnamefont
  {{Lemos}}},\ }\href {\doibase 10.1088/1475-7516/2025/11/060} {\bibfield
  {journal} {\bibinfo  {journal} {\jcap}\ }\textbf {\bibinfo {volume} {2025}},\
  \bibinfo {eid} {060} (\bibinfo {year} {2025})},\ \Eprint
  {http://arxiv.org/abs/2507.17693} {arXiv:2507.17693 [astro-ph.CO]}
  \BibitemShut {NoStop}%
\bibitem [{\citenamefont {{Connor}}\ \emph {et~al.}(2025)\citenamefont
  {{Connor}}, \citenamefont {{Ravi}}, \citenamefont {{Sharma}}, \citenamefont
  {{Ocker}}, \citenamefont {{Faber}}, \citenamefont {{Hallinan}}, \citenamefont
  {{Harnach}}, \citenamefont {{Hellbourg}}, \citenamefont {{Hobbs}},
  \citenamefont {{Hodge}}, \citenamefont {{Hodges}}, \citenamefont
  {{Kosogorov}}, \citenamefont {{Lamb}}, \citenamefont {{Law}}, \citenamefont
  {{Rasmussen}}, \citenamefont {{Sherman}}, \citenamefont {{Somalwar}},
  \citenamefont {{Weinreb}}, \citenamefont {{Woody}},\ and\ \citenamefont
  {{Konietzka}}}]{2025NatAs...9.1226C}%
  \BibitemOpen
  \bibfield  {author} {\bibinfo {author} {\bibfnamefont {L.}~\bibnamefont
  {{Connor}}},  \emph {et~al.},\ }\href {\doibase 10.1038/s41550-025-02566-y}
  {\bibfield  {journal} {\bibinfo  {journal} {Nature Astronomy}\ }\textbf
  {\bibinfo {volume} {9}},\ \bibinfo {pages} {1226} (\bibinfo {year} {2025})},\
  \Eprint {http://arxiv.org/abs/2409.16952} {arXiv:2409.16952 [astro-ph.CO]}
  \BibitemShut {NoStop}%
\bibitem [{\citenamefont {{Sales}}\ \emph {et~al.}(2026)\citenamefont
  {{Sales}}, \citenamefont {{de Farias}}, \citenamefont {{Queiroz}},
  \citenamefont {{Batista}}, \citenamefont {{Ribeiro}},\ and\ \citenamefont
  {{Santos}}}]{2026arXiv260501990S}%
  \BibitemOpen
  \bibfield  {author} {\bibinfo {author} {\bibfnamefont {L.~L.}\ \bibnamefont
  {{Sales}}},  \emph {et~al.},\ }\href {\doibase 10.48550/arXiv.2605.01990}
  {\bibfield  {journal} {\bibinfo  {journal} {arXiv e-prints}\ } (\bibinfo
  {year} {2026})},\ \Eprint {http://arxiv.org/abs/2605.01990} {arXiv:2605.01990
  [astro-ph.CO]} \BibitemShut {NoStop}%
\bibitem [{\citenamefont {{Liu}}\ \emph
  {et~al.}(2026{\natexlab{b}})\citenamefont {{Liu}}, \citenamefont {{Zhang}},
  \citenamefont {{Wei}}, \citenamefont {{Wu}}, \citenamefont {{Yu}},\ and\
  \citenamefont {{Wu}}}]{2026PhRvD.114d3537L}%
  \BibitemOpen
  \bibfield  {author} {\bibinfo {author} {\bibfnamefont {Y.}~\bibnamefont
  {{Liu}}},  \emph {et~al.},\ }\href {\doibase 10.1103/mdvc-wq7t} {\bibfield
  {journal} {\bibinfo  {journal} {\prd}\ }\textbf {\bibinfo {volume} {114}},\
  \bibinfo {eid} {043537} (\bibinfo {year} {2026}{\natexlab{b}})},\ \Eprint
  {http://arxiv.org/abs/2506.03536} {arXiv:2506.03536 [astro-ph.CO]}
  \BibitemShut {NoStop}%
\bibitem [{\citenamefont {{Caleb}}\ \emph
  {et~al.}(2026{\natexlab{b}})\citenamefont {{Caleb}}, \citenamefont
  {{Fortunato}}, \citenamefont {{Hagstotz}}, \citenamefont {{James}},
  \citenamefont {{Jahns-Schindler}}, \citenamefont {{Jow}}, \citenamefont
  {{Keane}}, \citenamefont {{Konar}}, \citenamefont {{Ma}}, \citenamefont
  {{Michilli}},\ and\ \citenamefont {et~al.}}]{2026aask.bookE.123C}%
  \BibitemOpen
  \bibfield  {author} {\bibinfo {author} {\bibfnamefont {M.}~\bibnamefont
  {{Caleb}}},  \emph {et~al.},\ }in\ \href {\doibase 10.48550/arXiv.2606.29388}
  {\emph {\bibinfo {booktitle} {Advancing Astrophysics with the SKA I}}},\
  \bibinfo {editor} {edited by\ \bibinfo {editor} {\bibfnamefont
  {A.}~\bibnamefont {{Bonaldi}}},  \emph {et~al.}}\ (\bibinfo {year} {2026})\
  p.\ \bibinfo {pages} {123}\BibitemShut {NoStop}%
\bibitem [{\citenamefont {{Zhai}}\ \emph {et~al.}(2026)\citenamefont {{Zhai}},
  \citenamefont {{Wang}}, \citenamefont {{Dai}},\ and\ \citenamefont
  {{Cen}}}]{2026arXiv260809014Z}%
  \BibitemOpen
  \bibfield  {author} {\bibinfo {author} {\bibfnamefont {D.-H.}\ \bibnamefont
  {{Zhai}}}, \bibinfo {author} {\bibfnamefont {F.~Y.}\ \bibnamefont {{Wang}}},
  \bibinfo {author} {\bibfnamefont {Z.-G.}\ \bibnamefont {{Dai}}}, \ and\
  \bibinfo {author} {\bibfnamefont {R.}~\bibnamefont {{Cen}}},\ }\href
  {\doibase 10.48550/arXiv.2608.09014} {\bibfield  {journal} {\bibinfo
  {journal} {arXiv e-prints}\ } (\bibinfo {year} {2026})},\ \Eprint
  {http://arxiv.org/abs/2608.09014} {arXiv:2608.09014 [astro-ph.HE]}
  \BibitemShut {NoStop}%
\bibitem [{\citenamefont {{Mo}}\ \emph {et~al.}(2025)\citenamefont {{Mo}},
  \citenamefont {{Zhu}}, \citenamefont {{Yang}}, \citenamefont {{Zheng}},\ and\
  \citenamefont {{Feng}}}]{2025ApJ...995..183M}%
  \BibitemOpen
  \bibfield  {author} {\bibinfo {author} {\bibfnamefont {J.-F.}\ \bibnamefont
  {{Mo}}}, \bibinfo {author} {\bibfnamefont {W.}~\bibnamefont {{Zhu}}},
  \bibinfo {author} {\bibfnamefont {Q.-R.}\ \bibnamefont {{Yang}}}, \bibinfo
  {author} {\bibfnamefont {Y.}~\bibnamefont {{Zheng}}}, \ and\ \bibinfo
  {author} {\bibfnamefont {L.-L.}\ \bibnamefont {{Feng}}},\ }\href {\doibase
  10.3847/1538-4357/ae1a7c} {\bibfield  {journal} {\bibinfo  {journal} {\apj}\
  }\textbf {\bibinfo {volume} {995}},\ \bibinfo {eid} {183} (\bibinfo {year}
  {2025})},\ \Eprint {http://arxiv.org/abs/2508.19861} {arXiv:2508.19861
  [astro-ph.CO]} \BibitemShut {NoStop}%
\bibitem [{\citenamefont {Wang}\ and\ \citenamefont
  {Fang}(2026)}]{Wang:2026yuf}%
  \BibitemOpen
  \bibfield  {author} {\bibinfo {author} {\bibfnamefont {J.}~\bibnamefont
  {Wang}}\ and\ \bibinfo {author} {\bibfnamefont {T.}~\bibnamefont {Fang}},\
  }\href {\doibase 10.3847/1538-4357/aeaed5} {\bibfield  {journal} {\bibinfo
  {journal} {Astrophys. J.}\ }\textbf {\bibinfo {volume} {1012}},\ \bibinfo
  {pages} {21} (\bibinfo {year} {2026})},\ \Eprint
  {http://arxiv.org/abs/2611.31805} {arXiv:2611.31805 [astro-ph.CO]}
  \BibitemShut {NoStop}%
\bibitem [{\citenamefont {{Sun}}\ \emph {et~al.}(2026)\citenamefont {{Sun}},
  \citenamefont {{Zhang}}, \citenamefont {{Sun}}, \citenamefont {{Zhang}},\
  and\ \citenamefont {{Zhang}}}]{2026arXiv261124542S}%
  \BibitemOpen
  \bibfield  {author} {\bibinfo {author} {\bibfnamefont {T.-Y.}\ \bibnamefont
  {{Sun}}}, \bibinfo {author} {\bibfnamefont {J.-G.}\ \bibnamefont {{Zhang}}},
  \bibinfo {author} {\bibfnamefont {W.-P.}\ \bibnamefont {{Sun}}}, \bibinfo
  {author} {\bibfnamefont {J.-F.}\ \bibnamefont {{Zhang}}}, \ and\ \bibinfo
  {author} {\bibfnamefont {X.}~\bibnamefont {{Zhang}}},\ }\href {\doibase
  10.48550/arXiv.2611.24542} {\bibfield  {journal} {\bibinfo  {journal} {arXiv
  e-prints}\ } (\bibinfo {year} {2026})},\ \Eprint
  {http://arxiv.org/abs/2611.24542} {arXiv:2611.24542 [astro-ph.CO]}
  \BibitemShut {NoStop}%
\bibitem [{\citenamefont {{Sch{\"o}neberg}}(2024)}]{2024JCAP...06..006S}%
  \BibitemOpen
  \bibfield  {author} {\bibinfo {author} {\bibfnamefont {N.}~\bibnamefont
  {{Sch{\"o}neberg}}},\ }\href {\doibase 10.1088/1475-7516/2024/06/006}
  {\bibfield  {journal} {\bibinfo  {journal} {\jcap}\ }\textbf {\bibinfo
  {volume} {2024}},\ \bibinfo {eid} {006} (\bibinfo {year} {2024})},\ \Eprint
  {http://arxiv.org/abs/2401.15054} {arXiv:2401.15054 [astro-ph.CO]}
  \BibitemShut {NoStop}%
\bibitem [{\citenamefont {{Zhao}}\ \emph {et~al.}(2020)\citenamefont {{Zhao}},
  \citenamefont {{Li}}, \citenamefont {{Qi}}, \citenamefont {{Gao}},
  \citenamefont {{Zhang}},\ and\ \citenamefont
  {{Zhang}}}]{2020ApJ...903...83Z}%
  \BibitemOpen
  \bibfield  {author} {\bibinfo {author} {\bibfnamefont {Z.-W.}\ \bibnamefont
  {{Zhao}}},  \emph {et~al.},\ }\href {\doibase 10.3847/1538-4357/abb8ce}
  {\bibfield  {journal} {\bibinfo  {journal} {\apj}\ }\textbf {\bibinfo
  {volume} {903}},\ \bibinfo {eid} {83} (\bibinfo {year} {2020})},\ \Eprint
  {http://arxiv.org/abs/2006.01450} {arXiv:2006.01450 [astro-ph.CO]}
  \BibitemShut {NoStop}%
\bibitem [{\citenamefont {{Shirasaki}}\ \emph {et~al.}(2022)\citenamefont
  {{Shirasaki}}, \citenamefont {{Takahashi}}, \citenamefont {{Osato}},\ and\
  \citenamefont {{Ioka}}}]{2022MNRAS.512.1730S}%
  \BibitemOpen
  \bibfield  {author} {\bibinfo {author} {\bibfnamefont {M.}~\bibnamefont
  {{Shirasaki}}}, \bibinfo {author} {\bibfnamefont {R.}~\bibnamefont
  {{Takahashi}}}, \bibinfo {author} {\bibfnamefont {K.}~\bibnamefont
  {{Osato}}}, \ and\ \bibinfo {author} {\bibfnamefont {K.}~\bibnamefont
  {{Ioka}}},\ }\href {\doibase 10.1093/mnras/stac490} {\bibfield  {journal}
  {\bibinfo  {journal} {\mnras}\ }\textbf {\bibinfo {volume} {512}},\ \bibinfo
  {pages} {1730} (\bibinfo {year} {2022})},\ \Eprint
  {http://arxiv.org/abs/2108.12205} {arXiv:2108.12205 [astro-ph.CO]}
  \BibitemShut {NoStop}%
\bibitem [{\citenamefont {{Takahashi}}\ \emph {et~al.}(2026)\citenamefont
  {{Takahashi}}, \citenamefont {{Ioka}}, \citenamefont {{Shirasaki}},\ and\
  \citenamefont {{Osato}}}]{2026PASJ...78.1829T}%
  \BibitemOpen
  \bibfield  {author} {\bibinfo {author} {\bibfnamefont {R.}~\bibnamefont
  {{Takahashi}}}, \bibinfo {author} {\bibfnamefont {K.}~\bibnamefont {{Ioka}}},
  \bibinfo {author} {\bibfnamefont {M.}~\bibnamefont {{Shirasaki}}}, \ and\
  \bibinfo {author} {\bibfnamefont {K.}~\bibnamefont {{Osato}}},\ }\href
  {\doibase 10.1093/pasj/psag105} {\bibfield  {journal} {\bibinfo  {journal}
  {\pasj}\ }\textbf {\bibinfo {volume} {78}},\ \bibinfo {pages} {1829}
  (\bibinfo {year} {2026})},\ \Eprint {http://arxiv.org/abs/2511.02155}
  {arXiv:2511.02155} \BibitemShut {NoStop}%
\bibitem [{\citenamefont {{Ezquiaga}}\ and\ \citenamefont
  {{Holz}}(2022)}]{2022PhRvL.129f1102E}%
  \BibitemOpen
  \bibfield  {author} {\bibinfo {author} {\bibfnamefont {J.~M.}\ \bibnamefont
  {{Ezquiaga}}}\ and\ \bibinfo {author} {\bibfnamefont {D.~E.}\ \bibnamefont
  {{Holz}}},\ }\href {\doibase 10.1103/PhysRevLett.129.061102} {\bibfield
  {journal} {\bibinfo  {journal} {\prl}\ }\textbf {\bibinfo {volume} {129}},\
  \bibinfo {eid} {061102} (\bibinfo {year} {2022})},\ \Eprint
  {http://arxiv.org/abs/2202.08240} {arXiv:2202.08240 [astro-ph.CO]}
  \BibitemShut {NoStop}%
\bibitem [{\citenamefont {{The LIGO Scientific Collaboration}}\ \emph
  {et~al.}(2026)\citenamefont {{The LIGO Scientific Collaboration}},
  \citenamefont {{the Virgo Collaboration}},\ and\ \citenamefont {{the KAGRA
  Collaboration}}}]{2026arXiv260527227T}%
  \BibitemOpen
  \bibfield  {author} {\bibinfo {author} {\bibnamefont {{The LIGO Scientific
  Collaboration}}}, \bibinfo {author} {\bibnamefont {{the Virgo
  Collaboration}}}, \ and\ \bibinfo {author} {\bibnamefont {{the KAGRA
  Collaboration}}},\ }\href {\doibase 10.48550/arXiv.2605.27227} {\bibfield
  {journal} {\bibinfo  {journal} {arXiv e-prints}\ } (\bibinfo {year}
  {2026})},\ \Eprint {http://arxiv.org/abs/2605.27227} {arXiv:2605.27227
  [astro-ph.CO]} \BibitemShut {NoStop}%
\bibitem [{\citenamefont {{Macquart}}\ and\ \citenamefont
  {{Ekers}}(2018)}]{2018MNRAS.480.4211M}%
  \BibitemOpen
  \bibfield  {author} {\bibinfo {author} {\bibfnamefont {J.-P.}\ \bibnamefont
  {{Macquart}}}\ and\ \bibinfo {author} {\bibfnamefont {R.}~\bibnamefont
  {{Ekers}}},\ }\href {\doibase 10.1093/mnras/sty2083} {\bibfield  {journal}
  {\bibinfo  {journal} {\mnras}\ }\textbf {\bibinfo {volume} {480}},\ \bibinfo
  {pages} {4211} (\bibinfo {year} {2018})},\ \Eprint
  {http://arxiv.org/abs/1808.00908} {arXiv:1808.00908 [astro-ph.HE]}
  \BibitemShut {NoStop}%
\bibitem [{\citenamefont {{Luo}}\ \emph {et~al.}(2018)\citenamefont {{Luo}},
  \citenamefont {{Lee}}, \citenamefont {{Lorimer}},\ and\ \citenamefont
  {{Zhang}}}]{2018MNRAS.481.2320L}%
  \BibitemOpen
  \bibfield  {author} {\bibinfo {author} {\bibfnamefont {R.}~\bibnamefont
  {{Luo}}}, \bibinfo {author} {\bibfnamefont {K.}~\bibnamefont {{Lee}}},
  \bibinfo {author} {\bibfnamefont {D.~R.}\ \bibnamefont {{Lorimer}}}, \ and\
  \bibinfo {author} {\bibfnamefont {B.}~\bibnamefont {{Zhang}}},\ }\href
  {\doibase 10.1093/mnras/sty2364} {\bibfield  {journal} {\bibinfo  {journal}
  {\mnras}\ }\textbf {\bibinfo {volume} {481}},\ \bibinfo {pages} {2320}
  (\bibinfo {year} {2018})},\ \Eprint {http://arxiv.org/abs/1808.09929}
  {arXiv:1808.09929 [astro-ph.HE]} \BibitemShut {NoStop}%
\bibitem [{\citenamefont {{Lu}}\ and\ \citenamefont
  {{Piro}}(2019)}]{2019ApJ...883...40L}%
  \BibitemOpen
  \bibfield  {author} {\bibinfo {author} {\bibfnamefont {W.}~\bibnamefont
  {{Lu}}}\ and\ \bibinfo {author} {\bibfnamefont {A.~L.}\ \bibnamefont
  {{Piro}}},\ }\href {\doibase 10.3847/1538-4357/ab3796} {\bibfield  {journal}
  {\bibinfo  {journal} {\apj}\ }\textbf {\bibinfo {volume} {883}},\ \bibinfo
  {eid} {40} (\bibinfo {year} {2019})},\ \Eprint
  {http://arxiv.org/abs/1903.00014} {arXiv:1903.00014 [astro-ph.HE]}
  \BibitemShut {NoStop}%
\bibitem [{\citenamefont {{Lu}}\ \emph {et~al.}(2020)\citenamefont {{Lu}},
  \citenamefont {{Piro}},\ and\ \citenamefont
  {{Waxman}}}]{2020MNRAS.498.1973L}%
  \BibitemOpen
  \bibfield  {author} {\bibinfo {author} {\bibfnamefont {W.}~\bibnamefont
  {{Lu}}}, \bibinfo {author} {\bibfnamefont {A.~L.}\ \bibnamefont {{Piro}}}, \
  and\ \bibinfo {author} {\bibfnamefont {E.}~\bibnamefont {{Waxman}}},\ }\href
  {\doibase 10.1093/mnras/staa2397} {\bibfield  {journal} {\bibinfo  {journal}
  {\mnras}\ }\textbf {\bibinfo {volume} {498}},\ \bibinfo {pages} {1973}
  (\bibinfo {year} {2020})},\ \Eprint {http://arxiv.org/abs/2003.12581}
  {arXiv:2003.12581 [astro-ph.HE]} \BibitemShut {NoStop}%
\bibitem [{\citenamefont {{Luo}}\ \emph {et~al.}(2020)\citenamefont {{Luo}},
  \citenamefont {{Men}}, \citenamefont {{Lee}}, \citenamefont {{Wang}},
  \citenamefont {{Lorimer}},\ and\ \citenamefont
  {{Zhang}}}]{2020MNRAS.494..665L}%
  \BibitemOpen
  \bibfield  {author} {\bibinfo {author} {\bibfnamefont {R.}~\bibnamefont
  {{Luo}}},  \emph {et~al.},\ }\href {\doibase 10.1093/mnras/staa704}
  {\bibfield  {journal} {\bibinfo  {journal} {\mnras}\ }\textbf {\bibinfo
  {volume} {494}},\ \bibinfo {pages} {665} (\bibinfo {year} {2020})},\ \Eprint
  {http://arxiv.org/abs/2003.04848} {arXiv:2003.04848 [astro-ph.HE]}
  \BibitemShut {NoStop}%
\bibitem [{\citenamefont {{Zhang}}\ \emph {et~al.}(2021)\citenamefont
  {{Zhang}}, \citenamefont {{Zhang}}, \citenamefont {{Li}},\ and\ \citenamefont
  {{Lorimer}}}]{2021MNRAS.501..157Z}%
  \BibitemOpen
  \bibfield  {author} {\bibinfo {author} {\bibfnamefont {R.~C.}\ \bibnamefont
  {{Zhang}}}, \bibinfo {author} {\bibfnamefont {B.}~\bibnamefont {{Zhang}}},
  \bibinfo {author} {\bibfnamefont {Y.}~\bibnamefont {{Li}}}, \ and\ \bibinfo
  {author} {\bibfnamefont {D.~R.}\ \bibnamefont {{Lorimer}}},\ }\href {\doibase
  10.1093/mnras/staa3537} {\bibfield  {journal} {\bibinfo  {journal} {\mnras}\
  }\textbf {\bibinfo {volume} {501}},\ \bibinfo {pages} {157} (\bibinfo {year}
  {2021})},\ \Eprint {http://arxiv.org/abs/2011.06151} {arXiv:2011.06151
  [astro-ph.HE]} \BibitemShut {NoStop}%
\bibitem [{\citenamefont {{James}}\ \emph
  {et~al.}(2022{\natexlab{b}})\citenamefont {{James}}, \citenamefont
  {{Prochaska}}, \citenamefont {{Macquart}}, \citenamefont {{North-Hickey}},
  \citenamefont {{Bannister}},\ and\ \citenamefont
  {{Dunning}}}]{2022MNRAS.510L..18J}%
  \BibitemOpen
  \bibfield  {author} {\bibinfo {author} {\bibfnamefont {C.~W.}\ \bibnamefont
  {{James}}},  \emph {et~al.},\ }\href {\doibase 10.1093/mnrasl/slab117}
  {\bibfield  {journal} {\bibinfo  {journal} {\mnras}\ }\textbf {\bibinfo
  {volume} {510}},\ \bibinfo {pages} {L18} (\bibinfo {year}
  {2022}{\natexlab{b}})},\ \Eprint {http://arxiv.org/abs/2101.07998}
  {arXiv:2101.07998 [astro-ph.HE]} \BibitemShut {NoStop}%
\bibitem [{\citenamefont {{James}}\ \emph
  {et~al.}(2022{\natexlab{c}})\citenamefont {{James}}, \citenamefont
  {{Prochaska}}, \citenamefont {{Macquart}}, \citenamefont {{North-Hickey}},
  \citenamefont {{Bannister}},\ and\ \citenamefont
  {{Dunning}}}]{2022MNRAS.509.4775J}%
  \BibitemOpen
  \bibfield  {author} {\bibinfo {author} {\bibfnamefont {C.~W.}\ \bibnamefont
  {{James}}},  \emph {et~al.},\ }\href {\doibase 10.1093/mnras/stab3051}
  {\bibfield  {journal} {\bibinfo  {journal} {\mnras}\ }\textbf {\bibinfo
  {volume} {509}},\ \bibinfo {pages} {4775} (\bibinfo {year}
  {2022}{\natexlab{c}})},\ \Eprint {http://arxiv.org/abs/2101.08005}
  {arXiv:2101.08005 [astro-ph.HE]} \BibitemShut {NoStop}%
\bibitem [{\citenamefont {{Hashimoto}}\ \emph {et~al.}(2022)\citenamefont
  {{Hashimoto}}, \citenamefont {{Goto}}, \citenamefont {{Chen}}, \citenamefont
  {{Ho}}, \citenamefont {{Hsiao}}, \citenamefont {{Wong}}, \citenamefont
  {{On}}, \citenamefont {{Kim}}, \citenamefont {{Kilerci-Eser}}, \citenamefont
  {{Huang}}, \citenamefont {{Santos}},\ and\ \citenamefont
  {{Yamasaki}}}]{2022MNRAS.511.1961H}%
  \BibitemOpen
  \bibfield  {author} {\bibinfo {author} {\bibfnamefont {T.}~\bibnamefont
  {{Hashimoto}}},  \emph {et~al.},\ }\href {\doibase 10.1093/mnras/stac065}
  {\bibfield  {journal} {\bibinfo  {journal} {\mnras}\ }\textbf {\bibinfo
  {volume} {511}},\ \bibinfo {pages} {1961} (\bibinfo {year} {2022})},\ \Eprint
  {http://arxiv.org/abs/2201.03574} {arXiv:2201.03574 [astro-ph.HE]}
  \BibitemShut {NoStop}%
\bibitem [{\citenamefont {{Bhattacharyya}}\ \emph {et~al.}(2023)\citenamefont
  {{Bhattacharyya}}, \citenamefont {{Bharadwaj}}, \citenamefont {{Tiwari}},\
  and\ \citenamefont {{Majumdar}}}]{2023MNRAS.522.3349B}%
  \BibitemOpen
  \bibfield  {author} {\bibinfo {author} {\bibfnamefont {S.}~\bibnamefont
  {{Bhattacharyya}}}, \bibinfo {author} {\bibfnamefont {S.}~\bibnamefont
  {{Bharadwaj}}}, \bibinfo {author} {\bibfnamefont {H.}~\bibnamefont
  {{Tiwari}}}, \ and\ \bibinfo {author} {\bibfnamefont {S.}~\bibnamefont
  {{Majumdar}}},\ }\href {\doibase 10.1093/mnras/stad458} {\bibfield  {journal}
  {\bibinfo  {journal} {\mnras}\ }\textbf {\bibinfo {volume} {522}},\ \bibinfo
  {pages} {3349} (\bibinfo {year} {2023})},\ \Eprint
  {http://arxiv.org/abs/2209.12961} {arXiv:2209.12961 [astro-ph.HE]}
  \BibitemShut {NoStop}%
\bibitem [{\citenamefont {{Shin}}\ \emph {et~al.}(2023)\citenamefont {{Shin}},
  \citenamefont {{Masui}}, \citenamefont {{Bhardwaj}}, \citenamefont
  {{Cassanelli}}, \citenamefont {{Chawla}}, \citenamefont {{Dobbs}},
  \citenamefont {{Dong}}, \citenamefont {{Fonseca}}, \citenamefont
  {{Gaensler}}, \citenamefont {{Herrera-Mart{\'\i}n}}, \citenamefont
  {{Kaczmarek}}, \citenamefont {{Kaspi}}, \citenamefont {{Leung}},
  \citenamefont {{Merryfield}}, \citenamefont {{Michilli}}, \citenamefont
  {{M{\"u}nchmeyer}}, \citenamefont {{Pearlman}}, \citenamefont
  {{Rafiei-Ravandi}}, \citenamefont {{Smith}}, \citenamefont {{Stairs}},\ and\
  \citenamefont {{Tendulkar}}}]{2023ApJ...944..105S}%
  \BibitemOpen
  \bibfield  {author} {\bibinfo {author} {\bibfnamefont {K.}~\bibnamefont
  {{Shin}}},  \emph {et~al.},\ }\href {\doibase 10.3847/1538-4357/acaf06}
  {\bibfield  {journal} {\bibinfo  {journal} {\apj}\ }\textbf {\bibinfo
  {volume} {944}},\ \bibinfo {eid} {105} (\bibinfo {year} {2023})},\ \Eprint
  {http://arxiv.org/abs/2207.14316} {arXiv:2207.14316 [astro-ph.HE]}
  \BibitemShut {NoStop}%
\bibitem [{\citenamefont {{Hoffmann}}\ \emph {et~al.}(2025)\citenamefont
  {{Hoffmann}}, \citenamefont {{James}}, \citenamefont {{Glowacki}},
  \citenamefont {{Prochaska}}, \citenamefont {{Gordon}}, \citenamefont
  {{Deller}}, \citenamefont {{Shannon}},\ and\ \citenamefont
  {{Ryder}}}]{2025PASA...42...17H}%
  \BibitemOpen
  \bibfield  {author} {\bibinfo {author} {\bibfnamefont {J.~L.}\ \bibnamefont
  {{Hoffmann}}},  \emph {et~al.},\ }\href {\doibase 10.1017/pasa.2024.127}
  {\bibfield  {journal} {\bibinfo  {journal} {\pasa}\ }\textbf {\bibinfo
  {volume} {42}},\ \bibinfo {eid} {e017} (\bibinfo {year} {2025})},\ \Eprint
  {http://arxiv.org/abs/2408.04878} {arXiv:2408.04878 [astro-ph.CO]}
  \BibitemShut {NoStop}%
\bibitem [{\citenamefont {{Lei}}\ \emph {et~al.}(2025)\citenamefont {{Lei}},
  \citenamefont {{Wang}},\ and\ \citenamefont {{Deng}}}]{2025ApJ...990..175L}%
  \BibitemOpen
  \bibfield  {author} {\bibinfo {author} {\bibfnamefont {Q.-Z.}\ \bibnamefont
  {{Lei}}}, \bibinfo {author} {\bibfnamefont {X.-Z.}\ \bibnamefont {{Wang}}}, \
  and\ \bibinfo {author} {\bibfnamefont {C.-M.}\ \bibnamefont {{Deng}}},\
  }\href {\doibase 10.3847/1538-4357/adf646} {\bibfield  {journal} {\bibinfo
  {journal} {\apj}\ }\textbf {\bibinfo {volume} {990}},\ \bibinfo {eid} {175}
  (\bibinfo {year} {2025})},\ \Eprint {http://arxiv.org/abs/2507.23122}
  {arXiv:2507.23122 [astro-ph.HE]} \BibitemShut {NoStop}%
\bibitem [{\citenamefont {{Arcus}}\ \emph {et~al.}(2025)\citenamefont
  {{Arcus}}, \citenamefont {{James}}, \citenamefont {{Ekers}}, \citenamefont
  {{Macquart}}, \citenamefont {{Sadler}}, \citenamefont {{Wayth}},
  \citenamefont {{Bannister}}, \citenamefont {{Deller}}, \citenamefont
  {{Flynn}}, \citenamefont {{Glowacki}}, \citenamefont {{Gordon}},
  \citenamefont {{Marnoch}}, \citenamefont {{Ryder}},\ and\ \citenamefont
  {{Shannon}}}]{2025PASA...42....3A}%
  \BibitemOpen
  \bibfield  {author} {\bibinfo {author} {\bibfnamefont {W.~R.}\ \bibnamefont
  {{Arcus}}},  \emph {et~al.},\ }\href {\doibase 10.1017/pasa.2024.114}
  {\bibfield  {journal} {\bibinfo  {journal} {\pasa}\ }\textbf {\bibinfo
  {volume} {42}},\ \bibinfo {eid} {e003} (\bibinfo {year} {2025})},\ \Eprint
  {http://arxiv.org/abs/2408.09351} {arXiv:2408.09351 [astro-ph.HE]}
  \BibitemShut {NoStop}%
\bibitem [{\citenamefont {{Bhardwaj}}\ \emph {et~al.}(2025)\citenamefont
  {{Bhardwaj}}, \citenamefont {{Kaspi}}, \citenamefont {{Masui}}, \citenamefont
  {{Gaensler}}, \citenamefont {{Ibik}},\ and\ \citenamefont
  {{Sammons}}}]{2025ApJ...989..130B}%
  \BibitemOpen
  \bibfield  {author} {\bibinfo {author} {\bibfnamefont {M.}~\bibnamefont
  {{Bhardwaj}}},  \emph {et~al.},\ }\href {\doibase 10.3847/1538-4357/aded17}
  {\bibfield  {journal} {\bibinfo  {journal} {\apj}\ }\textbf {\bibinfo
  {volume} {989}},\ \bibinfo {eid} {130} (\bibinfo {year} {2025})},\ \Eprint
  {http://arxiv.org/abs/2506.21753} {arXiv:2506.21753 [astro-ph.HE]}
  \BibitemShut {NoStop}%
\bibitem [{\citenamefont {{Ma}}\ \emph {et~al.}(2025)\citenamefont {{Ma}},
  \citenamefont {{Gao}}, \citenamefont {{Li}}, \citenamefont {{Yao}},\ and\
  \citenamefont {{Wang}}}]{2025arXiv250413705M}%
  \BibitemOpen
  \bibfield  {author} {\bibinfo {author} {\bibfnamefont {W.}~\bibnamefont
  {{Ma}}}, \bibinfo {author} {\bibfnamefont {Z.}~\bibnamefont {{Gao}}},
  \bibinfo {author} {\bibfnamefont {B.}~\bibnamefont {{Li}}}, \bibinfo {author}
  {\bibfnamefont {J.}~\bibnamefont {{Yao}}}, \ and\ \bibinfo {author}
  {\bibfnamefont {F.}~\bibnamefont {{Wang}}},\ }\href {\doibase
  10.48550/arXiv.2504.13705} {\bibfield  {journal} {\bibinfo  {journal} {arXiv
  e-prints}\ } (\bibinfo {year} {2025})},\ \Eprint
  {http://arxiv.org/abs/2504.13705} {arXiv:2504.13705 [astro-ph.HE]}
  \BibitemShut {NoStop}%
\bibitem [{\citenamefont {{Gupta}}\ \emph {et~al.}(2025)\citenamefont
  {{Gupta}}, \citenamefont {{Beniamini}}, \citenamefont {{Kumar}},\ and\
  \citenamefont {{Finkelstein}}}]{2025ApJ...986..100G}%
  \BibitemOpen
  \bibfield  {author} {\bibinfo {author} {\bibfnamefont {O.}~\bibnamefont
  {{Gupta}}}, \bibinfo {author} {\bibfnamefont {P.}~\bibnamefont
  {{Beniamini}}}, \bibinfo {author} {\bibfnamefont {P.}~\bibnamefont
  {{Kumar}}}, \ and\ \bibinfo {author} {\bibfnamefont {S.~L.}\ \bibnamefont
  {{Finkelstein}}},\ }\href {\doibase 10.3847/1538-4357/add14c} {\bibfield
  {journal} {\bibinfo  {journal} {\apj}\ }\textbf {\bibinfo {volume} {986}},\
  \bibinfo {eid} {100} (\bibinfo {year} {2025})},\ \Eprint
  {http://arxiv.org/abs/2501.09810} {arXiv:2501.09810 [astro-ph.HE]}
  \BibitemShut {NoStop}%
\bibitem [{\citenamefont {{Jia}}\ \emph {et~al.}(2026)\citenamefont {{Jia}},
  \citenamefont {{Gao}}, \citenamefont {{Chen}}, \citenamefont {{Wu}},
  \citenamefont {{Yi}},\ and\ \citenamefont {{Wang}}}]{2026ApJ..1003..179J}%
  \BibitemOpen
  \bibfield  {author} {\bibinfo {author} {\bibfnamefont {X.~D.}\ \bibnamefont
  {{Jia}}},  \emph {et~al.},\ }\href {\doibase 10.3847/1538-4357/ae665c}
  {\bibfield  {journal} {\bibinfo  {journal} {\apj}\ }\textbf {\bibinfo
  {volume} {1003}},\ \bibinfo {eid} {179} (\bibinfo {year} {2026})},\ \Eprint
  {http://arxiv.org/abs/2604.26574} {arXiv:2604.26574 [astro-ph.HE]}
  \BibitemShut {NoStop}%
\bibitem [{\citenamefont {{Nurmamat}}\ \emph {et~al.}(2026)\citenamefont
  {{Nurmamat}}, \citenamefont {{Huang}}, \citenamefont {{Dong}}, \citenamefont
  {{Hu}}, \citenamefont {{Amat}}, \citenamefont {{Zou}}, \citenamefont
  {{Kurban}}, \citenamefont {{Geng}},\ and\ \citenamefont
  {{Deng}}}]{2026MNRAS.545f2148N}%
  \BibitemOpen
  \bibfield  {author} {\bibinfo {author} {\bibfnamefont {N.}~\bibnamefont
  {{Nurmamat}}},  \emph {et~al.},\ }\href {\doibase 10.1093/mnras/staf2148}
  {\bibfield  {journal} {\bibinfo  {journal} {\mnras}\ }\textbf {\bibinfo
  {volume} {545}},\ \bibinfo {eid} {staf2148} (\bibinfo {year} {2026})},\
  \Eprint {http://arxiv.org/abs/2512.02588} {arXiv:2512.02588 [astro-ph.HE]}
  \BibitemShut {NoStop}%
\bibitem [{\citenamefont {{Sang}}\ and\ \citenamefont
  {{Lin}}(2026)}]{2026arXiv260925810S}%
  \BibitemOpen
  \bibfield  {author} {\bibinfo {author} {\bibfnamefont {Y.}~\bibnamefont
  {{Sang}}}\ and\ \bibinfo {author} {\bibfnamefont {H.-N.}\ \bibnamefont
  {{Lin}}},\ }\href {\doibase 10.48550/arXiv.2609.25810} {\bibfield  {journal}
  {\bibinfo  {journal} {arXiv e-prints}\ } (\bibinfo {year} {2026})},\ \Eprint
  {http://arxiv.org/abs/2609.25810} {arXiv:2609.25810 [astro-ph.HE]}
  \BibitemShut {NoStop}%
\bibitem [{\citenamefont {{Dong}}\ \emph {et~al.}(2026)\citenamefont {{Dong}},
  \citenamefont {{Pan}}, \citenamefont {{Huang}}, \citenamefont {{Zhang}},
  \citenamefont {{Gao}}, \citenamefont {{Geng}}, \citenamefont {{Wu}},
  \citenamefont {{Cui}}, \citenamefont {{Li}}, \citenamefont {{Zhang}},\ and\
  \citenamefont {et~al.}}]{2026arXiv260902037D}%
  \BibitemOpen
  \bibfield  {author} {\bibinfo {author} {\bibfnamefont {X.-F.}\ \bibnamefont
  {{Dong}}},  \emph {et~al.},\ }\href {\doibase 10.48550/arXiv.2609.02037}
  {\bibfield  {journal} {\bibinfo  {journal} {arXiv e-prints}\ } (\bibinfo
  {year} {2026})},\ \Eprint {http://arxiv.org/abs/2609.02037} {arXiv:2609.02037
  [astro-ph.HE]} \BibitemShut {NoStop}%
\bibitem [{\citenamefont {{Jain}}\ \emph {et~al.}(2026)\citenamefont {{Jain}},
  \citenamefont {{Shin}}, \citenamefont {{Sammons}}, \citenamefont
  {{McGregor}}, \citenamefont {{Kaspi}}, \citenamefont {{Masui}}, \citenamefont
  {{Curtin}}, \citenamefont {{Dobbs}}, \citenamefont {{Gaensler}},
  \citenamefont {{Hessels}},\ and\ \citenamefont
  {et~al.}}]{2026arXiv261128334J}%
  \BibitemOpen
  \bibfield  {author} {\bibinfo {author} {\bibfnamefont {N.}~\bibnamefont
  {{Jain}}},  \emph {et~al.},\ }\href@noop {} {\bibfield  {journal} {\bibinfo
  {journal} {arXiv e-prints}\ } (\bibinfo {year} {2026})},\ \Eprint
  {http://arxiv.org/abs/2611.28334} {arXiv:2611.28334 [astro-ph.HE]}
  \BibitemShut {NoStop}%
\bibitem [{\citenamefont {{Hoffmann}}\ \emph {et~al.}(2026)\citenamefont
  {{Hoffmann}}, \citenamefont {{James}}, \citenamefont {{Prochaska}},
  \citenamefont {{Pastor-Marazuela}}, \citenamefont {{Sharma}},\ and\
  \citenamefont {{Connor}}}]{2026arXiv260927282H}%
  \BibitemOpen
  \bibfield  {author} {\bibinfo {author} {\bibfnamefont {J.~L.}\ \bibnamefont
  {{Hoffmann}}},  \emph {et~al.},\ }\href {\doibase 10.48550/arXiv.2609.27282}
  {\bibfield  {journal} {\bibinfo  {journal} {arXiv e-prints}\ } (\bibinfo
  {year} {2026})},\ \Eprint {http://arxiv.org/abs/2609.27282} {arXiv:2609.27282
  [astro-ph.HE]} \BibitemShut {NoStop}%
\bibitem [{\citenamefont {{Shah}}\ \emph {et~al.}(2026)\citenamefont {{Shah}},
  \citenamefont {{Hessels}}, \citenamefont {{Kaspi}}, \citenamefont {{Masui}},
  \citenamefont {{Sammons}}, \citenamefont {{Amouyal}}, \citenamefont {{Brar}},
  \citenamefont {{Chatterjee}}, \citenamefont {{Curtin}}, \citenamefont
  {{Didehbani}},\ and\ \citenamefont {et~al.}}]{2026ApJ..1009..155S}%
  \BibitemOpen
  \bibfield  {author} {\bibinfo {author} {\bibfnamefont {V.}~\bibnamefont
  {{Shah}}},  \emph {et~al.},\ }\href {\doibase 10.3847/1538-4357/ae9a96}
  {\bibfield  {journal} {\bibinfo  {journal} {\apj}\ }\textbf {\bibinfo
  {volume} {1009}},\ \bibinfo {eid} {155} (\bibinfo {year} {2026})},\ \Eprint
  {http://arxiv.org/abs/2602.19335} {arXiv:2602.19335 [astro-ph.HE]}
  \BibitemShut {NoStop}%
\bibitem [{\citenamefont {{Chime/Frb Collaboration}}\ \emph
  {et~al.}(2026)\citenamefont {{Chime/Frb Collaboration}}, \citenamefont
  {{Abbott}}, \citenamefont {{Andersen}}, \citenamefont {{Andrew}},
  \citenamefont {{Bandura}}, \citenamefont {{Bhardwaj}}, \citenamefont
  {{Bhusare}}, \citenamefont {{Brar}}, \citenamefont {{Cassanelli}},
  \citenamefont {{Chatterjee}}, \citenamefont {{Cliche}}, \citenamefont
  {{Cook}}, \citenamefont {{Curtin}}, \citenamefont {{Dobbs}}, \citenamefont
  {{Dong}}, \citenamefont {{Eadie}}, \citenamefont {{Eftekhari}}, \citenamefont
  {{Fonseca}}, \citenamefont {{Gaensler}}, \citenamefont {{Good}},
  \citenamefont {{Halpern}}, \citenamefont {{Hessels}}, \citenamefont {{Ibik}},
  \citenamefont {{Jain}}, \citenamefont {{Joseph}}, \citenamefont {{Kader}},
  \citenamefont {{Kaspi}}, \citenamefont {{Khan}}, \citenamefont {{Kharel}},
  \citenamefont {{Kumar}}, \citenamefont {{Landecker}}, \citenamefont {{Lang}},
  \citenamefont {{Lanman}}, \citenamefont {{L'Argent}}, \citenamefont
  {{Lazda}}, \citenamefont {{Leung}}, \citenamefont {{Li}}, \citenamefont
  {{Lintott}}, \citenamefont {{Main}}, \citenamefont {{Masui}}, \citenamefont
  {{Mate}}, \citenamefont {{McGregor}}, \citenamefont {{McKinven}},
  \citenamefont {{Mena-Parra}}, \citenamefont {{Meyers}}, \citenamefont
  {{Michilli}}, \citenamefont {{Ng}}, \citenamefont {{Ng}}, \citenamefont
  {{Nimmo}}, \citenamefont {{Noble}}, \citenamefont {{Pandhi}}, \citenamefont
  {{Patil}}, \citenamefont {{Pearlman}}, \citenamefont {{Pen}}, \citenamefont
  {{Pleunis}}, \citenamefont {{Prochaska}}, \citenamefont {{Rafiei-Ravandi}},
  \citenamefont {{Ransom}}, \citenamefont {{Renard}}, \citenamefont
  {{Sammons}}, \citenamefont {{Sand}}, \citenamefont {{Scholz}}, \citenamefont
  {{Shah}}, \citenamefont {{Shin}}, \citenamefont {{Siegel}}, \citenamefont
  {{Sirota}}, \citenamefont {{Smith}}, \citenamefont {{Stairs}}, \citenamefont
  {{Stenning}}, \citenamefont {{Tendulkar}}, \citenamefont {{Vanderlinde}},
  \citenamefont {{Walmsley}}, \citenamefont {{Wang}},\ and\ \citenamefont
  {{Wulf}}}]{2026ApJS..283...34C}%
  \BibitemOpen
  \bibfield  {author} {\bibinfo {author} {\bibnamefont {{Chime/Frb
  Collaboration}}},  \emph {et~al.},\ }\href {\doibase
  10.3847/1538-4365/ae3828} {\bibfield  {journal} {\bibinfo  {journal} {\apjs}\
  }\textbf {\bibinfo {volume} {283}},\ \bibinfo {eid} {34} (\bibinfo {year}
  {2026})},\ \Eprint {http://arxiv.org/abs/2601.09399} {arXiv:2601.09399
  [astro-ph.HE]} \BibitemShut {NoStop}%
\bibitem [{\citenamefont {{Meiksin}}(2009)}]{2009RvMP...81.1405M}%
  \BibitemOpen
  \bibfield  {author} {\bibinfo {author} {\bibfnamefont {A.~A.}\ \bibnamefont
  {{Meiksin}}},\ }\href {\doibase 10.1103/RevModPhys.81.1405} {\bibfield
  {journal} {\bibinfo  {journal} {Reviews of Modern Physics}\ }\textbf
  {\bibinfo {volume} {81}},\ \bibinfo {pages} {1405} (\bibinfo {year}
  {2009})},\ \Eprint {http://arxiv.org/abs/0711.3358} {arXiv:0711.3358
  [astro-ph]} \BibitemShut {NoStop}%
\bibitem [{\citenamefont {{Becker}}\ \emph {et~al.}(2011)\citenamefont
  {{Becker}}, \citenamefont {{Bolton}}, \citenamefont {{Haehnelt}},\ and\
  \citenamefont {{Sargent}}}]{2011MNRAS.410.1096B}%
  \BibitemOpen
  \bibfield  {author} {\bibinfo {author} {\bibfnamefont {G.~D.}\ \bibnamefont
  {{Becker}}}, \bibinfo {author} {\bibfnamefont {J.~S.}\ \bibnamefont
  {{Bolton}}}, \bibinfo {author} {\bibfnamefont {M.~G.}\ \bibnamefont
  {{Haehnelt}}}, \ and\ \bibinfo {author} {\bibfnamefont {W.~L.~W.}\
  \bibnamefont {{Sargent}}},\ }\href {\doibase
  10.1111/j.1365-2966.2010.17507.x} {\bibfield  {journal} {\bibinfo  {journal}
  {\mnras}\ }\textbf {\bibinfo {volume} {410}},\ \bibinfo {pages} {1096}
  (\bibinfo {year} {2011})},\ \Eprint {http://arxiv.org/abs/1008.2622}
  {arXiv:1008.2622 [astro-ph.CO]} \BibitemShut {NoStop}%
\bibitem [{\citenamefont {{Schechter}}(1976)}]{1976ApJ...203..297S}%
  \BibitemOpen
  \bibfield  {author} {\bibinfo {author} {\bibfnamefont {P.}~\bibnamefont
  {{Schechter}}},\ }\href {\doibase 10.1086/154079} {\bibfield  {journal}
  {\bibinfo  {journal} {\apj}\ }\textbf {\bibinfo {volume} {203}},\ \bibinfo
  {pages} {297} (\bibinfo {year} {1976})}\BibitemShut {NoStop}%
\bibitem [{\citenamefont {{Madau}}\ and\ \citenamefont
  {{Dickinson}}(2014)}]{2014ARA&A..52..415M}%
  \BibitemOpen
  \bibfield  {author} {\bibinfo {author} {\bibfnamefont {P.}~\bibnamefont
  {{Madau}}}\ and\ \bibinfo {author} {\bibfnamefont {M.}~\bibnamefont
  {{Dickinson}}},\ }\href {\doibase 10.1146/annurev-astro-081811-125615}
  {\bibfield  {journal} {\bibinfo  {journal} {\araa}\ }\textbf {\bibinfo
  {volume} {52}},\ \bibinfo {pages} {415} (\bibinfo {year} {2014})},\ \Eprint
  {http://arxiv.org/abs/1403.0007} {arXiv:1403.0007 [astro-ph.CO]} \BibitemShut
  {NoStop}%
\bibitem [{\citenamefont {{Zhang}}\ and\ \citenamefont
  {{Zhang}}(2026)}]{2026arXiv260704792Z}%
  \BibitemOpen
  \bibfield  {author} {\bibinfo {author} {\bibfnamefont {Z.-L.}\ \bibnamefont
  {{Zhang}}}\ and\ \bibinfo {author} {\bibfnamefont {B.}~\bibnamefont
  {{Zhang}}},\ }\href {\doibase 10.48550/arXiv.2607.04792} {\bibfield
  {journal} {\bibinfo  {journal} {arXiv e-prints}\ } (\bibinfo {year}
  {2026})},\ \Eprint {http://arxiv.org/abs/2607.04792} {arXiv:2607.04792
  [astro-ph.HE]} \BibitemShut {NoStop}%
\bibitem [{\citenamefont {{Wang}}\ \emph
  {et~al.}(2026{\natexlab{d}})\citenamefont {{Wang}}, \citenamefont {{Li}},\
  and\ \citenamefont {{Fan}}}]{2026arXiv260709109W}%
  \BibitemOpen
  \bibfield  {author} {\bibinfo {author} {\bibfnamefont {Y.-Y.}\ \bibnamefont
  {{Wang}}}, \bibinfo {author} {\bibfnamefont {Y.-J.}\ \bibnamefont {{Li}}}, \
  and\ \bibinfo {author} {\bibfnamefont {Y.-Z.}\ \bibnamefont {{Fan}}},\ }\href
  {\doibase 10.48550/arXiv.2607.09109} {\bibfield  {journal} {\bibinfo
  {journal} {arXiv e-prints}\ } (\bibinfo {year} {2026}{\natexlab{d}})},\
  \Eprint {http://arxiv.org/abs/2607.09109} {arXiv:2607.09109 [astro-ph.HE]}
  \BibitemShut {NoStop}%
\bibitem [{\citenamefont {Jia}\ \emph {et~al.}(2026)\citenamefont {Jia},
  \citenamefont {Zhai}, \citenamefont {Hu}, \citenamefont {Yi},\ and\
  \citenamefont {Wang}}]{Jia:2026mbq}%
  \BibitemOpen
  \bibfield  {author} {\bibinfo {author} {\bibfnamefont {X.~D.}\ \bibnamefont
  {Jia}}, \bibinfo {author} {\bibfnamefont {D.~H.}\ \bibnamefont {Zhai}},
  \bibinfo {author} {\bibfnamefont {J.~P.}\ \bibnamefont {Hu}}, \bibinfo
  {author} {\bibfnamefont {S.~X.}\ \bibnamefont {Yi}}, \ and\ \bibinfo {author}
  {\bibfnamefont {F.~Y.}\ \bibnamefont {Wang}},\ }\href@noop {} {\bibfield
  {journal} {\bibinfo  {journal} {arXiv e-prints}\ } (\bibinfo {year}
  {2026})},\ \Eprint {http://arxiv.org/abs/2611.33906} {arXiv:2611.33906
  [astro-ph.HE]} \BibitemShut {NoStop}%
\bibitem [{\citenamefont {{Sharma}}\ \emph {et~al.}(2024)\citenamefont
  {{Sharma}}, \citenamefont {{Ravi}}, \citenamefont {{Connor}}, \citenamefont
  {{Law}}, \citenamefont {{Ocker}}, \citenamefont {{Sherman}}, \citenamefont
  {{Kosogorov}}, \citenamefont {{Faber}}, \citenamefont {{Hallinan}},
  \citenamefont {{Harnach}}, \citenamefont {{Hellbourg}}, \citenamefont
  {{Hobbs}}, \citenamefont {{Hodge}}, \citenamefont {{Hodges}}, \citenamefont
  {{Lamb}}, \citenamefont {{Rasmussen}}, \citenamefont {{Somalwar}},
  \citenamefont {{Weinreb}}, \citenamefont {{Woody}}, \citenamefont {{Leja}},
  \citenamefont {{Anand}}, \citenamefont {{Das}}, \citenamefont {{Qin}},
  \citenamefont {{Rose}}, \citenamefont {{Dong}}, \citenamefont {{Miller}},\
  and\ \citenamefont {{Yao}}}]{2024Natur.635...61S}%
  \BibitemOpen
  \bibfield  {author} {\bibinfo {author} {\bibfnamefont {K.}~\bibnamefont
  {{Sharma}}},  \emph {et~al.},\ }\href {\doibase 10.1038/s41586-024-08074-9}
  {\bibfield  {journal} {\bibinfo  {journal} {\nat}\ }\textbf {\bibinfo
  {volume} {635}},\ \bibinfo {pages} {61} (\bibinfo {year} {2024})}\BibitemShut
  {NoStop}%
\bibitem [{\citenamefont {{Loudas}}\ \emph {et~al.}(2025)\citenamefont
  {{Loudas}}, \citenamefont {{Li}}, \citenamefont {{Strauss}},\ and\
  \citenamefont {{Leja}}}]{2025ApJ...991...85L}%
  \BibitemOpen
  \bibfield  {author} {\bibinfo {author} {\bibfnamefont {N.}~\bibnamefont
  {{Loudas}}}, \bibinfo {author} {\bibfnamefont {D.}~\bibnamefont {{Li}}},
  \bibinfo {author} {\bibfnamefont {M.~A.}\ \bibnamefont {{Strauss}}}, \ and\
  \bibinfo {author} {\bibfnamefont {J.}~\bibnamefont {{Leja}}},\ }\href
  {\doibase 10.3847/1538-4357/adf555} {\bibfield  {journal} {\bibinfo
  {journal} {\apj}\ }\textbf {\bibinfo {volume} {991}},\ \bibinfo {eid} {85}
  (\bibinfo {year} {2025})},\ \Eprint {http://arxiv.org/abs/2502.15566}
  {arXiv:2502.15566 [astro-ph.HE]} \BibitemShut {NoStop}%
\bibitem [{\citenamefont {{Horowicz}}\ and\ \citenamefont
  {{Margalit}}(2026)}]{2026ApJ...996...78H}%
  \BibitemOpen
  \bibfield  {author} {\bibinfo {author} {\bibfnamefont {A.}~\bibnamefont
  {{Horowicz}}}\ and\ \bibinfo {author} {\bibfnamefont {B.}~\bibnamefont
  {{Margalit}}},\ }\href {\doibase 10.3847/1538-4357/ae1f11} {\bibfield
  {journal} {\bibinfo  {journal} {\apj}\ }\textbf {\bibinfo {volume} {996}},\
  \bibinfo {eid} {78} (\bibinfo {year} {2026})},\ \Eprint
  {http://arxiv.org/abs/2504.08038} {arXiv:2504.08038 [astro-ph.HE]}
  \BibitemShut {NoStop}%
\bibitem [{\citenamefont {{Ocker}}\ and\ \citenamefont
  {{Cordes}}(2026)}]{2026ApJ..1002....3O}%
  \BibitemOpen
  \bibfield  {author} {\bibinfo {author} {\bibfnamefont {S.~K.}\ \bibnamefont
  {{Ocker}}}\ and\ \bibinfo {author} {\bibfnamefont {J.~M.}\ \bibnamefont
  {{Cordes}}},\ }\href {\doibase 10.3847/1538-4357/ae5825} {\bibfield
  {journal} {\bibinfo  {journal} {\apj}\ }\textbf {\bibinfo {volume} {1002}},\
  \bibinfo {eid} {3} (\bibinfo {year} {2026})},\ \Eprint
  {http://arxiv.org/abs/2602.11838} {arXiv:2602.11838 [astro-ph.GA]}
  \BibitemShut {NoStop}%
\bibitem [{\citenamefont {{Loredo}}(2004)}]{2004AIPC..735..195L}%
  \BibitemOpen
  \bibfield  {author} {\bibinfo {author} {\bibfnamefont {T.~J.}\ \bibnamefont
  {{Loredo}}},\ }in\ \href {\doibase 10.1063/1.1835214} {\emph {\bibinfo
  {booktitle} {Bayesian Inference and Maximum Entropy Methods in Science and
  Engineering: 24th International Workshop on Bayesian Inference and Maximum
  Entropy Methods in Science and Engineering}}},\ \bibinfo {series} {American
  Institute of Physics Conference Series}, Vol.\ \bibinfo {volume} {735},\
  \bibinfo {editor} {edited by\ \bibinfo {editor} {\bibfnamefont
  {R.}~\bibnamefont {{Fischer}}}, \bibinfo {editor} {\bibfnamefont
  {R.}~\bibnamefont {{Preuss}}}, \ and\ \bibinfo {editor} {\bibfnamefont
  {U.~V.}\ \bibnamefont {{Toussaint}}}}\ (\bibinfo  {publisher} {AIP},\
  \bibinfo {year} {2004})\ pp.\ \bibinfo {pages} {195--206},\ \Eprint
  {http://arxiv.org/abs/astro-ph/0409387} {arXiv:astro-ph/0409387 [astro-ph]}
  \BibitemShut {NoStop}%
\bibitem [{\citenamefont {{Mandel}}\ \emph {et~al.}(2019)\citenamefont
  {{Mandel}}, \citenamefont {{Farr}},\ and\ \citenamefont
  {{Gair}}}]{2019MNRAS.486.1086M}%
  \BibitemOpen
  \bibfield  {author} {\bibinfo {author} {\bibfnamefont {I.}~\bibnamefont
  {{Mandel}}}, \bibinfo {author} {\bibfnamefont {W.~M.}\ \bibnamefont
  {{Farr}}}, \ and\ \bibinfo {author} {\bibfnamefont {J.~R.}\ \bibnamefont
  {{Gair}}},\ }\href {\doibase 10.1093/mnras/stz896} {\bibfield  {journal}
  {\bibinfo  {journal} {\mnras}\ }\textbf {\bibinfo {volume} {486}},\ \bibinfo
  {pages} {1086} (\bibinfo {year} {2019})},\ \Eprint
  {http://arxiv.org/abs/1809.02063} {arXiv:1809.02063 [physics.data-an]}
  \BibitemShut {NoStop}%
\bibitem [{\citenamefont {{Essick}}\ and\ \citenamefont
  {{Fishbach}}(2024)}]{2024ApJ...962..169E}%
  \BibitemOpen
  \bibfield  {author} {\bibinfo {author} {\bibfnamefont {R.}~\bibnamefont
  {{Essick}}}\ and\ \bibinfo {author} {\bibfnamefont {M.}~\bibnamefont
  {{Fishbach}}},\ }\href {\doibase 10.3847/1538-4357/ad1604} {\bibfield
  {journal} {\bibinfo  {journal} {\apj}\ }\textbf {\bibinfo {volume} {962}},\
  \bibinfo {eid} {169} (\bibinfo {year} {2024})},\ \Eprint
  {http://arxiv.org/abs/2310.02017} {arXiv:2310.02017 [gr-qc]} \BibitemShut
  {NoStop}%
\bibitem [{\citenamefont {{Zhou}}\ \emph {et~al.}(2025)\citenamefont {{Zhou}},
  \citenamefont {{Li}},\ and\ \citenamefont {{Zhu}}}]{2025ApJ...989..124Z}%
  \BibitemOpen
  \bibfield  {author} {\bibinfo {author} {\bibfnamefont {H.}~\bibnamefont
  {{Zhou}}}, \bibinfo {author} {\bibfnamefont {Z.}~\bibnamefont {{Li}}}, \ and\
  \bibinfo {author} {\bibfnamefont {Z.-H.}\ \bibnamefont {{Zhu}}},\ }\href
  {\doibase 10.3847/1538-4357/adee15} {\bibfield  {journal} {\bibinfo
  {journal} {\apj}\ }\textbf {\bibinfo {volume} {989}},\ \bibinfo {eid} {124}
  (\bibinfo {year} {2025})},\ \Eprint {http://arxiv.org/abs/2501.15530}
  {arXiv:2501.15530 [astro-ph.HE]} \BibitemShut {NoStop}%
\bibitem [{\citenamefont {{McGregor}}\ \emph {et~al.}(2026)\citenamefont
  {{McGregor}}, \citenamefont {{Hessels}}, \citenamefont {{Kaspi}},
  \citenamefont {{Shin}}, \citenamefont {{Dong}}, \citenamefont {{Jain}},
  \citenamefont {{Main}}, \citenamefont {{Sammons}}, \citenamefont
  {{Woodland}}, \citenamefont {{Amouyal}}, \citenamefont {{Bingham}},
  \citenamefont {{Brar}}, \citenamefont {{Cook}}, \citenamefont {{Craiu}},
  \citenamefont {{Curtin}}, \citenamefont {{Eadie}}, \citenamefont
  {{Gaensler}}, \citenamefont {{Huang}}, \citenamefont {{Khan}}, \citenamefont
  {{Leung}}, \citenamefont {{Masui}}, \citenamefont {{Pandhi}}, \citenamefont
  {{Shivraj Patil}}, \citenamefont {{Pearlman}}, \citenamefont {{Sachin Pradeep
  E.}}, \citenamefont {{Scholz}}, \citenamefont {{Siegel}}, \citenamefont
  {{Smith}},\ and\ \citenamefont {{Stenning}}}]{2026arXiv260626334M}%
  \BibitemOpen
  \bibfield  {author} {\bibinfo {author} {\bibfnamefont {K.}~\bibnamefont
  {{McGregor}}},  \emph {et~al.},\ }\href {\doibase 10.48550/arXiv.2606.26334}
  {\bibfield  {journal} {\bibinfo  {journal} {arXiv e-prints}\ } (\bibinfo
  {year} {2026})},\ \Eprint {http://arxiv.org/abs/2606.26334} {arXiv:2606.26334
  [astro-ph.HE]} \BibitemShut {NoStop}%
\bibitem [{\citenamefont {{Merryfield}}\ \emph {et~al.}(2023)\citenamefont
  {{Merryfield}}, \citenamefont {{Tendulkar}}, \citenamefont {{Shin}},
  \citenamefont {{Andersen}}, \citenamefont {{Josephy}}, \citenamefont
  {{Good}}, \citenamefont {{Dong}}, \citenamefont {{Masui}}, \citenamefont
  {{Lang}}, \citenamefont {{M{\"u}nchmeyer}},\ and\ \citenamefont
  {et~al.}}]{2023AJ....165..152M}%
  \BibitemOpen
  \bibfield  {author} {\bibinfo {author} {\bibfnamefont {M.}~\bibnamefont
  {{Merryfield}}},  \emph {et~al.},\ }\href {\doibase 10.3847/1538-3881/ac9ab5}
  {\bibfield  {journal} {\bibinfo  {journal} {\aj}\ }\textbf {\bibinfo {volume}
  {165}},\ \bibinfo {eid} {152} (\bibinfo {year} {2023})},\ \Eprint
  {http://arxiv.org/abs/2206.14079} {arXiv:2206.14079 [astro-ph.IM]}
  \BibitemShut {NoStop}%
\bibitem [{\citenamefont {{CHIME/FRB Collaboration}}\ \emph
  {et~al.}(2021)\citenamefont {{CHIME/FRB Collaboration}}, \citenamefont
  {{Amiri}}, \citenamefont {{Andersen}}, \citenamefont {{Bandura}},
  \citenamefont {{Berger}}, \citenamefont {{Bhardwaj}}, \citenamefont
  {{Boyce}}, \citenamefont {{Boyle}}, \citenamefont {{Brar}}, \citenamefont
  {{Breitman}}, \citenamefont {{Cassanelli}}, \citenamefont {{Chawla}},
  \citenamefont {{Chen}}, \citenamefont {{Cliche}}, \citenamefont {{Cook}},
  \citenamefont {{Cubranic}}, \citenamefont {{Curtin}}, \citenamefont {{Deng}},
  \citenamefont {{Dobbs}}, \citenamefont {{Dong}}, \citenamefont {{Eadie}},
  \citenamefont {{Fandino}}, \citenamefont {{Fonseca}}, \citenamefont
  {{Gaensler}}, \citenamefont {{Giri}}, \citenamefont {{Good}}, \citenamefont
  {{Halpern}}, \citenamefont {{Hill}}, \citenamefont {{Hinshaw}}, \citenamefont
  {{Josephy}}, \citenamefont {{Kaczmarek}}, \citenamefont {{Kader}},
  \citenamefont {{Kania}}, \citenamefont {{Kaspi}}, \citenamefont
  {{Landecker}}, \citenamefont {{Lang}}, \citenamefont {{Leung}}, \citenamefont
  {{Li}}, \citenamefont {{Lin}}, \citenamefont {{Masui}}, \citenamefont
  {{McKinven}}, \citenamefont {{Mena-Parra}}, \citenamefont {{Merryfield}},
  \citenamefont {{Meyers}}, \citenamefont {{Michilli}}, \citenamefont
  {{Milutinovic}}, \citenamefont {{Mirhosseini}}, \citenamefont
  {{M{\"u}nchmeyer}}, \citenamefont {{Naidu}}, \citenamefont {{Newburgh}},
  \citenamefont {{Ng}}, \citenamefont {{Patel}}, \citenamefont {{Pen}},
  \citenamefont {{Petroff}}, \citenamefont {{Pinsonneault-Marotte}},
  \citenamefont {{Pleunis}}, \citenamefont {{Rafiei-Ravandi}}, \citenamefont
  {{Rahman}}, \citenamefont {{Ransom}}, \citenamefont {{Renard}}, \citenamefont
  {{Sanghavi}}, \citenamefont {{Scholz}}, \citenamefont {{Shaw}}, \citenamefont
  {{Shin}}, \citenamefont {{Siegel}}, \citenamefont {{Sikora}}, \citenamefont
  {{Singh}}, \citenamefont {{Smith}}, \citenamefont {{Stairs}}, \citenamefont
  {{Tan}}, \citenamefont {{Tendulkar}}, \citenamefont {{Vanderlinde}},
  \citenamefont {{Wang}}, \citenamefont {{Wulf}},\ and\ \citenamefont
  {{Zwaniga}}}]{2021ApJS..257...59C}%
  \BibitemOpen
  \bibfield  {author} {\bibinfo {author} {\bibnamefont {{CHIME/FRB
  Collaboration}}},  \emph {et~al.},\ }\href {\doibase
  10.3847/1538-4365/ac33ab} {\bibfield  {journal} {\bibinfo  {journal} {\apjs}\
  }\textbf {\bibinfo {volume} {257}},\ \bibinfo {eid} {59} (\bibinfo {year}
  {2021})},\ \Eprint {http://arxiv.org/abs/2106.04352} {arXiv:2106.04352
  [astro-ph.HE]} \BibitemShut {NoStop}%
\bibitem [{\citenamefont {{Ashton}}\ \emph {et~al.}(2019)\citenamefont
  {{Ashton}}, \citenamefont {{H{\"u}bner}}, \citenamefont {{Lasky}},
  \citenamefont {{Talbot}}, \citenamefont {{Ackley}}, \citenamefont
  {{Biscoveanu}}, \citenamefont {{Chu}}, \citenamefont {{Divakarla}},
  \citenamefont {{Easter}}, \citenamefont {{Goncharov}},\ and\ \citenamefont
  {et~al.}}]{2019ApJS..241...27A}%
  \BibitemOpen
  \bibfield  {author} {\bibinfo {author} {\bibfnamefont {G.}~\bibnamefont
  {{Ashton}}},  \emph {et~al.},\ }\href {\doibase 10.3847/1538-4365/ab06fc}
  {\bibfield  {journal} {\bibinfo  {journal} {\apjs}\ }\textbf {\bibinfo
  {volume} {241}},\ \bibinfo {eid} {27} (\bibinfo {year} {2019})},\ \Eprint
  {http://arxiv.org/abs/1811.02042} {arXiv:1811.02042 [astro-ph.IM]}
  \BibitemShut {NoStop}%
\bibitem [{\citenamefont {{Chime/Frb Collaboration}}\ \emph
  {et~al.}(2025)\citenamefont {{Chime/Frb Collaboration}}, \citenamefont
  {{Amiri}}, \citenamefont {{Amouyal}}, \citenamefont {{Andersen}},
  \citenamefont {{Andrew}}, \citenamefont {{Bandura}}, \citenamefont
  {{Bhardwaj}}, \citenamefont {{Boyle}}, \citenamefont {{Brar}}, \citenamefont
  {{Cassity}}, \citenamefont {{Chatterjee}}, \citenamefont {{Curtin}},
  \citenamefont {{Dobbs}}, \citenamefont {{Dong}}, \citenamefont {{Dong}},
  \citenamefont {{Eadie}}, \citenamefont {{Eftekhari}}, \citenamefont {{Fong}},
  \citenamefont {{Fonseca}}, \citenamefont {{Gaensler}}, \citenamefont
  {{Halpern}}, \citenamefont {{Hessels}}, \citenamefont {{Hopkins}},
  \citenamefont {{Ibik}}, \citenamefont {{Joseph}}, \citenamefont
  {{Kaczmarek}}, \citenamefont {{Kahinga}}, \citenamefont {{Kaspi}},
  \citenamefont {{Khairy}}, \citenamefont {{Kilpatrick}}, \citenamefont
  {{Lanman}}, \citenamefont {{Lazda}}, \citenamefont {{Leung}}, \citenamefont
  {{Main}}, \citenamefont {{Mas-Ribas}}, \citenamefont {{Masui}}, \citenamefont
  {{McKinven}}, \citenamefont {{Mena-Parra}}, \citenamefont {{Meyers}},
  \citenamefont {{Michilli}}, \citenamefont {{Milutinovic}}, \citenamefont
  {{Nimmo}}, \citenamefont {{Noble}}, \citenamefont {{Pandhi}}, \citenamefont
  {{Patil}}, \citenamefont {{Pearlman}}, \citenamefont {{Petroff}},
  \citenamefont {{Pleunis}}, \citenamefont {{Prochaska}}, \citenamefont
  {{Rafiei-Ravandi}}, \citenamefont {{Rahman}}, \citenamefont {{Renard}},
  \citenamefont {{Sammons}}, \citenamefont {{Sand}}, \citenamefont {{Scholz}},
  \citenamefont {{Shah}}, \citenamefont {{Shin}}, \citenamefont {{Siegel}},
  \citenamefont {{Simha}}, \citenamefont {{Smith}}, \citenamefont {{Stairs}},
  \citenamefont {{Vanderlinde}}, \citenamefont {{Wang}}, \citenamefont
  {{Wulf}},\ and\ \citenamefont {{Zegmott}}}]{2025ApJS..280....6C}%
  \BibitemOpen
  \bibfield  {author} {\bibinfo {author} {\bibnamefont {{Chime/Frb
  Collaboration}}},  \emph {et~al.},\ }\href {\doibase
  10.3847/1538-4365/addbda} {\bibfield  {journal} {\bibinfo  {journal} {\apjs}\
  }\textbf {\bibinfo {volume} {280}},\ \bibinfo {eid} {6} (\bibinfo {year}
  {2025})},\ \Eprint {http://arxiv.org/abs/2502.11217} {arXiv:2502.11217
  [astro-ph.HE]} \BibitemShut {NoStop}%
\bibitem [{\citenamefont {{Caleb}}\ \emph {et~al.}(2025)\citenamefont
  {{Caleb}}, \citenamefont {{Nanayakkara}}, \citenamefont {{Stappers}},
  \citenamefont {{Pastor-Marazuela}}, \citenamefont {{Khrykin}}, \citenamefont
  {{Glazebrook}}, \citenamefont {{Tejos}}, \citenamefont {{Prochaska}},
  \citenamefont {{Rajwade}}, \citenamefont {{Mas-Ribas}}, \citenamefont
  {{Driessen}}, \citenamefont {{Fong}}, \citenamefont {{Gordon}}, \citenamefont
  {{Hoffmann}}, \citenamefont {{James}}, \citenamefont {{Jankowski}},
  \citenamefont {{Kahinga}}, \citenamefont {{Kramer}}, \citenamefont {{Simha}},
  \citenamefont {{Barr}}, \citenamefont {{Christiaan Bezuidenhout}},
  \citenamefont {{Deng}}, \citenamefont {{Lin}}, \citenamefont {{Marnoch}},
  \citenamefont {{Martin}}, \citenamefont {{Nugent}}, \citenamefont {{Shaji}},\
  and\ \citenamefont {{Tian}}}]{2025arXiv250801648C}%
  \BibitemOpen
  \bibfield  {author} {\bibinfo {author} {\bibfnamefont {M.}~\bibnamefont
  {{Caleb}}},  \emph {et~al.},\ }\href {\doibase 10.48550/arXiv.2508.01648}
  {\bibfield  {journal} {\bibinfo  {journal} {arXiv e-prints}\ } (\bibinfo
  {year} {2025})},\ \Eprint {http://arxiv.org/abs/2508.01648} {arXiv:2508.01648
  [astro-ph.HE]} \BibitemShut {NoStop}%
\bibitem [{\citenamefont {{CHIME/FRB Collaboration}}\ \emph
  {et~al.}(2025)\citenamefont {{CHIME/FRB Collaboration}}, \citenamefont
  {{Abbott}}, \citenamefont {{Amouyal}}, \citenamefont {{Andersen}},
  \citenamefont {{Andrew}}, \citenamefont {{Bandura}}, \citenamefont
  {{Bhardwaj}}, \citenamefont {{Bhopi}}, \citenamefont {{Bhusare}},
  \citenamefont {{Brar}}, \citenamefont {{Cai}}, \citenamefont {{Cassanelli}},
  \citenamefont {{Chatterjee}}, \citenamefont {{Cliche}}, \citenamefont
  {{Cook}}, \citenamefont {{Curtin}}, \citenamefont {{Davies-Velie}},
  \citenamefont {{Dobbs}}, \citenamefont {{Dong}}, \citenamefont {{Dong}},
  \citenamefont {{Eadie}}, \citenamefont {{Eftekhari}}, \citenamefont {{Fong}},
  \citenamefont {{Fonseca}}, \citenamefont {{Gaensler}}, \citenamefont
  {{Gusinskaia}}, \citenamefont {{Hessels}}, \citenamefont {{Hewitt}},
  \citenamefont {{Huang}}, \citenamefont {{Jain}}, \citenamefont {{Joseph}},
  \citenamefont {{Kahinga}}, \citenamefont {{Kaspi}}, \citenamefont {{Khan}},
  \citenamefont {{Kharel}}, \citenamefont {{Lanman}}, \citenamefont
  {{L'Argent}}, \citenamefont {{Lazda}}, \citenamefont {{Leung}}, \citenamefont
  {{Main}}, \citenamefont {{Mas-Ribas}}, \citenamefont {{Masui}}, \citenamefont
  {{McGregor}}, \citenamefont {{McKinven}}, \citenamefont {{Mena-Parra}},
  \citenamefont {{Michilli}}, \citenamefont {{Mulyk}}, \citenamefont {{Ng}},
  \citenamefont {{Nimmo}}, \citenamefont {{Pandhi}}, \citenamefont {{Patil}},
  \citenamefont {{Pearlman}}, \citenamefont {{Pen}}, \citenamefont {{Pleunis}},
  \citenamefont {{Prochaska}}, \citenamefont {{Rafiei-Ravandi}}, \citenamefont
  {{Ransom}}, \citenamefont {{Sachdeva}}, \citenamefont {{Sammons}},
  \citenamefont {{Sand}}, \citenamefont {{Scholz}}, \citenamefont {{Shah}},
  \citenamefont {{Shin}}, \citenamefont {{Siegel}}, \citenamefont {{Simha}},
  \citenamefont {{Smith}}, \citenamefont {{Stairs}}, \citenamefont
  {{Stenning}}, \citenamefont {{Wang}}, \citenamefont {{Boles}}, \citenamefont
  {{Cognard}}, \citenamefont {{Dijkema}}, \citenamefont {{Filippenko}},
  \citenamefont {{Gawro{\'n}ski}}, \citenamefont {{Herrmann}}, \citenamefont
  {{Kilpatrick}}, \citenamefont {{Kirsten}}, \citenamefont {{Knabel}},
  \citenamefont {{Ould-Boukattine}}, \citenamefont {{Paugnat}}, \citenamefont
  {{Puchalska}}, \citenamefont {{Sheu}}, \citenamefont {{Suresh}},
  \citenamefont {{Tohuvavohu}}, \citenamefont {{Treu}},\ and\ \citenamefont
  {{Zheng}}}]{2025ApJ...989L..48C}%
  \BibitemOpen
  \bibfield  {author} {\bibinfo {author} {\bibnamefont {{CHIME/FRB
  Collaboration}}},  \emph {et~al.},\ }\href {\doibase
  10.3847/2041-8213/adf62f} {\bibfield  {journal} {\bibinfo  {journal} {\apjl}\
  }\textbf {\bibinfo {volume} {989}},\ \bibinfo {eid} {L48} (\bibinfo {year}
  {2025})},\ \Eprint {http://arxiv.org/abs/2506.19006} {arXiv:2506.19006
  [astro-ph.HE]} \BibitemShut {NoStop}%
\bibitem [{\citenamefont {{Verdi}}\ \emph {et~al.}(2026)\citenamefont
  {{Verdi}}, \citenamefont {{Ravi}}, \citenamefont {{Sherman}}, \citenamefont
  {{Faber}}, \citenamefont {{Ocker}}, \citenamefont {{Sharma}}, \citenamefont
  {{Law}}, \citenamefont {{Hallinan}}, \citenamefont {{Shin}},\ and\
  \citenamefont {{Connor}}}]{2026arXiv260930616V}%
  \BibitemOpen
  \bibfield  {author} {\bibinfo {author} {\bibfnamefont {F.~M.}\ \bibnamefont
  {{Verdi}}},  \emph {et~al.},\ }\href {\doibase 10.48550/arXiv.2609.30616}
  {\bibfield  {journal} {\bibinfo  {journal} {arXiv e-prints}\ } (\bibinfo
  {year} {2026})},\ \Eprint {http://arxiv.org/abs/2609.30616} {arXiv:2609.30616
  [astro-ph.HE]} \BibitemShut {NoStop}%
\bibitem [{Note1()}]{Note1}%
  \BibitemOpen
  \bibinfo {note} {\protect \url
  {https://chime-frb-open-data.github.io/injections/}}\BibitemShut {NoStop}%
\end{thebibliography}%

\end{document}